\documentclass[aps,pra,twocolumn,superscriptaddress,longbibliography,nofootinbib]{revtex4-2}

\usepackage{amsmath,amssymb,amsthm}
\usepackage{mathtools}
\usepackage{graphicx}
\usepackage{booktabs}
\usepackage{microtype}  
\usepackage{xcolor}
\usepackage{tikz}
\usepackage{quantikz}
\usepackage[hidelinks]{hyperref}
\hypersetup{pdftitle={Twisted ring encoding for discrete angular optimization}, pdfauthor={Mitchell M. Bordelon}}
\usepackage{spinchains}
\usepackage{float}               
\usepackage[section]{placeins}  
\makeatletter %
\AtBeginDocument{\global\let\fb@secFB@saved\@fb@secFB\global\let\@fb@secFB\relax}
\makeatother

\renewcommand{\dblfloatpagefraction}{0.95} 

\usepackage{accsupp}
\newsavebox{\ogonekletter}
\newsavebox{\ogonekhook}
\DeclareTextCommand{\k}{OT1}[1]{\leavevmode{\sbox{\ogonekletter}{#1}\sbox{\ogonekhook}{$_\lhook$}%
		\BeginAccSupp{method=pdfstringdef,ActualText={\k{#1}}}\usebox{\ogonekletter}%
		\rlap{\kern-.34\wd\ogonekletter\kern-.2\wd\ogonekhook
			\raisebox{-.9\ht\ogonekhook}[0pt][0pt]{\usebox{\ogonekhook}}}\EndAccSupp{}}}

\theoremstyle{plain}
\newtheorem{theorem}{Theorem}
\newtheorem{proposition}{Proposition}
\newtheorem{lemma}{Lemma}
\newtheorem{corollary}{Corollary}
\theoremstyle{remark}
\newtheorem{remark}{Remark}
\newtheorem*{fact}{Fact (F)}

\newcommand{\Ztn}{\mathbb{Z}_{2n}}
\newcommand{\Aspace}{\mathcal{A}}
\newcommand{\Pspace}{\mathcal{P}}
\newcommand{\Pprime}{\mathcal{P}'}
\newcommand{\AxA}{\mathcal{A}\otimes\mathcal{A}}
\newcommand{\Hring}{H_{\mathrm{ring}}}
\newcommand{\Hmix}{H_{M}}
\newcommand{\Jp}{J_{p}}

\newcommand{\Da}{\Delta_a}
\newcommand{\Db}{\Delta_b}
\newcommand{\ind}{\mathbf{1}}

\newcommand{\iu}{\mathrm{i}}

\begin{document}
	
	\title{Twisted ring encoding for discrete angular optimization}
	
	\author{Mitchell M. Bordelon}
	\affiliation{Independent Researcher}
	\email{mitchbordelon@gmail.com}
	
	\date{\today}
	
	\begin{abstract}		
		We present a method for encoding discrete angles with $2n$ levels in $n$ qubits using a frustrated Ising ring and apply it to quantum optimization. The ring consists of $n-1$ ferromagnetic bonds and one antiferromagnetic twist bond, which create $2n$ degenerate ground states that form a cycle under single spin flips. These states are the codewords of the Johnson (twisted ring, or M\"obius) code and map to the vertices of a $2n$-sided zonogon, one per angle. We show that the phase factor $e^{\iu\theta}$ is an exact linear function of the $n$ spins. Consequently, any pairwise cost built only from odd harmonics of each angle, together with arbitrary single-angle costs, compiles to an exact two-body Ising Hamiltonian with $n$ qubits per variable. We prove that two-body terms on twisted ring registers express exactly this class, and that no ancilla-free encoding with one codeword per value, one register per variable, and two-body couplers can represent it with fewer qubits. When $2n$ is a power of two or $n$ is an odd prime, the same bound holds for first-harmonic costs alone, as in PSK MIMO detection, phase-only beamforming, and phase synchronization. Such costs also leave every ground state valid at any positive ring strength, as invalid states map strictly inside the zonogon. We also give a constraint-preserving mixer with an exactly solvable spectrum and an $O(n)$ state-preparation circuit. As an initial test, we compare the twisted ring with binary, domain wall, and one-hot encodings in noiseless QAOA simulations of 8-PSK MIMO detection, a gate-model setting that favors binary encoding. The twisted ring matches the approximation ratios of one-hot with half the qubits and, for the circuits tested, about a third of the CNOTs. With the twisted ring mixer, binary reaches the same ratios with fewer qubits, but it cannot represent these costs with two-body couplers alone. 
	\end{abstract}

	\maketitle
	
	\section{Introduction}
	\label{sec:intro}
	
	Combinatorial optimization is among the most studied applications of near-term quantum computers~\cite{Abbas2024}. Its problems arise throughout science and industry, and many of them are hard to solve exactly at scale. Heuristic quantum algorithms for these problems can run on current devices without substantial error correction, making them natural candidates for early demonstrations~\cite{Abbas2024}. In the gate model, a leading approach is the quantum approximate optimization algorithm (QAOA)~\cite{Farhi2014}, generalized as the quantum alternating operator ansatz~\cite{Hadfield2019}. QAOA alternates between evolutions generated by a cost Hamiltonian ($H_C$) and a mixer Hamiltonian ($H_M$) over $p$ layers, and as $p \to \infty$, it can approximate adiabatic evolution and quantum annealing~\cite{Farhi2014,Kadowaki1998}. The problem costs map to the diagonal entries of $H_C$ in the computational basis to encode the objective, whereupon the mixer evolves amplitude between candidate solutions. Obtaining good solutions requires tuning the layer-wise evolution angles, which can be done with classical optimizers (e.g., COBYLA~\cite{Powell1994}, available in SciPy~\cite{Virtanen2020}), with fixed parameter schedules such as a linear ramp~\cite{MontanezBarrera2024} or one informed by the spectral gap~\cite{McDowall2026}, or with a combination of methods. Optimal angles from trained circuits often follow smooth patterns and can transfer between instances~\cite{Zhou2020}. Reference~\cite{Blekos2024} reviews the algorithm and its variants.
	
	The standard formulation writes the objective as a quadratic unconstrained binary optimization (QUBO) problem over bits $x_k \in \{0,1\}$, substitutes $x_k = (1 - Z_k)/2$, and obtains an Ising Hamiltonian
	\begin{equation}
		H_C = \sum_{k<l} J_{kl}\, Z_k Z_l + \sum_k h_k Z_k
		\label{eq:ising}
	\end{equation}
	\cite{Lucas2014,Glover2019}. One- and two-body terms of this kind are native to quantum annealers and classical Ising machines, and in QAOA each becomes a single- or two-qubit rotation. Interactions among three or more qubits are rarely native, and their implementation typically requires auxiliary qubits and penalty terms on annealers or deeper circuits on gate hardware~\cite{nagies2025boosting}.
	
	The original QAOA mixer is the transverse field $\sum_k X_k$, and QAOA starts from its top eigenvector, the uniform superposition over all bitstrings. When the problem has hard constraints, the transverse field can drive amplitude into infeasible bitstrings. Undesired amplitude can be suppressed by penalty terms, but those terms compete with the objective and, on hardware with bounded interaction strengths, compress the energy scale available to it~\cite{nagies2025boosting}. Constraint-preserving mixers can circumvent this problem by acting only within the feasible subspace, restricting the evolution. Examples include XY mixers that conserve Hamming weight~\cite{Hadfield2019,Wang2020}, controlled-rotation and Grover-type mixers~\cite{Hadfield2019,Bartschi2020}, and general constructions for arbitrary feasible sets~\cite{Fuchs2022}. They shrink the space the algorithm has to search, remove the need for large penalty weights, and can improve performance over penalized transverse-field mixing~\cite{Wang2020}.
	
	A central practical hurdle to using QAOA effectively is translating a classical problem into the language of qubits, as not all problems naturally admit direct QUBO formulations. 
	A binary variable maps onto a single qubit, but an $m$-valued variable must be spread over several, and the choice of encoding then sets the qubit count, the interaction order, the connectivity, and the available mixers~\cite{Sawaya2023}. Such variables are common. For instance, graph coloring assigns one of $m$ colors to each vertex~\cite{Titiloye2011}, scheduling assigns each task one of $m$ start times~\cite{Venturelli2015,Stollenwerk2019atm}, and flight-gate assignment chooses one of $m$ gates for each flight~\cite{Stollenwerk2019gate}. Suboptimal problem representations can degrade the performance of QAOA regardless of parameter tuning, making the choice of encoding central to algorithm performance. Benchmarks on Ising machines confirm that the choice of encoding matters in practice~\cite{Tamura2021}. 
	
	Common $m$-valued variable encodings include:
	
	\begin{enumerate}
		\item Binary (or Gray-code) encoding is the densest with $\lceil \log_2 m \rceil$ qubits per variable~\cite{Sawaya2020}. However, a generic cost of one variable becomes a polynomial of order up to $\lceil \log_2 m \rceil$ in the qubits, and a generic interaction between two variables becomes one of order up to $2\lceil \log_2 m \rceil$~\cite{Chancellor2019}. This quickly becomes prohibitive on hardware limited to two-body terms, and when $m$ is not a power of two, the unused bitstrings must also be excluded by constraints or penalties. 
		
		\item One-hot encoding~\cite{Lucas2014, Hadfield2019} uses $m$ qubits, one per value, with the constraint that exactly one is set. Arbitrary pairwise costs then need only two-body couplers, but the qubit count is high. The constraint couples every pair of qubits in a register, and moving between two valid states with single flips passes through an invalid one. 
		
		\item Domain wall encoding~\cite{Chancellor2019} stores an $m$-valued variable in $m-1$ qubits as the position of a single wall in a ferromagnetic chain with pinned ends. Compared with one-hot encoding it saves a qubit per variable, needs only nearest-neighbor couplers inside each register (a linear chain rather than a complete graph), and places neighboring values a single spin flip apart. It uses only two-body terms, admits arbitrary pairwise interactions, and comes with a two-body mixer that moves the wall without leaving the valid subspace~\cite[Sec.~IV]{Chancellor2019}. A degrees-of-freedom count~\cite[Sec.~III]{Chancellor2019}, extended in Ref.~\cite{Berwald2023} to rule out any denser encoding without auxiliary qubits, shows that it is the densest encoding when arbitrary pairwise interactions are required. It outperformed one-hot encoding on quantum-annealing hardware~\cite{Chen2021}. Among the unary encodings compared in Ref.~\cite{Hadfield2026NDAR}, it is the one best suited to noise-directed adaptive remapping (NDAR), which turns hardware noise into a resource that drives the optimization~\cite{Maciejewski2025}. Open domain wall chains have also been used on annealing hardware to measure effective random fields from wall-position statistics~\cite{Chancellor2022}, where the ``twisted boundaries'' are opposite fields on the two ends of an open chain rather than the twist introduced below.
	\end{enumerate}

	The encodings listed above have been utilized for a variety of discrete variable problems, but comparatively little attention has been given to encodings tailored to \emph{discrete angles}, despite their frequent occurrence in engineering and physics problems. For instance, reconfigurable intelligent surfaces (RISs) and phased antenna arrays steer electromagnetic beams by setting the phase of each element, often to one of a few discrete values~\cite{Lim2024,Hama2026,Jiang2024,Kim2023}. Additionally, $m$-ary phase-shift keying ($m$-PSK) transmits symbols drawn from $m$ equally spaced phases, and maximum-likelihood detection of such symbols over a multiple-input multiple-output (MIMO) channel~\cite{cui2006polynomial} is a hard combinatorial problem~\cite{Verdu1989}. It has been mapped to quantum annealers for 2-PSK, 4-PSK, and quadrature amplitude modulation (QAM) symbols~\cite{Kim2019} and to QAOA, for binary symbols on qubits~\cite{Cui2022,Liu2024,liu2025rapidly} and for QAM on qudits~\cite{Siriwardena2026}. General QAOA Hamiltonian constructions for maximum-likelihood detection over higher-order modulation constellations have also been developed, exploiting the structure of Gray-coded symbol representations~\cite{cui2022general}. Reference~\cite{KrikidisGilbert2025} reviews quantum optimization in wireless communication more broadly. A further example is angular synchronization, which recovers a set of unknown phases, up to a global phase offset, from noisy relative-phase measurements~\cite{Singer2011}. In the phase-only versions of these problems, the cost is built from the unit-modulus phase factors $x = e^{\iu\theta}$~\footnote{The imaginary unit is always denoted $\iu$, while an italic $i$ is always an index.} with single-angle terms such as $\operatorname{Re}(\bar u\, x)$, and pairwise terms such as $\operatorname{Re}(Q_{ab}\, \bar x_a x_b) = |Q_{ab}| \cos(\theta_b - \theta_a + \arg Q_{ab})$. Other discrete-phase problems couple more than two angles in one term. For example, phase-coded radar waveforms choose discrete phases, and minimizing their squared autocorrelation sidelobes, as in the matched-filter setting considered in Ref.~\cite{Presles2023}, produces a fourth-order cost in the phase factors.

	Two features set angles apart from generic discrete variables. First, the values are cyclic, with the largest allowed angle neighboring the smallest. Second, the natural costs are smooth trigonometric functions. Within QAOA, cyclic variables have mostly been handled with general-purpose discrete encodings, such as one-hot registers with ring or XY mixers that hop between neighboring values~\cite{Hadfield2019} or with Grover mixers over the feasible set~\cite{Bartschi2020}. Ring mixers respect the cyclic adjacency of the values, but one-hot registers represent the cost without using its cyclic symmetry and keep the qubit overhead of one-hot encoding. Grover mixers exploit neither the cyclic adjacency nor the local structure of the variables.
	
	Furthermore, existing angle-specific formulations struggle at exactly the bit depths of practical interest. One and two bits are straightforward, as a 1-bit phase factor is a single spin and a 2-bit phase factor is a linear function of two spins when its four values are assigned in Gray-code order ($00, 01, 11, 10$). %
	In these regimes, RIS and phased-array beamforming problems can be mapped to Ising and QUBO formulations for quantum optimization, including QAOA-based approaches and implementations on quantum annealers and coherent Ising machines~\cite{Ross2022,Lim2024,Krikidis2025IM,Okamoto2026,Pasquale2026}. Notably, a coherent Ising machine has been used experimentally to solve discrete-phase optimization problems modeling RISs with more than 20{,}000 elements~\cite{Hama2026}.
	From three bits on, the phase factor is no longer a linear function of the spins in either binary or Gray-code order. Jiang \emph{et al.}~\cite{Jiang2024} encode a 3-bit phase with three spins plus a three-spin product, which results in interactions up to sixth order in their beamforming Hamiltonian. Their phase factor contains only products of an odd number of spins, meaning that flipping every spin rotates the phase by $\pi$, the same half-turn antisymmetry that the twisted ring realizes with single spins (Sec.~\ref{sec:representability}). Khalil \emph{et al.}~\cite{Khalil2025} instead write each $b$-bit RIS phase as a weighted sum of bits (2 bits in their study). To keep the problem in standard QUBO form, they replace every $\cos(\theta_m - \theta_n)$ by its second-order Taylor expansion, a tradeoff that keeps the minimum of $b$ qubits per element at the cost of an approximate objective. They report deviations of their objective below 2\% in their setting. In general, however, the expansion does not wrap the phase difference around the circle, meaning that it is accurate only when the two bit labels are close. For the neighboring phases $0^\circ$ and $270^\circ$, for example, it gives $-10.1$ instead of $0$. One-hot and domain wall encodings would be exact, using $m$ and $m-1$ qubits for an $m$-level phase, but they do not exploit the cyclic structure of the cost and use about twice as many qubits as necessary.  In short, the approaches above either approximate the cost, require interactions beyond two-body, or spend roughly twice the necessary number of qubits.
	
	Here, we formulate an encoding that addresses all three issues for pairwise costs that are antiperiodic in each angle, meaning that they change sign when either angle is rotated by $\pi$. We take the domain wall encoding on an open chain, close the chain into a ring, and make one bond antiferromagnetic, a \emph{twist}, which engenders a frustrated-ring Ising Hamiltonian. The twist guarantees exactly one domain wall in every degenerate ground state, and the movement of the wall follows a path around a M\"obius strip. Thus, the domain wall must travel around the ring twice before every spin returns to its original value, flipping each spin (qubit) twice in the process. An $n$-qubit frustrated ring has exactly $2n$ degenerate ground states, which is nearly twice as many values as an open-chain variant of the same length. These ground states can encode exactly the $2n$ equally spaced angles $\theta_v = \pi v/n$ and are the codewords of the Johnson (twisted ring, or M\"obius) counter of digital electronics~\cite{Wakerly}. The Johnson code has represented cyclic quantities before. A weighted sum of the outputs of a Johnson counter produces a sampled sinusoid~\cite{Davies1969,Dunbar2022}, and the code has recently been proposed for encoding phase and orientation in spiking neural networks, as the Hamming distance between two codewords equals their circular distance~\cite{Davies2026}. In this work, the code arises as the ground manifold of a frustrated Ising ring, and its linear readout becomes the basis for compiling angular costs.
	
	The frustrated construction keeps the practical features of domain wall encoding: nearest-neighbor couplers inside each register, neighboring values one spin flip apart, a valid all-zeros state for NDAR, and a constraint-preserving mixer that hops the wall. At the same time, it cuts the encoding qubit count for an $m$-level angle from $m-1$ to $m/2$, and its key property is that the phase factor $e^{\iu\theta}$ is an exact linear function of the $n$ spins. As a result, every pairwise cost built only from odd harmonics of each angle, including any Hermitian quadratic form in the variables $x_a = e^{\iu\theta_a}$, together with arbitrary single-angle costs, compiles to an exact two-body Ising Hamiltonian. The tradeoff is a restricted interaction class, as pairwise costs with a nonconstant even harmonic in either angle would need higher-order terms (three-body for costs such as $\cos\theta_a\cos 2\theta_b$, and four-body for costs such as $\cos 2(\theta_a - \theta_b)$ or an equality indicator). This does not contradict the optimality of domain wall encoding established previously~\cite{Chancellor2019,Berwald2023}, which concerns arbitrary pairwise interactions. Instead, we restrict the interaction class and prove that within it $n$ qubits per variable is optimal. Relative to binary encoding, the qubit counts tie at $m = 6$, but binary still cannot express these costs with two-body terms. Between two 3-qubit binary registers, couplers reach only one function in the class in either bit order ($\cos 3\theta_a \cos 3\theta_b$ in natural binary order). Neither bit order can express $\cos(\theta_a - \theta_b)$ using these couplers. For $m \ge 8$, binary uses fewer encoding qubits (e.g., 3 versus 4 at $m = 8$, and 4 versus 8 at $m = 16$), but the same cost limitation holds. %

	More broadly, finding concrete problems to which an encoding or algorithm applies, and connecting them to real-world use cases, is a significant bottleneck~\cite{Dalzell2025} that Babbush \emph{et al.}~\cite{Babbush2026} argue is often undervalued. Part of the difficulty is a knowledge gap between quantum algorithm researchers and domain specialists. Mapping known physics and its mathematical structure onto real-world problems is one way to bridge this gap. In this work, we start from a model of frustrated magnetism, study its encodings and their symmetries, and only then map it to real-world problems and algorithms (Sec.~\ref{sec:discussion}). The result is a compact encoding that matches the symmetries of both the variables and the costs that couple them, and that stores each variable in a collective degree of freedom of interacting spins, the position and orientation of a domain wall. The global structure of the couplings, here a single $\pi$ flux of the Ising bond signs around a ring, then selects which configurations form the ground manifold.
	
	The construction has two aspects. The first is the representation of the cost, where the half-turn symmetry of the codewords determines which angular costs two-body Ising terms can express and how many qubits they need. The second is an algorithm on these registers. In QAOA, the encoding sets the circuit of the cost layer and admits a local mixer that hops the domain wall, while the solution quality also depends on the mixer and the angle schedule. The benchmarks of Sec.~\ref{sec:benchmarks} separate the two aspects by also running the mixer of the twisted ring on binary registers.
	
	\paragraph*{Contributions.}
	The main results, in the order of the manuscript, are the following.
	\begin{enumerate}
		\item \emph{Encoding} (Sec.~\ref{sec:encoding}). An Ising ring of $n$ qubits with a single antiferromagnetic bond, which threads the ring with a $\pi$ flux, has $2n$ degenerate ground states. They are the codewords of the Johnson code and encode the angles $\theta_v = \pi v/n$.
		\item \emph{Linear readout} (Sec.~\ref{sec:readout}). On every codeword, the phase factor $e^{\iu\theta}$ is an exact linear function of the $n$ spins with closed-form coefficients (Proposition~\ref{prop:readout}), and the codewords map to the vertices of a regular $2n$-gon.
		\item \emph{Representability and qubit optimality} (Sec.~\ref{sec:representability}). Two-body terms can express exactly those pairwise costs built only from odd harmonics of each angle, as well as arbitrary single-angle costs. The coefficients follow directly from the values of the target cost (Theorem~\ref{thm:representability}). No encoding with one codeword per value, a separate register for each variable, two-body couplers between registers, and no ancillas realizes this class with fewer than $n$ qubits per variable (Theorem~\ref{thm:optimality}). When $2n$ is a power of two or $n$ is an odd prime, the same bound holds for the first harmonic alone (Proposition~\ref{prop:firstharmonic}).
		\item \emph{Compilation} (Sec.~\ref{sec:compilation}). Complex quadratic programs over $m$-PSK variables, such as MIMO detection, phase synchronization, and phase-only beamforming, compile to at most $n^2$ two-body couplers per pair of variables. When the program has no single-angle costs beyond its linear term, any positive ring strength keeps every ground state of the problem Hamiltonian valid (Remark~\ref{rem:penalty}).
		\item \emph{Algorithms} (Sec.~\ref{sec:algorithms}). A constraint-preserving mixer hops the domain wall and acts on the codewords as the adjacency matrix of the cycle $C_{2n}$, and its symmetric layer takes 18 CNOTs per register at $n = 4$. For even $n$, this layer acts on the codewords exactly as the parity XY mixer of one-hot encoding with its gates in the same order. A circuit with $4n - 7$ CNOTs prepares the uniform superposition of the codewords (Proposition~\ref{prop:prep}).
		\item \emph{Benchmarks} (Sec.~\ref{sec:benchmarks}). In noiseless QAOA simulations of 8-PSK MIMO detection, the twisted ring and one-hot encoding reach the highest mean approximation ratio of the four encodings (twisted ring, one-hot, domain wall, binary) at every tested QAOA depth, and the twisted ring needs only half the qubits and about a third of the CNOTs of one-hot encoding. Replacing the transverse field in binary encoding with the twisted ring mixer yields the same approximation ratios as the twisted ring, demonstrating that the lower ratios with the transverse field originate from the mixer. Binary encoding with this mixer requires fewer qubits and CNOTs and achieves higher approximation ratios at equal CNOT counts. For six and eight variables, however, the twisted ring requires less two-qubit depth and achieves higher approximation ratios at equal two-qubit depth.
	\end{enumerate}
	These results assume variables with an even number $m = 2n$ of equally spaced levels, and the theorems assume cost Hamiltonians with at most two-body terms and no ancilla qubits. The benchmarks compile the higher-order cost terms of binary encoding into two-qubit gates, and they assume noiseless simulation, all-to-all connectivity, the circuits we tested, and linear-ramp QAOA angles tuned separately for each algorithm and depth. Section~\ref{sec:discussion} discusses the results, the dynamics of the mixer, limitations, and further applications. Section~\ref{sec:conclusion} concludes, Appendix~\ref{app:proofs} gives the proofs, Appendix~\ref{app:span} derives the function spaces of the four encodings at $m = 8$, and Appendix~\ref{app:sizes} shows the benchmark figures at $R = 4$ and $R = 8$.
	
	\section{The twisted ring encoding}
	\label{sec:encoding}

	\begin{figure*}[tbp]
		\centering
		\resizebox{\textwidth/2}{!}{
			\begin{tikzpicture}[font=\small]
	
	\node[anchor=west] at (-1,0.75) {(a)};
	\spinchain[shift={(-0.6,0)}]{D,d,d,d,d,u,u,u,u,U}{f}
	
	\node[anchor=west] at (-1,-1.75) {(b)};
	\spinring[shift={(1.1,-3.5)}, name prefix=r8-]{d,d,d,d,u,u,u,u}{f}
	\spinring[shift={(5.8,-3.5)}, name prefix=r8b-]{u,u,u,u,u,u,u,u}{f}
	\node[font=\large] at (3.5,-3.5) {$\Rightarrow$};

	\node[anchor=west] at (-1,-6.4) {(c)};
	\spinring[shift={(1.1,-8.3)}, sb/fill=black!8, name prefix=r8c-]{u,u,u,u,u,u,u,u}{f,f,f,f,f,f,f,a}
	\spinring[shift={(5.8,-8.3)}, sb/fill=black!8, name prefix=r8d-]{d,d,d,u,u,u,u,u}{f,f,f,f,f,f,f,a}
	\node[font=\footnotesize] at (3.45,-8.1) {3 flips};
	\node[font=\Large] at (3.45,-8.6) {$\longrightarrow$};
	\node[font=\large] at (1.1,-8.3) {$\pi$};
	\node[font=\large] at (5.8,-8.3) {$\pi$};
	
	\spinlegend[shift={(-0.5,-11.25)}, font=\footnotesize]
	
\end{tikzpicture}
}
\caption{(a) An open chain of $N = 8$ qubits between two end spins pinned in opposite directions (gray) has exactly one domain wall in each ground state ($\spinUp \ = |0\rangle$ and $\spinDown \ = |1\rangle$). (b) Closing the chain into a ferromagnetic ring creates a second wall on the new bond (left). The two walls sit $4\Jp$ above the doubly degenerate uniform ground states, and they can move together and annihilate (right). (c) Making one bond antiferromagnetic threads the ring with a $\pi$ flux (shaded). The uniform state now holds a single wall on the twist (left), and spin flips move the wall around the ring while the twist stays in place (right).}
\label{fig:twistring}
\end{figure*}
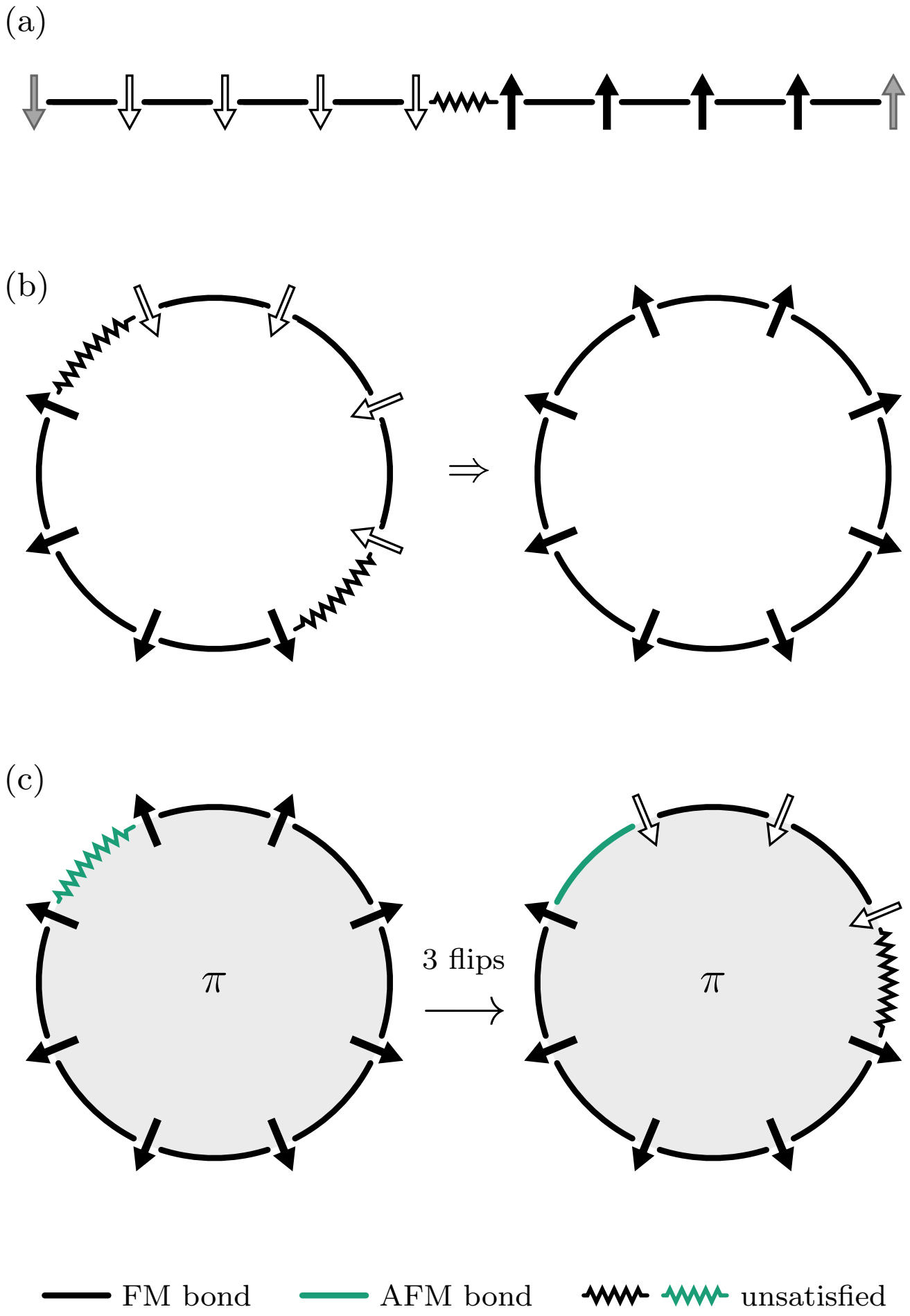
	
	\subsection{Domain walls on an $N$-qubit open chain}
	We begin with the domain wall encoding of Ref.~\cite{Chancellor2019}. Take a chain of $N = m-1$ spins (qubits), labeled $i = 0,\dots,N-1$, and two virtual end spins pinned in opposite directions, which enter as the constants $Z_{-1} = -1$ and $Z_N = +1$ (Fig.~\ref{fig:twistring}(a)). The ferromagnetic Hamiltonian
	\begin{equation}
		\begin{split}
		H_{\mathrm{DW}} &= -\Jp \sum_{i=-1}^{N-1} Z_i Z_{i+1}\\
		&= -\Jp \Big[ \sum_{i=0}^{N-2} Z_i Z_{i+1} - Z_0 + Z_{N-1} \Big]
		\end{split}
		\label{eq:Hdw}
	\end{equation}
	needs only physical couplers and two local fields, which account for the pinned ends. The domain wall is defined by a bond whose two spins are anti-aligned. Due to the ends pointing in opposite directions, every configuration contains an odd number of walls, and the ground states contain exactly one. The $N + 1 = m$ possible positions of the wall encode the $m$ values, where value $v$ has bit 1 on qubits $0,\dots,v-1$ and bit 0 elsewhere. For example, with $N = 4$ qubits, the codewords for $m = 5$ values are $0000, 1000, 1100, 1110, 1111$. A single spin flip either moves a wall by one bond at no energy cost, or creates or annihilates a pair of walls at energy $\pm 4\Jp$~\cite[Sec.~II]{Chancellor2019}. Walls disappear only in pairs, and the last wall can never be removed. %

Costs are assigned through the wall-position indicators
\begin{equation}
\delta_i = \tfrac12(Z_i - Z_{i-1}), \qquad i = 0,\dots,N,
\label{eq:dwcost}
\end{equation}
which, on the codewords, equal 1 when the wall sits at position $i$ and 0 otherwise. Each indicator is linear in the spins, meaning that an arbitrary single-variable cost $\sum_i E_i \delta_i$ is a sum of local fields plus a constant, and an arbitrary two-variable cost $\sum_{ij} E_{ij}\, \delta^{(a)}_i \delta^{(b)}_j$ between registers $a$ and $b$ expands into at most $(m-1)^2$ two-body couplers between the chains~\cite[Sec.~III]{Chancellor2019}. In total, an $m$-valued variable uses $m-1$ qubits, $m-2$ internal couplers, and two end fields. %

\subsection{Closing the chain into an $n$-qubit ring}
Removing the pinned ends and coupling spin $n-1$ back to spin $0$ forms a ring of $n$ spins ($n \ge 3$, such that its $n$ bonds join distinct pairs, Fig.~\ref{fig:twistring}(b)). With every bond ferromagnetic, the Hamiltonian becomes
\begin{equation}
H_{\mathrm{FM}} = -\Jp \sum_{i=0}^{n-1} Z_i Z_{i+1} \qquad (\text{indices mod } n).
\label{eq:Hfm}
\end{equation}
Here, a domain wall would again be defined as a bond joining anti-aligned spins. However, the two ground states of a ferromagnetic loop are the uniform $0\cdots0$ and $1\cdots1$ configurations, which contain no anti-aligned spins or ferromagnetic domain walls. Additionally, domain walls must arise in pairs, as walking once around the ring returns to the starting spin value and requires an even number of sign changes. For instance, a single spin flip on a uniform state creates a domain wall on either side of the flipped spin at a cost of $4\Jp$. Further flips move the two walls around the ring at no cost, until they meet and annihilate. All $n(n-1)$ two-wall configurations therefore lie $4\Jp$ above the uniform states, meaning that a domain wall on this ring is an unprotected excitation rather than a ground state.

\subsection{Adding a twist}
A stable wall ground state is restored by changing the coupling on a single bond from $-J_p$ (ferromagnetic) to $+J_p$ (antiferromagnetic, Fig.~\ref{fig:twistring}(c)). An antiferromagnetic bond favors anti-aligned spins, and the Hamiltonian becomes:
\begin{equation}
\begin{gathered}
\Hring = -\Jp \sum_{i=0}^{n-1} \varepsilon_i\, Z_i Z_{i+1},\\
\varepsilon_0 = \dots = \varepsilon_{n-2} = +1, \quad \varepsilon_{n-1} = -1 .
\end{gathered}
\label{eq:Hring}
\end{equation}
Bond $n-1$, between spins $n-1$ and $0$, is the antiferromagnetic twist. We call an unsatisfied bond a domain wall, and the uniform states $0\cdots0$ and $1\cdots1$ are no longer wall-free despite not containing anti-aligned spins. In each uniform configuration, the spins are aligned across the twist, which makes the twist bond unsatisfied. 

\begin{figure*}[tbp]
\centering
\resizebox{\textwidth}{!}{
\begin{tikzpicture}[font=\small]

\node[anchor=west] at (-1.0,-5) {(a)};
\spinsquare[shift={(0.5,-6.1)},sb/fill=black!8]{u,u,u,u}{f,f,f,a}
\node[font=\footnotesize] at (0.5,-7.2) {$0000$};
\node at (c) {$\pi$};
\spinsquare[shift={(3.0,-6.1)},sb/fill=black!8]{d,u,u,u}{f,f,f,a}
\node[font=\footnotesize] at (3.0,-7.2) {$1000$};
\spinsquare[shift={(5.5,-6.1)},sb/fill=black!8]{d,d,u,u}{f,f,f,a}
\node[font=\footnotesize] at (5.5,-7.2) {$1100$};
\spinsquare[shift={(8.0,-6.1)},sb/fill=black!8]{d,d,d,u}{f,f,f,a}
\node[font=\footnotesize] at (8.0,-7.2) {$1110$};

\spinsquare[shift={(0.5,-9.1)},sb/fill=black!8]{d,d,d,d}{f,f,f,a}
\node[font=\footnotesize] at (0.5,-10.2) {$1111$};
\spinsquare[shift={(3.0,-9.1)},sb/fill=black!8]{u,d,d,d}{f,f,f,a}
\node[font=\footnotesize] at (3.0,-10.2) {$0111$};
\spinsquare[shift={(5.5,-9.1)},sb/fill=black!8]{u,u,d,d}{f,f,f,a}
\node[font=\footnotesize] at (5.5,-10.2) {$0011$};
\spinsquare[shift={(8.0,-9.1)},sb/fill=black!8]{u,u,u,d}{f,f,f,a}
\node[font=\footnotesize] at (8.0,-10.2) {$0001$};

\spinlegend[shift={(0.1,-10.8)}]%

\node[anchor=west] at (9.1,-5) {(b)};
\bondpolygon[shift={(13.5,-7.9)}, sb/radius=2.2cm, sb/start=0]{8}
\node at (v1) [right]       {$0000~(0^\circ)$};
\node at (v8) [above right] {$1000~(45^\circ)$};
\node at (v7) [above]       {$1100~(90^\circ)$};
\node at (v6) [above left]  {$1110~(135^\circ)$};
\node at (v5) [left]        {$1111~(180^\circ)$};
\node at (v4) [below left]  {$0111~(225^\circ)$};
\node at (v3) [below]       {$0011~(270^\circ)$};
\node at (v2) [below right] {$0001~(315^\circ)$};

\end{tikzpicture}
}
\caption{(a) An $n=4$ twisted ring contains $2n=m=8$ degenerate ground states, each corresponding to a valid codeword bitstring (\spinUp\ $= \ket{0}$ and \spinDown\ $= \ket{1}$, with $q_0$ to $q_3$ running clockwise from the upper left). (b) The $m=8$ evenly spaced angles from the twisted ring map to the vertices of an octagon, where the edges are the cycle $C_{2n}$ that the mixer (Sec.~\ref{sec:algorithms}) hops on. The Hamming distance between two codewords equals the number of edges on the shorter path between their values on this cycle.}
\label{fig:ringexample}
\end{figure*}
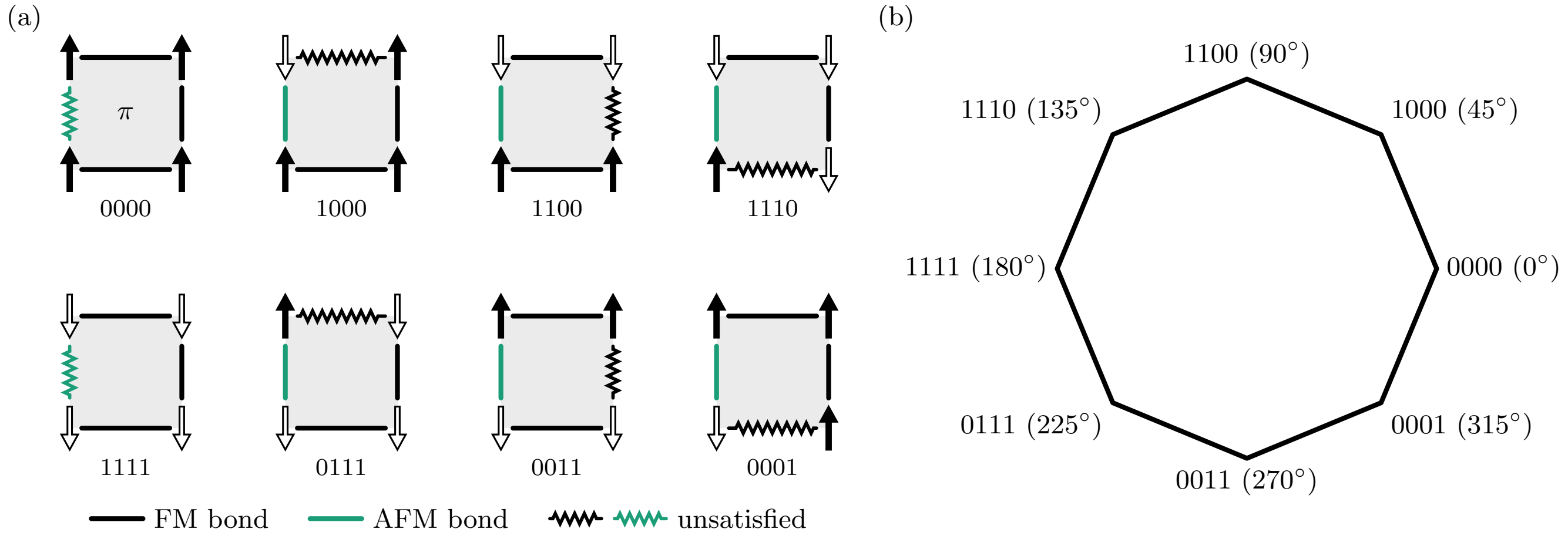

Starting from $0\cdots0$, flipping a single spin at $q_0$ satisfies the twist at bond $n-1$ and makes bond 0 unsatisfied, which moves the unsatisfied bond at no cost (see Table~\ref{tab:ring4} and Fig.~\ref{fig:ringexample}(a)). Under further sequential spin flips, the unsatisfied bond traverses the ring while the antiferromagnetic coupling itself stays on bond $n-1$. Additional walls can be created or annihilated in pairs, but the last one cannot be removed, as the twist keeps the number of unsatisfied bonds odd. 
With the twist, the Hamiltonian defines an Ising ring with antiperiodic boundary conditions, which, in the language of frustration~\cite{Toulouse1977,Villain1977}, is a single frustrated loop. 

\begin{table}[tbp]
\caption{Codewords of the $n = 4$ twisted ring. Each is a ground state with one unsatisfied bond ($f=1$) and energy $E/\Jp = -2$.}
\label{tab:ring4}
\begin{ruledtabular}
\begin{tabular}{cccc}
	$v$ & $\theta_v$ & bits $q_0q_1q_2q_3$ & unsatisfied bond \\
	\hline
	0 & $0^\circ$   & 0000 & 3 ($q_3$--$q_0$, twist)  \\
	1 & $45^\circ$  & 1000 & 0 ($q_0$--$q_1$)  \\
	2 & $90^\circ$  & 1100 & 1 ($q_1$--$q_2$) \\
	3 & $135^\circ$ & 1110 & 2 ($q_2$--$q_3$)  \\
	4 & $180^\circ$ & 1111 & 3 (twist)  \\
	5 & $225^\circ$ & 0111 & 0  \\
	6 & $270^\circ$ & 0011 & 1  \\
	7 & $315^\circ$ & 0001 & 2  \\
\end{tabular}
\end{ruledtabular}
\end{table}

A new feature appears once the wall has traveled around the ring. Every spin has then flipped exactly once, leaving the configuration as the complement of the starting one. A second lap, which flips every spin once more, returns the ring to its original configuration. Thus, the position and orientation of the wall label $2n$ distinct configurations of an $n$-qubit ring, compared with $n+1$ for an open chain of the same length. This double periodicity, the M\"obius structure of the code, is what we leverage to densely encode angles.

The twist is best understood as a property of the ring rather than of any one bond. The bond signs $\varepsilon_i$ act as a $\mathbb{Z}_2$ gauge field, where relabeling $s_i \to -s_i$ flips $\varepsilon_{i-1}$ and $\varepsilon_i$ together. For a spin next to the twist, this moves the antiferromagnetic bond to the neighboring position. This makes the position of the twist an arbitrary choice, and the only gauge-invariant quantity is the product of bond signs $\prod_i \varepsilon_i = -1$, a $\pi$ flux threading the ring. This flux fixes the parity of the number of domain walls and thereby selects the single-wall sector as the ground manifold. Any odd number of antiferromagnetic bonds gives the same flux and is equivalent to a single twist, including the uniform antiferromagnetic ring with an odd number of sites, whose \emph{topological frustration} has been studied in quantum spin chains~\cite{Maric2020NJP,Maric2020CP}. With an even number, the product of bond signs is $+1$, and the ring is gauge-equivalent to the ferromagnetic ring~\eqref{eq:Hfm} with a two-state ground manifold and unprotected wall pairs. %

A related frustrated-ring model with specially chosen non-uniform coupling strengths serves as a benchmark for quantum annealing, as its minimum gap closes exponentially with ring size in its bottleneck regime~\cite{Roberts2020}. Diabatic annealing~\cite{Cote2023}, optimal control~\cite{Wang2025,Arezzo2026}, and counterdiabatic terms~\cite{Thengil2026} have since been used to bypass this gap. The uniform-strength ring, with the same $2n$-fold degenerate ground manifold as here, has also served as a test case for parity-mapped annealing and QAOA~\cite{Wang2026}. However, the parity mapping turns each bond into a qubit and discards the global spin flip that distinguishes the two laps of the wall, leaving only $n$ ground states. In all of these works, the ring is the problem instance and its ground states are the target of the dynamics. Here, the ring encodes a variable, its ground states are the allowed values, and formulation (A) of Sec.~\ref{sec:algorithms} starts in their uniform superposition. Each complete operation of that formulation keeps the state in the span of these ground states. %

\subsection{Formal twisted ring definition}
A twisted ring register consists of $n \ge 3$ qubits $i \in \{0,\dots,n-1\}$, with indices taken mod $n$, and Hamiltonian~\eqref{eq:Hring} with $\Jp > 0$. Spins $s_i = \pm 1$ are the eigenvalues of $Z_i$, with bit $0 \leftrightarrow s = +1$ and bit $1 \leftrightarrow s = -1$. Encoded values are $v \in \Ztn$, with angle $\theta_v = \pi v/n$. The properties below are standard results for a single frustrated Ising loop~\cite{Toulouse1977,Villain1977,Nishimori2001}, which we summarize with the reasoning behind each.

\begin{enumerate}
\item \emph{Energy bookkeeping.} Write $b_i = \varepsilon_i s_i s_{i+1} = \pm 1$. Bond $i$ is satisfied when $b_i = +1$ and contributes $-\Jp$, and unsatisfied when $b_i = -1$ and contributes $+\Jp$. With $f$ unsatisfied bonds,
\begin{equation}
E = -\Jp (n - f) + \Jp f = -n\Jp + 2f\Jp ,
\label{eq:Ef}
\end{equation}
meaning that each unsatisfied bond costs $2\Jp$ relative to a satisfied one.
\item \emph{Parity.} Every spin appears in exactly two bonds, resulting in
$\prod_i b_i = \big(\prod_i \varepsilon_i\big)\big(\prod_i s_i^2\big) = \prod_i \varepsilon_i = -1$.
This makes the number of unsatisfied bonds $f$ odd, with at least one bond always unsatisfied.
\item \emph{Single flips.} For the same reason, flipping $s_i$ toggles exactly $b_{i-1}$ and $b_i$. If both were satisfied, two walls appear and $\Delta E = +4\Jp$. If both were unsatisfied, two walls annihilate and $\Delta E = -4\Jp$. If exactly one was unsatisfied, the wall moves by one bond and $\Delta E = 0$. These are the same three cases as for the open chain.
\item \emph{Ground manifold.} The minimum is $f = 1$, with $E_{\min} = -(n-2)\Jp$. Choosing the unsatisfied bond ($n$ ways) and $s_0$ ($2$ ways) fixes every other spin by walking around the ring, resulting in exactly $2n$ ground states that form the codewords.
\item \emph{Gap.} The next allowed value is $f = 3$, which places every other configuration (i.e., every non-codeword bitstring) at $E \ge E_{\min} + 4\Jp$. The ring alone separates valid from invalid states, and Remark~\ref{rem:penalty} states how large $\Jp$ must be once cost terms are added.
\end{enumerate}

\paragraph*{Codewords and decoding.}
Value $v$ is the ground state reached from $0\cdots0$ by $v$ single flips, each moving the wall by one bond: the step $v \to v+1$ flips qubit $i = v \bmod n$. Explicitly,
\begin{equation}
\begin{alignedat}{2}
s_i(v) &=
\begin{cases}
-1 & i < v,\\
+1 & i \ge v,
\end{cases}
&\quad& 0 \le v \le n,\\
s_i(v) &= -s_i(v-n), && n < v < 2n .
\end{alignedat}
\label{eq:codewords}
\end{equation}
The first $n+1$ codewords, $v = 0,\dots,n$, are exactly the codewords of an open domain wall chain of $n$ qubits, while the remaining $n-1$ are their complements reached on the second lap. After $n$ steps every spin has flipped once, giving $s_i(v+n) = -s_i(v)$. A codeword of Hamming weight $w$ decodes to $v = w$ if bit 0 is 1, and to $v = (2n - w) \bmod 2n$ otherwise.

\paragraph*{Example ($n = 4$).}
Here, $E_{\min} = -2\Jp$ and the wall sits on bond $(v-1) \bmod 4$ (see Table~\ref{tab:ring4} and Fig.~\ref{fig:ringexample}(a)). Two single flips from $v = 1$ ($1000$) illustrate property 3. Flipping $q_1$ gives $1100$ ($v = 2$), where bonds 0 and 1 swap roles and $\Delta E = 0$. Flipping $q_2$ instead gives $1010$, where bonds 1 and 2 both become unsatisfied, resulting in $f = 3$ and $E = +2\Jp = E_{\min} + 4\Jp$, an invalid state.

\section{Linear readout}
\label{sec:readout}

Native hardware interactions are predominantly one- and two-body: $Z$ fields and $ZZ$ couplers on annealers and Ising machines, and single- and two-qubit gates on gate-based devices. For discrete angular optimization, phase costs are built from $x = e^{\iu\theta}$ (single-angle terms, e.g., $\cos\theta = \operatorname{Re} x$) and from products $\bar x_a x_b$ on two registers $a$ and $b$ (pairwise terms, e.g., $\cos(\theta_a - \theta_b) = \operatorname{Re}(\bar x_a x_b)$). If $x$ is a linear function of the spins of a register, single-angle terms that are linear in $x$ become $Z$ fields (Sec.~\ref{sec:representability} treats the other single-angle costs), and pairwise terms built from $\bar x_a x_b$ become $ZZ$ couplers between registers. However, if $x$ needs products of spins inside a register, pairwise costs need higher-order terms. Below, we show that $x$ can be written linearly on the codewords of the twisted ring, meaning that these costs map directly onto native fields and couplers.

\begin{proposition}[Linear readout]
\label{prop:readout}
Let $\omega = e^{\iu\pi/n}$, which gives $x(v) = e^{\iu\theta_v} = \omega^v$. On every codeword,
\begin{equation}
\begin{aligned}
x(v) &= \sum_{i=0}^{n-1} c_i\, s_i(v),\\
c_i &= \tfrac12\,\omega^{i}(1-\omega) = -\iu\,\sin\!\Big(\frac{\pi}{2n}\Big)\,\omega^{\,i+1/2}.
\end{aligned}
\label{eq:readout}
\end{equation}
\end{proposition}

Each coefficient is fixed by one step of the first lap, where the step $v \to v+1$ with $v < n$ flips qubit $i = v$ from $+1$ to $-1$, requiring that $-2c_i$ equal $\omega^{i+1} - \omega^i$. The proposition establishes that these $n$ coefficients also reproduce the initial value and all values on the second lap, because $\omega^n = -1$ matches the antiperiodicity of the codewords. The derivation and proof are given in Appendix~\ref{app:readout}.

The real part of the readout is a known result from digital electronics, where a fixed weighted sum of Johnson-counter outputs produces a sinusoid sampled at the $2n$ counter states~\cite{Davies1969}. For $n = 3$ and $n = 4$, the complex readout itself appears in frustrated magnetism. The triangular Ising antiferromagnet and the fully frustrated square-lattice Ising model are built from frustrated loops of three and four spins. On a single plaquette, their complex order parameters, which have been used in quantum Monte Carlo simulations and quantum annealing experiments~\cite{King2018,Schumm2024,Ali2024}, equal Eq.~\eqref{eq:readout} up to a gauge transformation and a constant factor. In those works, they measure order across a lattice rather than encode a variable.

Physically, each angle variable is a classical XY moment, the unit vector $(\cos\theta, \sin\theta)$. The readout writes this vector as $\sum_i (\operatorname{Re} c_i, \operatorname{Im} c_i)\, s_i$, where each qubit contributes a fixed planar vector with sign $s_i$. Therefore, an XY coupling between two angles, $\cos(\theta_a - \theta_b) = \cos\theta_a\cos\theta_b + \sin\theta_a\sin\theta_b$, expands into Ising couplers $\sum_{ij} \operatorname{Re}(\bar c_i c_j)\, s^{(a)}_i s^{(b)}_j$ between the qubits of the two registers. Geometrically, the readout maps all $2^n$ bitstrings into the same plane as the XY moment, and the convex hull of their images is the zonogon $\{\sum_i \lambda_i c_i : |\lambda_i| \le 1\}$, a Minkowski sum of $n$ segments~\cite[Sec.~7.3]{Ziegler1995}. As the $c_i$ have equal length $\sin(\pi/2n)$ and directions spaced by $\pi/n$, the zonogon is a regular $2n$-gon whose vertices are exactly the images of the $2n$ codewords at $\omega^v$, while every other bitstring maps strictly inside. To see this, maximize the projection of the readout onto a direction $e^{\iu\phi}$. Each spin then takes the sign of $\operatorname{Re}(e^{-\iu\phi} c_i)$, and as the directions of the $c_i$ advance by $\pi/n$ and span less than a half-turn, these signs change at most once along $i = 0,\dots,n-1$, which makes the maximizer a codeword. At most one $\operatorname{Re}(e^{-\iu\phi} c_i)$ vanishes, as no two directions coincide modulo $\pi$, and the maximum is then shared by two neighboring codewords, meaning that no other bitstring reaches the boundary. 

\paragraph*{Example ($n = 4$).} %
With $\omega \approx 0.707 + 0.707\iu$, the coefficients are $c_0 \approx 0.146 - 0.354\iu$, $c_1 \approx 0.354 - 0.146\iu$, $c_2 \approx 0.354 + 0.146\iu$, and $c_3 \approx 0.146 + 0.354\iu$. Each coefficient is $\omega$ times the previous one, $c_{i+1} = \omega c_i$, meaning a rotation by $\pi/n$ at fixed length $\sin(\pi/2n)$. Table~\ref{tab:readout4} lists the readout on every codeword, where $c_i$ enters with a minus sign exactly when bit $i$ is 1. The real parts of the coefficients sum to $1$ and their imaginary parts to $0$, and the readout gives $1$ at $v = 0$ and $1 - 2c_0 \approx 0.707 + 0.707\iu = e^{\iu\pi/4}$ at $v = 1$. Rows 4--7 of Table~\ref{tab:readout4} are rows 0--3 with every sign flipped, which reflects the antiperiodicity. Figure~\ref{fig:ringexample} shows the codewords and the octagon whose vertices they map to.

\begin{table}[tbp]
\caption{Linear readout for $n = 4$.}
\label{tab:readout4}
\begin{ruledtabular}
\begin{tabular}{cccc}
$v$ & bits & $x(v)$ & $\theta_v$ \\
\hline
0 & 0000 & $+c_0+c_1+c_2+c_3$ & $0^\circ$ \\
1 & 1000 & $-c_0+c_1+c_2+c_3$ & $45^\circ$ \\
2 & 1100 & $-c_0-c_1+c_2+c_3$ & $90^\circ$ \\
3 & 1110 & $-c_0-c_1-c_2+c_3$ & $135^\circ$ \\
4 & 1111 & $-c_0-c_1-c_2-c_3$ & $180^\circ$ \\
5 & 0111 & $+c_0-c_1-c_2-c_3$ & $225^\circ$ \\
6 & 0011 & $+c_0+c_1-c_2-c_3$ & $270^\circ$ \\
7 & 0001 & $+c_0+c_1+c_2-c_3$ & $315^\circ$ \\
\end{tabular}
\end{ruledtabular}
\end{table}

\section{What the encoding can express, and why $n$ qubits is optimal}
\label{sec:representability}
Proposition~\ref{prop:readout} makes the single-angle costs $\cos\theta$ and $\sin\theta$ linear in the spins, and this section extends that result to every cost the twisted ring can express with one- and two-body terms. We first sort costs by how they change under a half-turn of the encoded angle and use this to compare four encodings (binary, domain wall, one-hot, twisted ring), as shown in Table~\ref{tab:span}. Theorem~\ref{thm:representability} then gives the coefficients of every expressible cost of two registers in closed form for the twisted ring, and its part~(1), applied to $\cos\theta$ and $\sin\theta$, recovers Proposition~\ref{prop:readout}. Finally, Theorem~\ref{thm:optimality} shows that, under the restrictions stated there, no encoding expresses the same costs with fewer than $n$ qubits per variable.

\begin{table*}[tbp]
\caption{Dimensions of the single-angle costs of an 8-valued angle ($n = 4$ for the twisted ring) that fields alone can express, meaning linear combinations of the spins evaluated on the 8 values (maximum 8 dimensions). In domain wall encoding, the constant term plays the role of the pinned end spins and is needed to express $\cos\theta$ and $\sin\theta$. The twisted ring does not need a constant, as its spins span $\mathcal{A}$, which contains $\cos\theta$ and $\sin\theta$. In the third column, ``in $\Aspace$'' counts the dimensions of the span that lie in $\Aspace$, which set the antiperiodic single-angle costs that fields reach. Couplers between registers depend instead on the rank of the antiperiodic parts of the spins, which Table~\ref{tab:spanranks} of Appendix~\ref{app:span} lists separately.}
\label{tab:span}
\begin{ruledtabular}
\begin{tabular}{lccc}
Encoding & Qubits & What the spins span & $\cos\theta$, $\sin\theta$ linear? \\
\hline
Binary & 3 & 3 of 8 dimensions, 1 in $\Aspace$ & no \\
Binary (Gray code) & 3 & 3 of 8 dimensions, 2 in $\Aspace$ & no \\
Twisted ring & 4 & exactly $\Aspace$ (4 dimensions) & yes \\
Domain wall & 7 & 7 of 8 dimensions (all 8 with a constant) & with a constant \\
One-hot & 8 & all 8 dimensions & yes \\
\end{tabular}
\end{ruledtabular}
\end{table*}

\subsection{Function spaces}
\paragraph*{Single register.} A function $f\colon \Ztn \to \mathbb{R}$ is \emph{antiperiodic} ($f \in \Aspace$) if $f(v+n) = -f(v)$, meaning that it flips sign under a half-turn $v \to v+n$, and \emph{periodic} ($f \in \Pspace$) if $f(v+n) = f(v)$. We denote by $\Pprime \subset \Pspace$ the periodic functions with zero mean, and $\Pspace$ is then the direct sum of the constants and $\Pprime$. Each of $\Aspace$ and $\Pspace$ is fixed by its values on $\{0,\dots,n-1\}$, and therefore has dimension $n$. Every $f$ splits uniquely as $f = f_A + f_P$ with
\begin{equation}
\begin{aligned}
f_A(v) &= \tfrac12\big[f(v) - f(v+n)\big],\\
f_P(v) &= \tfrac12\big[f(v) + f(v+n)\big].
\end{aligned}
\end{equation}

\paragraph*{Example ($m = 8$).}
We compare the four encodings of an 8-valued angle, which the twisted ring stores in $n = 4$ qubits. A real single-angle cost is a list of 8 values, one per angle. The eight real Fourier functions $1$, $\cos\theta$, $\sin\theta$, $\cos 2\theta$, $\sin 2\theta$, $\cos 3\theta$, $\sin 3\theta$, and $\cos 4\theta$, evaluated on the grid, form a basis for the space of such lists (the $\sin 4\theta$ component vanishes, as $\sin 4\theta_v = \sin(\pi v) = 0$ at every grid angle). A half-turn flips the sign of the odd harmonics and leaves the even harmonics unchanged. The four odd harmonics therefore span $\Aspace$, and the constant and the three even harmonics span $\Pspace$. Each spin is itself a function of the encoded value, and a field term $\sum_k h_k s_k(v)$ is a linear combination of these functions. With a spin table $M_{v,k} = s_k(v)$, fields express a cost $f$ exactly when the linear system $Mh = f$ has a solution, and $q$ qubits can therefore express at most $q$ of the 8 dimensions.

Table~\ref{tab:span} lists the result for each encoding, and Appendix~\ref{app:span} derives each row. One-hot fields reach all 8 dimensions, and domain wall fields reach 7, or all 8 with a constant. Binary fields reach only 3 dimensions, only one of which lies in $\Aspace$, and they cannot express $\cos\theta$ or $\sin\theta$. Storing the value as its Gray code, as in the benchmarks of Sec.~\ref{sec:benchmarks}, makes two of the three spins flip under a half-turn, but their span still contains neither $\cos\theta$ nor $\sin\theta$ (Appendix~\ref{app:span}). The twisted ring reaches exactly the 4 dimensions of $\Aspace$, as a half-turn flips every one of its spins. Its fields therefore express every antiperiodic cost, including $\cos\theta$ and $\sin\theta$, with only $n$ qubits.

Additionally, the twisted ring recovers the periodic part with its nearest-neighbor bonds. Each bond $\varepsilon_i Z_i Z_{i+1}$ is a two-body term inside a register, and a product of two spins that both flip under a half-turn does not flip. The $n$ bonds span $\Pspace$, and fields and bond adjustments together express every single-angle cost (parts~(1) and (2) of Theorem~\ref{thm:representability} below). 

\paragraph*{Two registers.} For two registers $a$ and $b$, a function $g(v_a, v_b)$ lies in $\AxA$ if it is antiperiodic in each argument separately, and $\dim(\AxA) = n^2$. Only the spins matter for pairwise costs, as a two-body coupler between registers multiplies one spin from each register. Spanning $\Aspace$ with $n$ spins is therefore what allows the twisted ring to express every pairwise cost in $\AxA$ with only $n$ qubits per register (part~(3) of Theorem~\ref{thm:representability}). Respecting cyclic adjacency alone does not yield this reduction, as one-hot registers with ring or XY mixers also respect it~\cite{Hadfield2019,Wang2020}. Instead, matching the antiperiodicity of the encoding to that of the pairwise costs allows the twisted ring to retain exact two-body representability of these costs with roughly half as many qubits as domain wall or one-hot encoding. The tradeoff is that domain wall and one-hot encodings can also express pairwise costs in $\Aspace\otimes\Pprime$, $\Pprime\otimes\Aspace$, and $\Pprime\otimes\Pprime$, whereas the twisted ring cannot. 

\subsection{Two-register Hamiltonian}
We now give the coefficients that realize each expressible cost. On registers $a$ and $b$, the available terms are fields on each register, adjustments of the ring bonds inside each register, couplers between the registers, and a constant energy offset $E_0$. Together, they form the two-register cost Hamiltonian $H^{(ab)}$ of Eq.~\eqref{eq:Hgeneral}. A problem on $R$ registers adds such terms for every register and every pair of registers, which Sec.~\ref{sec:compilation} carries out for complex quadratic programs. The fields and couplers follow from differences of the target cost on the grid of encoded values $v \in \Ztn$,
\begin{align}
&(\Delta f)(v) = f(v) - f(v+1), \\
&(\Da\Db g)(v_a, v_b) = g(v_a, v_b) - g(v_a+1, v_b) \nonumber\\
&\qquad - g(v_a, v_b+1) + g(v_a+1, v_b+1),
\end{align}
which are the discrete analogs of $-df/dv$ and $\partial^2 g/\partial v_a\,\partial v_b$, but with unit step.

\begin{theorem}[Representability]
\label{thm:representability}
Restrict registers $a$ and $b$ to their codewords and take
\begin{equation}
\begin{split}
H^{(ab)} = E_0 &+ \sum_i h^{(a)}_i Z^{(a)}_i + \sum_i K^{(a)}_i\, \varepsilon_i Z^{(a)}_i Z^{(a)}_{i+1} \\
&+ \sum_i h^{(b)}_i Z^{(b)}_i + \sum_i K^{(b)}_i\, \varepsilon_i Z^{(b)}_i Z^{(b)}_{i+1} \\
&+ \sum_{i,j} J_{ij}\, Z^{(a)}_i Z^{(b)}_j .
\end{split}
\label{eq:Hgeneral}
\end{equation}

\begin{enumerate}
\item \emph{Fields $\leftrightarrow \Aspace$.} Every $f_A \in \Aspace$ is realized exactly by
$h_i = \tfrac12\big[f_A(i) - f_A(i+1)\big]$, $i = 0,\dots,n-1$, and field sums give only functions in $\Aspace$.
\item \emph{Ring-bond adjustments $\leftrightarrow \Pspace$.} Every $f_P \in \Pspace$ is realized exactly by $K_i = -\tfrac12 f_P(i+1)$ together with the constant $E_0 = \tfrac12\sum_{k=0}^{n-1} f_P(k)$, and these terms give only functions in $\Pspace$. Together with (1), every single-register cost $f = f_A + f_P$ is realizable.
\item \emph{Couplers $\leftrightarrow \AxA$.} Every $g \in \AxA$ is realized exactly by $J_{ij} = \tfrac14(\Da\Db g)(i,j)$, $i, j = 0,\dots,n-1$, and coupler sums give only functions in $\AxA$.
\item \emph{Nothing else.} The realizable functions of two registers are exactly $\AxA$ plus functions of $v_a$ alone and of $v_b$ alone. No component in $\Aspace\otimes\Pprime$, $\Pprime\otimes\Aspace$, or $\Pprime\otimes\Pprime$ is reachable.
\end{enumerate}
\end{theorem}

Every coefficient of $H^{(ab)}$ is a first difference (fields), a mixed difference (couplers), a single value (bond adjustments), or a sum of values (the offset $E_0$) of the target on the grid of encoded values. Therefore, compiling a cost for twisted ring encoding requires only evaluating the target without solving a system of linear equations. Examples of unreachable costs are $\cos\theta_a\cos 2\theta_b \in \Aspace\otimes\Pprime$ and $\cos 2(\theta_a - \theta_b) \in \Pprime\otimes\Pprime$. The proof of this theorem is given in Appendix~\ref{app:representability}. Where the ring acts as a penalty, as in annealing or in formulation (B) of Sec.~\ref{sec:qaoa}, the bond adjustments $K_i$ must stay small compared with $\Jp$ for the ring to keep its frustration structure, and Remark~\ref{rem:penalty} makes this quantitative.

\paragraph*{Example ($n = 4$).}
For $\cos\theta_a$, $f_P = 0$ and the fields are $h_i = \sin(\pi/2n)\sin(\pi(i+\tfrac12)/n)$, which evaluate to $h = (0.146, 0.354, 0.354, 0.146)$. For $\cos(\theta_b - \theta_a - \phi)$, the couplers derived in Appendix~\ref{app:representability} are
\begin{equation}
J_{ij} = \sin^2\!\Big(\frac{\pi}{2n}\Big) \cos\!\Big(\frac{\pi(j-i)}{n} - \phi\Big),
\label{eq:Jclosed}
\end{equation}
which at $n = 4$ and $\phi = 0$ gives the symmetric Toeplitz matrix
\begin{equation}
J = \begin{pmatrix}
0.146 & 0.104 & 0 & -0.104\\
0.104 & 0.146 & 0.104 & 0\\
0 & 0.104 & 0.146 & 0.104\\
-0.104 & 0 & 0.104 & 0.146
\end{pmatrix}.
\label{eq:J4}
\end{equation}
The mixed-difference rule of part~(3) gives the same entries directly from four values of the target each, for example $J_{00} = \tfrac14[1 - 0.707 - 0.707 + 1] = 0.146$ and $J_{01} = \tfrac14[0.707 - 1 - 0 + 0.707] = 0.104$.

\paragraph*{Fourier view.}
Many physical costs are specified by their harmonics, which gives Theorem~\ref{thm:representability} a compact reading. Pairwise costs often depend only on the angle difference $\theta_{ab} = \theta_a - \theta_b$ between registers, such as exchange-like alignment, synchronization, and chiral clock coupling~\cite{Ostlund1981,Huse1981}. On the grid $\theta_{ab} = \pi d/n$ with $d = v_a - v_b \in \Ztn$, these costs have the discrete Fourier series
\begin{equation}
g(\theta_{ab}) = \sum_{k \in \Ztn} \hat g_k\, e^{\iu k\theta_{ab}} = \sum_{k \in \Ztn} \hat g_k\, \omega^{kd}.
\end{equation}
Rotating either register by a half-turn shifts $d$ by $n$, and because $\omega^n = -1$, harmonic $k$ picks up a factor $(-1)^k$. As a result, $g(\theta_{ab})$ lies in $\AxA$ exactly when its even harmonics vanish. A constant ($k = 0$) is also realizable as an energy offset, while no other part of a difference cost is a function of one register alone. These results together show that \emph{a difference interaction compiles to two-body couplers if and only if, apart from a constant, it contains only odd harmonics} (odd mod $2n$). Equivalently, once its constant $\hat g_0$ is subtracted, $g$ is antiperiodic with $g(\theta_{ab} + \pi) = -g(\theta_{ab})$, meaning that a half-turn of either register reverses the sign of the cost. Therefore, opposite angles cost the negative of aligned ones. 

In practice, $\cos\theta_{ab}$, $\sin\theta_{ab}$, $\cos 3\theta_{ab}$, and any sum of odd harmonics pass, and such sums can build sharper alignment rewards than a single cosine. In comparison, $\cos 2\theta_{ab}$, $\cos^2\theta_{ab}$, and $|\sin\theta_{ab}|$ fail. For any cost that fails, its antiperiodic part $g_A(\theta_{ab}) = \tfrac12[g(\theta_{ab}) - g(\theta_{ab} + \pi)]$ still compiles exactly. For example, the antiperiodic part of the reward $e^{\kappa\cos\theta_{ab}}$, an unnormalized von Mises distribution from circular statistics~\cite{MardiaJupp2000}, is $\sinh(\kappa\cos\theta_{ab})$.

\paragraph*{Physical picture.}
The encoded variable behaves like a vector order parameter (a dipole or XY moment), which a half-turn reverses. Couplers give vector--vector exchange such as $\cos(\theta_a - \theta_b)$. They cannot give director-type (nematic) interactions such as $\cos 2(\theta_a - \theta_b)$, the analog of biquadratic exchange $(\mathbf{S}_i\cdot\mathbf{S}_j)^2$, which treat parallel and antiparallel alike. With the ring, each such term needs four-body products $Z^{(a)}_i Z^{(a)}_k Z^{(b)}_j Z^{(b)}_l$.

\subsection{Qubit optimality}
Theorem~\ref{thm:representability} shows that $n$ qubits per twisted ring register suffice for every cost in $\AxA$. No encoding with one codeword per value, a separate register for each variable, two-body couplers between registers, and no ancillas can use fewer, even with arbitrary diagonal terms inside each register. Couplers between registers multiply one spin from each register, meaning that realizing every function in $\AxA$ requires $n$ independent antiperiodic directions from each register. With two-body couplers, these directions must come from the antiperiodic parts of individual spins, one per qubit, which takes at least $n$ qubits per register. Theorem~\ref{thm:optimality} makes this argument precise.

\begin{theorem}[Optimality]
\label{thm:optimality}
Encode $\Ztn$ injectively into registers of $q_a$ and $q_b$ qubits, with no ancillas. Allow any diagonal terms inside each register, but couple the two registers only through two-body terms $Z^{(a)}_k Z^{(b)}_l$. If every function in $\AxA$ is realizable between the two registers, then $q_a \ge n$ and $q_b \ge n$.
\end{theorem}

The proof (Appendix~\ref{app:optimality}) projects the realizable functions onto $\AxA$ and counts dimensions. This follows the degrees-of-freedom logic used for domain wall encoding in Refs.~\cite{Chancellor2019,Berwald2023}, applied here to the restricted class $\AxA$.

\begin{corollary}
For $2n \ge 8$, $\lceil \log_2 2n \rceil < n$, and binary encoding therefore cannot realize $\AxA$ under the assumptions of Theorem~\ref{thm:optimality}. The twisted ring attains the bound.
\end{corollary}

At $2n = 6$ the counting argument does not apply ($\lceil\log_2 6\rceil = 3 = n$), but binary still fails. Writing $v$ in binary, the lowest-bit spin is exactly in $\Aspace$ with $(-1)^v = \cos 3\theta_v$, while the other two spins carry nonconstant periodic parts. As these parts are linearly independent, any combination of couplers involving those two bits leaves components in $\Aspace\otimes\Pprime$, $\Pprime\otimes\Aspace$, or $\Pprime\otimes\Pprime$, which no single-variable term can cancel. Of the nine-dimensional class $\AxA$, two-body terms between binary registers therefore reach only $\cos 3\theta_a\cos 3\theta_b$, and in particular, $\cos(\theta_a - \theta_b)$ is not realizable. In Gray-code order, couplers also reach only one function in the class, a fixed mixture of first and third harmonics, and $\cos(\theta_a - \theta_b)$ is again not realizable. In short, binary encoding fails to represent the full class at $2n = 6$ using only two-body couplers because not all of its spins flip sign under a half-turn.

\paragraph*{Quadratic programs.}
Theorem~\ref{thm:optimality} requires every cost in $\AxA$ to be realizable, but many applications use only part of this class. In the complex quadratic programs of Sec.~\ref{sec:compilation}, which include MIMO detection, phase synchronization, and phase-only beamforming, every pairwise term contains only the first harmonic of each angle. For these costs, the dimension count of Theorem~\ref{thm:optimality} requires only two qubits per register, as the matrix of values of $\cos(\theta_a - \theta_b)$ has rank 2 (Remark~\ref{rem:rem_assumptions}). However, a different argument gives a stronger bound for the angle sets used in practice.

\begin{proposition}[First harmonic]
\label{prop:firstharmonic}
Under the assumptions of Theorem~\ref{thm:optimality}, suppose that the first-harmonic cost ${\cos(\theta_a - \theta_b)}$ is realizable between the two registers. Each register must then contain at least $\varphi(2n)$ qubits if $2n$ is a power of two and at least $\varphi(2n)+1$ qubits otherwise, where $\varphi$ is Euler's totient function. In particular, $q_a \ge n$ and $q_b \ge n$ whenever $2n$ is a power of two or $n$ is an odd prime.
\end{proposition}

The rank of the value matrix misses this bound, as it ignores that the spins take only the rational values $\pm 1$. The proof (Appendix~\ref{app:firstharmonic}) shows that each register then has an affine readout of $x$, a constant plus a combination of its spins, and that every power of $\omega$ is a combination of the coefficients of the spins with weights $-1$, $0$, and $1$. These powers span the cyclotomic field $\mathbb{Q}(\omega)$, which has dimension $\varphi(2n)$ over the rational numbers~\cite[Sec.~13.6]{DummitFoote2004}. When $2n$ has an odd prime factor $p$, the $p$-th roots of unity sum to zero, and a parity argument then excludes registers of exactly $\varphi(2n)$ qubits. The bound equals $n$ when $2n$ is a power of two or $n$ is an odd prime, and it lies below $n$ for every other $n$. Therefore, the twisted ring is also qubit-optimal for complex quadratic programs over $2^k$-PSK variables and $k$-bit phase shifters. 

For other angle sets, fewer than $n$ qubits can suffice. For example, at $2n = 12$, a five-qubit code also has an exactly linear readout, with one qubit fewer than the twisted ring and the fewest that Proposition~\ref{prop:firstharmonic} allows. Its codewords for the values 0 to 5 are $00000$, $10000$, $01000$, $00100$, $11010$, and $00110$, and the values 6 to 11 take their complements. However, neighboring values in this code differ in up to four bits. As a result, it lacks the single-flip structure that the twisted ring Hamiltonian and its wall-hopping mixer (Sec.~\ref{sec:algorithms}) rely on.

\section{Compilation}
\label{sec:compilation}

Many optimization problems over discrete angles share one structure: a complex quadratic program over unit-modulus phase factors. This section applies the linear readout of Sec.~\ref{sec:readout} and the representability results of Sec.~\ref{sec:representability} to this class. We first set up the program for $m$-PSK variables stored in twisted ring registers, and Proposition~\ref{prop:readout} then compiles it into the cost Hamiltonian $H_{\mathrm{cost}}$, with fields and couplers in closed form. Adding the ring Hamiltonian of every register gives the problem Hamiltonian $H_P$ for annealers and Ising machines, and Remark~\ref{rem:penalty} bounds the ring strength that keeps its ground states valid. Then, we count the compiled terms and finally show that MIMO detection, phase-only beamforming, the XY gauge glass, and phase synchronization are all instances of this program.

\subsection{$m$-PSK objective setup}
In $m$-PSK, each variable takes one of $m$ equally spaced angles, $\theta_v = 2\pi v/m$, and enters the cost through its phase factor $x = e^{\iu\theta_v} = \omega^v$. The same angle set describes $m$-level phase shifters and $m$-state clock spins. For $m = 2n$, we store each of $R$ such variables in its own twisted ring register of $n$ qubits, labeled $a = 1,\dots,R$, whose value $v_a \in \Ztn$ sets the angle $\theta_a = \pi v_a/n$ and the phase factor $x_a = \omega^{v_a}$. We note that registers may also encode different numbers of levels, as the pair term $\bar x_a x_b$ stays bilinear in the spins for readouts on $n_a$ and $n_b$ qubits, giving $n_a n_b$ exact two-body couplers. In fact, Theorems~\ref{thm:representability} and~\ref{thm:optimality} hold with $n$ replaced by $n_a$ and $n_b$ in the respective arguments, but here we restrict problems to $n_a = n_b = n$.

Collecting the phase factors in the vector $x = (x_1,\dots,x_R)^{\mathsf T}$, we write the objective in the standard form of a complex quadratic program over discrete phases~\cite{ZhangHuang2006,Luo2010}, extended by arbitrary single-angle costs $f_a$,
\begin{equation}
\begin{gathered}
\min_{x \in \{\omega^v\}^R}\; x^{\dagger} Q\, x + 2\operatorname{Re}(u^{\dagger} x) + \sum_{a=1}^R f_a(\theta_a),\\
Q = Q^\dagger.
\end{gathered}
\label{eq:qp}
\end{equation}
The Hermitian matrix $Q \in \mathbb{C}^{R\times R}$ holds the pairwise interactions between variables, the vector $u \in \mathbb{C}^R$ holds a linear term for each variable, and each $f_a$ is any further single-angle cost. Expanding the quadratic form, and using $Q_{ba} = \bar Q_{ab}$ to combine the two off-diagonal entries of each pair, gives
\begin{multline}
x^\dagger Q\, x = \sum_{a} Q_{aa}\,|x_a|^2 + \sum_{a<b} 2\operatorname{Re}\big(Q_{ab}\,\bar x_a x_b\big)\\
= \sum_{a} Q_{aa} + \sum_{a<b} 2|Q_{ab}|\cos\big(\theta_b - \theta_a + \arg Q_{ab}\big).
\label{eq:qpexpand}
\end{multline}
The diagonal entries $Q_{aa}$ are real, and every $|x_a| = 1$, which reduces their contribution to the constant $\sum_a Q_{aa}$. Each off-diagonal entry couples a pair of variables through their angle difference, with strength $|Q_{ab}|$ and phase offset $\arg Q_{ab}$. Likewise, the linear term contributes $2\operatorname{Re}(\bar u_a x_a) = 2|u_a|\cos(\theta_a - \arg u_a)$ for each variable, which acts as a field on that angle.

\subsection{Compiled Hamiltonian}
Proposition~\ref{prop:readout} replaces each $x_a$ by the linear readout $\sum_i c_i Z^{(a)}_i$ of register $a$, and $\bar c_i c_j = \sin^2(\pi/2n)\,\omega^{j-i}$ then gives the fields on register $a$ and the couplers between registers $a$ and $b$ as
\begin{equation}
\begin{aligned}
h^{(a)}_i &= 2\operatorname{Re}\big(\overline{u_a}\, c_i\big),\\
J^{(ab)}_{ij} &= 2\sin^2\!\Big(\frac{\pi}{2n}\Big)\, |Q_{ab}| \cos\!\Big(\frac{\pi(j-i)}{n} + \arg Q_{ab}\Big),
\end{aligned}
\label{eq:compiled}
\end{equation}
which are the closed forms of the difference rules of Theorem~\ref{thm:representability}. For 8-PSK and a real, positive $Q_{ab}$, the couplers are $2Q_{ab}$ times the matrix of Eq.~\eqref{eq:J4}. Each single-angle cost $f_a$ adds the fields of its antiperiodic part to $h^{(a)}_i$ and its periodic part to bond adjustments $K^{(a)}_i$ (parts (1) and (2) of Theorem~\ref{thm:representability}). Together, these terms give the cost Hamiltonian
\begin{equation}
\begin{split}
H_{\mathrm{cost}} &= \sum_{a}\sum_{i} h^{(a)}_i Z^{(a)}_i + \sum_{a}\sum_{i} K^{(a)}_i\, \varepsilon_i Z^{(a)}_i Z^{(a)}_{i+1}\\
&\quad + \sum_{a<b}\sum_{i,j} J^{(ab)}_{ij}\, Z^{(a)}_i Z^{(b)}_j ,
\end{split}
\label{eq:Hcost}
\end{equation}
which equals the objective of Eq.~\eqref{eq:qp} on every assignment of codewords, up to a constant. 

The problem Hamiltonian $H_P$ adds the ring Hamiltonian of every register to the cost,
\begin{equation}
H_P = \sum_{a=1}^{R} \Hring^{(a)} + H_{\mathrm{cost}},
\label{eq:HP}
\end{equation}
and its ground states are the optimal angle assignments, given $\Jp$ of $\Hring$ is large enough (see Remark~\ref{rem:penalty}). Annealers and Ising machines minimize $H_P$ directly, while the constraint-preserving QAOA of Sec.~\ref{sec:algorithms} needs only $H_{\mathrm{cost}}$.

\begin{remark}[Penalty weight]
\label{rem:penalty}
The $4\Jp$ gap of the ring separates valid from invalid states only before cost terms are added. Once $H_{\mathrm{cost}}$ is included, an invalid state potentially has lower total energy if the cost rewards it by more than $4\Jp$. For example, strong fields can pay for an extra pair of walls. Let $C_a$ be the sum of the absolute values of the coefficients of all cost terms that act on register $a$, including its couplers to other registers and any bond adjustments $K_i$. Replacing the bits of an invalid register by any codeword lowers its ring energy by at least $4\Jp$ and changes the cost by at most $2C_a$, as each $\pm1$ product changes by at most 2. Therefore, $\Jp > C_a/2$ for every register guarantees that every ground state of $H_P$ is a valid codeword. This bound is sufficient and conservative.

When every $f_a = 0$, the zonogon of Sec.~\ref{sec:readout} gives a stronger result. On every bitstring, $H_{\mathrm{cost}}$ then equals $2\sum_a \operatorname{Re}(\bar u_a x_a) + 2\sum_{a<b} \operatorname{Re}(Q_{ab}\,\bar x_a x_b)$ with each $x_a$ given by the readout, and with the other registers fixed it is an affine function of $x_a$. This relies on the compiled form of Eq.~\eqref{eq:Hcost}, from which the diagonal of $Q$ has been removed as a constant on the codewords. A different Hamiltonian that agrees with the cost on the codewords, for example one that keeps $Q_{aa}|x_a|^2$ on every bitstring, need not have this property. The minimum of the affine function over the zonogon lies at a vertex, which is a codeword, while every invalid register maps strictly inside. Therefore, replacing an invalid register by that codeword never raises $H_{\mathrm{cost}}$ and lowers the ring energy by at least $4\Jp$, meaning that any $\Jp > 0$ makes every ground state of $H_P$ valid. Domain wall and one-hot encodings have no such guarantee, as their readouts send some non-codewords outside the unit circle, and these can undercut the optimum.
\end{remark}

\subsection{Term count}
We count the terms of $H_{\mathrm{cost}}$ for a dense instance, in which every $u_a$ and every off-diagonal $Q_{ab}$ is nonzero, and with every $f_a = 0$. This means that no angle is preferred beyond the linear term. Each register then carries at most $n$ fields, one per qubit and all $n$ for a generic $u_a$, giving at most $Rn$ fields in total. The $R$ registers form $R(R-1)/2$ pairs, and each pair couples every qubit of one register to every qubit of the other through at most $n^2$ couplers. All $n^2$ are present for a generic complex $Q_{ab}$, and exactly $n$ of them vanish when the phase of $Q_{ab}$ differs from $\pi/2$ by a multiple of $\pi/n$ (Eq.~\eqref{eq:Jclosed}). For example, a real $Q_{ab}$ at even $n$ gives zero couplers at $|j - i| = n/2$, as in Eq.~\eqref{eq:J4}, and an imaginary $Q_{ab}$, as for $\sin(\theta_a - \theta_b)$, gives zero couplers at $j = i$. Combining fields and couplers, a dense instance compiles to at most
\begin{equation}
Rn + n^2\,\frac{R(R-1)}{2}
\label{eq:termcount}
\end{equation}
terms, and none of them acts on more than two qubits. 
A nonzero $f_a$ leaves the number of fields unchanged, as its antiperiodic part adds to the same $n$ fields, but its periodic part adds up to $n$ bond adjustments to register $a$. 

On a sparse interaction graph over $R$ registers with edge set $\mathcal{E}$, the couplers drop to at most $n^2|\mathcal{E}|$. In comparison, domain wall and one-hot encodings both need $(2n-1)^2$ couplers per pair (Table~\ref{tab:resources}). For one-hot encoding, the constraint that exactly one qubit is set allows the cost to omit one of the $2n$ qubits of each register, as the last qubit is set exactly when the other $2n - 1$ are all 0. In general, a qubit can be dropped from every cost only if the other qubits fix its value on every codeword, and none of the other three encodings has such a qubit. Binary encoding at $m = 2^k$ produces the same number of terms as the twisted ring, as its readout $x$ is a sum of $m/2 = n$ spin products. However, these products contain up to $k$ spins in natural binary order and up to $k - 1$ in Gray-code storage, which Sec.~\ref{sec:benchmarks} uses, resulting in terms that act on up to $2k$ or $2k - 2$ qubits (six or four at $m = 8$). 

\begin{table*}[tbp]
\caption{Resources for one $2n$-phase variable. One-hot costs act on only $2n - 1$ of the $2n$ qubits of each register, while the mixer acts on all $2n$.}
\label{tab:resources}
\begin{ruledtabular}
\begin{tabular}{lccc}
Encoding & Qubits & Inter-register couplers per pair & Exact two-body for $\AxA$? \\
\hline
Twisted ring (this work) & $n$ & $n^2$ & yes, optimal \\
Domain wall & $2n-1$ & $(2n-1)^2$ & yes \\
One-hot & $2n$ & $(2n-1)^2$ & yes \\
Binary & $\lceil\log_2 2n\rceil$ & --- & no \\
\end{tabular}
\end{ruledtabular}
\end{table*}

\subsection{Applications}
Several problems from the introduction are instances of Eq.~\eqref{eq:qp}, including the following.
\begin{enumerate}
\item \emph{$m$-PSK MIMO detection.} $R$ transmit antennas each send a symbol $x_a \in \{\omega^v\}$ over a channel $H \in \mathbb{C}^{R'\times R}$ to $R'$ receive antennas (typically $R' \ge R$), which observe $y = Hx + w$ with circularly symmetric white Gaussian noise $w$. Maximum-likelihood detection minimizes $\|y - Hx\|^2 = x^\dagger H^\dagger H x - 2\operatorname{Re}(y^\dagger H x) + \|y\|^2$, which is Eq.~\eqref{eq:qp} with $Q = H^\dagger H$ and $u = -H^\dagger y$. For any number of receive antennas, $Q$ is $R\times R$ and $u$ has $R$ entries, meaning that the problem has one register per transmitted symbol. The constant is $\|y\|^2 + \operatorname{tr}(H^\dagger H)$, and every $Q_{ab}$ is generically nonzero, making the problem dense. The benchmarks of Sec.~\ref{sec:benchmarks} use square channels with $R' = R$.

\item \emph{Phase-only beamforming.} A phased array or an RIS with $R$ elements applies the phase $x_a$ at element $a$, and the field at target $t$ is $g_t^\dagger x$, where the vector $g_t$ absorbs the steering phases and any channel to and from the surface. Maximizing the total power $\sum_t |g_t^\dagger x|^2$ is Eq.~\eqref{eq:qp} with $Q = -\sum_t g_t g_t^\dagger$ and $u = 0$, and suppressing the power toward a set of directions $\tilde g_k$ adds $\sum_k \tilde g_k \tilde g_k^\dagger$ to $Q$. A single target gives a rank-one $Q$, for which the algorithm of Ref.~\cite{Pekcan2024} reaches the optimum in at most $R$ steps, each updating one or a small number of element phases. Multiple targets and nulls can raise the rank of $Q$ beyond one, and these are the cases of interest for the twisted ring encoding.

\item \emph{XY gauge glass and phase synchronization.} The discrete XY gauge glass $-\sum_{(a,b)\in \mathcal{E}} J_{ab}\cos(\theta_a - \theta_b - \phi_{ab})$ has $Q_{ab} = -\tfrac12 J_{ab}\, e^{\iu\phi_{ab}}$ for each edge with $a < b$, $Q_{ab} = 0$ for every other pair, and $u = 0$ (i.e., no fields). Random offsets give the gauge glass~\cite{HuseSeung1990}, and zero or uniform offsets give the ferromagnetic and chiral clock models (Sec.~\ref{sec:discussion}). Angular synchronization~\cite{Singer2011} has the same form, with $\phi_{ab}$ the measured relative phases and $J_{ab}$ their weights. The couplers follow the interaction graph, with $n^2$ per edge.

\end{enumerate}
These are a few examples, and Sec.~\ref{sec:discussion} discusses further problems of this form.

\section{Algorithms}
\label{sec:algorithms}
Section~\ref{sec:compilation} compiled complex quadratic programs into the cost Hamiltonian $H_{\mathrm{cost}}$ on twisted ring registers, and this section builds a QAOA algorithm around it. QAOA prepares a trial state by alternating layers generated by the cost and by a mixer, starting from an easily prepared initial state~\cite{Farhi2014}. For encoded variables, the quantum alternating operator ansatz chooses a mixer and an initial state that keep the state inside the valid codewords, which removes the need for penalty terms~\cite{Hadfield2019}. We first introduce such a mixer for the twisted ring, which moves the domain wall between neighboring codewords, and build its circuit from a product formula (Sec.~\ref{sec:mixer}). We then prepare the uniform superposition of the codewords with $4n-7$ CNOTs (Sec.~\ref{sec:prep}). Finally, we set up QAOA in two formulations, one that preserves the codewords and one that enforces them with a penalty, and fix the signs of the QAOA angles (Sec.~\ref{sec:qaoa}).

\subsection{Wall-hopping mixer}
\label{sec:mixer}
A constraint-preserving mixer must move amplitude between valid assignments without creating invalid bitstrings, and repeated layers must connect every valid assignment to every other~\cite{Hadfield2019}. For the twisted ring, the natural moves are the single spin flips that move the domain wall. On a codeword, qubit $i$ can be flipped at zero ring energy exactly when it borders the domain wall (property 3 of Sec.~\ref{sec:encoding}), and the wall-hopping mixer defined below flips only those qubits.

Let $\sigma_i = \varepsilon_{i-1}\varepsilon_i$, which is $-1$ for the two qubits touching the twist and $+1$ otherwise, and let
\begin{equation}
P_i = \tfrac12(1 - \sigma_i Z_{i-1}Z_{i+1}).
\end{equation}
Then
\begin{equation}
\Hmix = \sum_{i=0}^{n-1} X_i P_i = \frac12 \sum_{i=0}^{n-1} \big( X_i - \sigma_i\, Z_{i-1} X_i Z_{i+1} \big).
\label{eq:mixer}
\end{equation}
The two forms are the same operator, which follows from expanding $X_iP_i$ and using that $X_i$ commutes with $Z_{i\pm1}$. The first, which we call the projector form, describes the action of the mixer, and the second is the Pauli form used for compilation.

Using $s_i^2 = 1$ gives
\begin{equation*}
\sigma_i s_{i-1}s_{i+1} = (\varepsilon_{i-1}s_{i-1}s_i)(\varepsilon_i s_i s_{i+1}) = b_{i-1}b_i.
\end{equation*}
This product is $-1$ exactly when only one of the two bonds at qubit $i$ is unsatisfied, making $P_i$ the projector onto states in which qubit $i$ borders the domain wall. Flipping $s_i$ toggles both $b_{i-1}$ and $b_i$, and swaps which one is unsatisfied, resulting in the wall moving by one bond while the number of walls never changes. Therefore, the mixer $\Hmix$ maps codewords to codewords and invalid states to invalid states.

Each codeword contains one wall bordered by two qubits, where flipping one moves the value to $v-1$ and flipping the other moves it to $v+1$. On the $2n$ codewords, $\Hmix$ is therefore the adjacency matrix of the cycle $C_{2n}$, describing tight-binding hopping of a single particle (the wall) with amplitude $+1$ on a ring of $2n$ sites. Its eigenvectors are plane waves $\psi_k(v) = \omega^{kv}/\sqrt{2n}$ with eigenvalues $2\cos(\pi k/n)$, $k = 0,\dots,2n-1$~\cite{BrouwerHaemers2012}.

\paragraph*{Example ($n = 4$).}
Here $\sigma = (-1, +1, +1, -1)$. For $v = 1$ ($1000$, spins $-+++$), the wall is on bond 0, and Table~\ref{tab:mixer4} gives $\Hmix\ket{1000} = \ket{0000} + \ket{1100}$.

\begin{table}[bp]
\caption{Action of the wall-hopping mixer on $v = 1$ for $n = 4$.}
\label{tab:mixer4}
\begin{ruledtabular}
\begin{tabular}{cccc}
$i$ & $\sigma_i s_{i-1}s_{i+1}$ & $P_i$ & flipping qubit $i$ gives \\
\hline
0 & $(-1)(+1)(+1) = -1$ & 1 & $0000$, $v = 0$ \\
1 & $(+1)(-1)(+1) = -1$ & 1 & $1100$, $v = 2$ \\
2 & $(+1)(+1)(+1) = +1$ & 0 & blocked ($1010$ has three walls) \\
3 & $(-1)(+1)(-1) = +1$ & 0 & blocked ($1001$ has three walls) \\
\end{tabular}
\end{ruledtabular}
\end{table}

\paragraph*{Mixer layer.}
In QAOA, the mixer enters every layer through a mixer layer $U_M(\beta)$ that applies $e^{-\iu\beta\Hmix}$ exactly or approximately, where the mixer angle $\beta$ is a parameter of that layer (Eq.~\eqref{eq:qaoa} below). We call $e^{-\iu\beta X_iP_i}$ the factor of qubit $i$. The factors do not all commute, as the factor of qubit $i$ flips $q_i$, on which the factors of qubits $i \pm 1$ are conditioned. A circuit therefore cannot apply $e^{-\iu\beta\Hmix}$ as a simple product of its factors. The standard approach is a product formula, which splits a Hamiltonian into groups of commuting terms and applies the exponential of each group in turn~\cite{Trotter1959,Suzuki1991}. The result is exact when the groups commute with each other, and otherwise it carries an error that vanishes as $\beta \to 0$.

\begin{figure*}[tbp]
	\centering
	\begin{quantikz}[column sep=0.22cm]
		\lstick{$q_0$} & \qw\gategroup[4,steps=4,style={dashed,rounded corners,inner xsep=1pt},label style={label position=above,yshift=-0.1cm}]{even, $\beta/2$} & \gate{R_x(\beta)} & \qw & \qw & \ctrl{2}\gategroup[4,steps=4,style={dashed,rounded corners,inner xsep=1pt},label style={label position=above,yshift=-0.1cm}]{odd, $\beta$} & \qw & \qw & \ctrl{2} & \qw\gategroup[4,steps=4,style={dashed,rounded corners,inner xsep=1pt},label style={label position=above,yshift=-0.1cm}]{even, $\beta/2$} & \gate{R_x(\beta)} & \qw & \qw & \qw \\
		\lstick{$q_1$} & \targ{} & \octrl{-1} & \ctrl{1} & \targ{} & \qw & \gate{R_x(2\beta)} & \qw & \qw & \targ{} & \octrl{-1} & \ctrl{1} & \targ{} & \qw \\
		\lstick{$q_2$} & \qw & \qw & \gate{R_x(\beta)} & \qw & \targ{} & \ctrl{-1} & \octrl{1} & \targ{} & \qw & \qw & \gate{R_x(\beta)} & \qw & \qw \\
		\lstick{$q_3$} & \ctrl{-2} & \qw & \qw & \ctrl{-2} & \qw & \qw & \gate{R_x(2\beta)} & \qw & \ctrl{-2} & \qw & \qw & \ctrl{-2} & \qw
	\end{quantikz}
	\caption{One symmetric wall-hopping mixer layer for $n = 4$, where $\sigma = (-1, +1, +1, -1)$. Open circles denote control on $\ket{0}$, used for $\sigma_i = -1$. The layer applies the even factors ($i = 0, 2$) with angle $\beta/2$, the odd factors ($i = 1, 3$) with angle $\beta$, and the even factors again with angle $\beta/2$. The two factors of each group need the parity of the same two qubits, which a CNOT writes into $q_1$ for the even factors and into $q_2$ for the odd factors. Both controlled rotations of the group use this parity, and a second CNOT restores the qubit. Each controlled rotation takes two CNOTs, giving 18 CNOTs per layer instead of 24 for six separate factors. Each group as a whole maps codewords to codewords, while the register can hold a non-codeword between the two CNOTs of a group.}
	\label{fig:mixer}
\end{figure*}
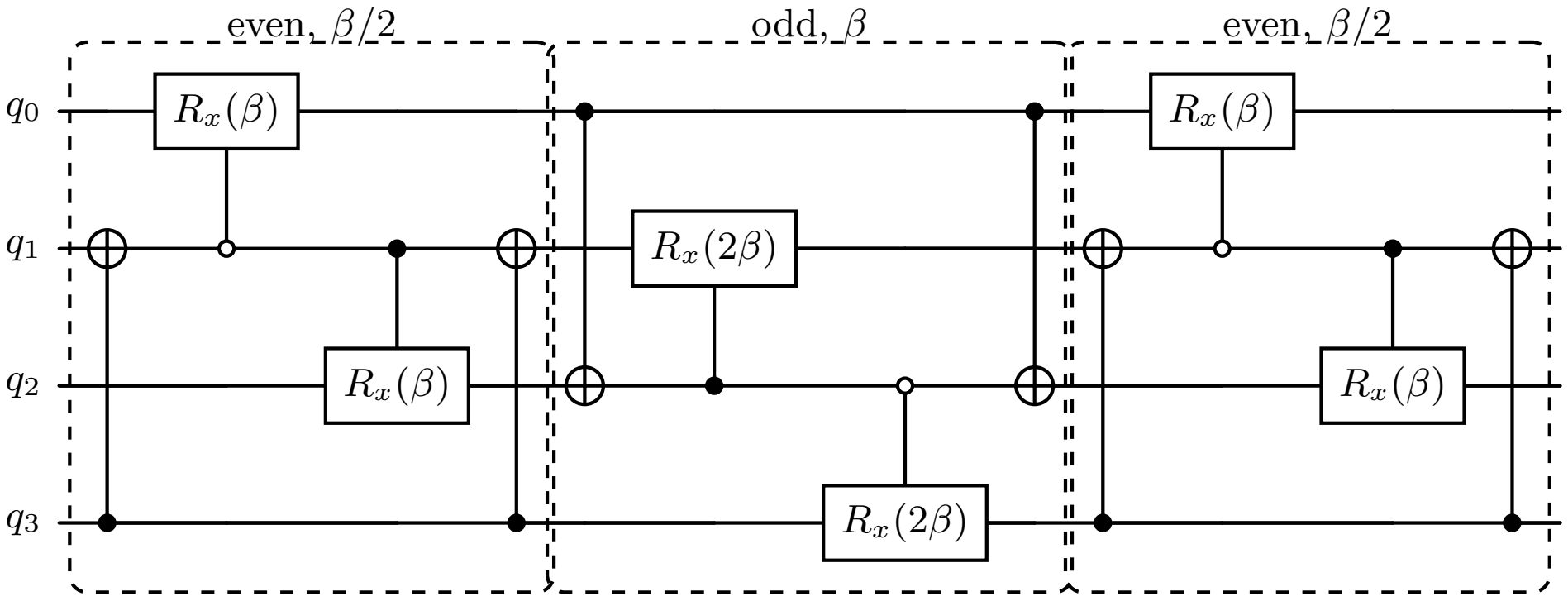

For the wall-hopping mixer, the groups follow from how each factor acts on the codewords. We label the edge between values $v$ and $v+1$ of the cycle $C_{2n}$ by $v$. The factor of qubit $i$ flips $q_i$, which moves the wall between values $i$ and $i+1$ and between values $i+n$ and $i+n+1$, meaning that it hops on edges $i$ and $i+n$. For even $n$, $i$ and $i+n$ are both even or both odd, and no two even qubits are adjacent. The even factors therefore commute with each other and hop on the even edges, and the odd factors commute and hop on the odd edges. Each group is then an exact product of its factors, and a mixer layer applies the two groups in a fixed order. We use the symmetric order of the second-order Trotter--Suzuki formula, also known as Strang splitting~\cite{Strang1968,Suzuki1991}. This symmetric layer applies the even factors with angle $\beta/2$, the odd factors with angle $\beta$, and the even factors again with angle $\beta/2$ (Fig.~\ref{fig:mixer}). The simpler first-order formula~\cite{Trotter1959}, which we call the brick layer after the staggered pattern of its gates, applies the even factors and then the odd factors once with angle $\beta$. Every factor maps codewords to codewords, meaning that both layers keep the state inside the codewords exactly. They differ from $e^{-\iu\beta\Hmix}$ only in how they move amplitude among the codewords, which we quantify below.

\paragraph*{Circuit implementation.}
The term $X_iP_i$ flips qubit $i$ only when its neighbors $q_{i-1}$ and $q_{i+1}$ hold different bits, for $\sigma_i = +1$, or equal bits, for $\sigma_i = -1$. This condition depends only on the parity of the two neighbors, the XOR of their bits. Therefore, the factor of qubit $i$ is an $R_x(2\beta)$ rotation of $q_i$ controlled by that parity. A CNOT from $q_{i-1}$ to $q_{i+1}$ writes the parity into $q_{i+1}$, the controlled rotation acts on $q_i$, and a second CNOT restores $q_{i+1}$. The controlled rotation takes two CNOTs~\cite{Barenco1995}, as the sequence $H$, $R_z(\beta)$, CNOT, $R_z(-\beta)$, CNOT, $H$ on the target. It acts when the parity is 1, as needed for $\sigma_i = +1$, and $X$ gates on the control make it act when the parity is 0, as needed for $\sigma_i = -1$. Each factor then costs four CNOTs, two for the parity and two for the controlled rotation. Inside a factor, the register can briefly hold a non-codeword while $q_{i+1}$ stores the parity, and only the complete factor maps codewords to codewords.

The brick layer applies each of the $n$ factors once and therefore takes $4n$ CNOTs per register. For even $n$, the symmetric layer applies $3n/2$ factors and takes $6n$. For odd $n$, the factors of qubits $n-1$ and $0$ do not commute, and the factor of qubit $n-1$ forms a third group. The symmetric layer then applies the first two groups with angle $\beta/2$ before and after the third, which it applies with angle $\beta$, giving $2n-1$ factors and $8n-4$ CNOTs. The commuting factors of a group can also share their parity when they need the same one. At $n = 4$, both even factors need the parity of $q_1$ and $q_3$, and both odd factors need that of $q_0$ and $q_2$. Neither factor of a group changes these two qubits, meaning that one pair of CNOTs serves both factors (Fig.~\ref{fig:mixer}) and saves two CNOTs each time a group is applied. As a result, at $n = 4$, the symmetric layer takes 18 CNOTs instead of 24, and the brick layer takes 12 instead of 16. For even $n$, the wall borders exactly one even and one odd qubit on any codeword, meaning that exactly one rotation fires in each group, the one that moves the value along the even or odd edge next to it.

\paragraph*{Approximation error.}
We measure how far a layer $U(\beta)$ is from $e^{-\iu\beta\Hmix}$ by the distance
\begin{equation}
d(\beta) = \min_{\phi} \big\| U(\beta) - e^{\iu\phi}\, e^{-\iu\beta\Hmix} \big\| ,
\label{eq:distance}
\end{equation}
where both operators act on the codewords, $\|\cdot\|$ is the operator norm, and the minimum over $\phi$ removes an irrelevant global phase. For every input state, the two output states then differ by at most $d(\beta)$ in norm, and the probability of every measurement outcome changes by at most $d(\beta)$. Over a QAOA circuit on $R$ registers, the cost layers are the same in both cases, a mixer layer on every register deviates by at most $R\,d(\beta)$, and the deviation of the final state is at most the sum of these deviations over the layers. The leading error of a product formula comes from the commutators of its groups~\cite{Childs2021}. For the brick layer, it grows as $\beta^2$, meaning that the layer is accurate to first order in $\beta$. The symmetric order cancels this term and leaves an error that grows as $\beta^3$, making the layer accurate to second order~\cite{Strang1968,Suzuki1991}. On the codewords of the $n = 4$ ring, the symmetric layer has $d = 0.010$ at $|\beta| = 0.3$ and $0.076$ at $|\beta| = 0.6$, compared with $0.088$ and $0.33$ for the brick layer. Doubling $\beta$ therefore multiplies the distance by about 8 for the symmetric layer and by about 4 for the brick layer, but the symmetric layer stays closer to $e^{-\iu\beta\Hmix}$ at both angles.

Neither layer implementation needs to equal $e^{-\iu\beta\Hmix}$ exactly, as both meet the two requirements of a constraint-preserving mixer stated above. The QAOA angles are then tuned for the layer that the circuit applies, and the benchmarks of Sec.~\ref{sec:benchmarks} simulate this layer rather than $e^{-\iu\beta\Hmix}$. The difference is not small at the tuned angles, which reach $|\beta| \approx 1.3$, where $d \approx 0.6$ for the symmetric layer and $1.2$ for the brick layer. However, the choice of layer still affects performance. The brick layer saves a third of the mixer CNOTs, but even with its own tuned angles, it lowers the approximation ratio of the twisted ring for six variables at $p = 2$ from $0.69$ to $0.56$. Therefore, we use the symmetric layer for the comparative benchmarks below (Sec.~\ref{sec:benchmarks}).

\paragraph*{Relation to the domain wall mixer.}
The wall-hopping mixer has close relatives in the two other encodings with constraint-preserving mixers. For open domain wall chains, Ref.~\cite{Chancellor2019} (Eq.~15) uses the two-body mixer $\sum_i (Z_{i-1}X_i - X_iZ_{i+1})$. Its ring analog, $\tfrac12 \sum_i (Z_{i-1}X_i - \sigma_i X_i Z_{i+1}) = \sum_i Z_{i-1} X_i P_i$, applies the same wall hop with an extra sign $Z_{i-1}$. For even $n$, flipping the signs of some codewords removes this sign, as with the bond signs in Sec.~\ref{sec:encoding}~\cite{Zaslavsky1982}, and the two forms have the same spectrum. For odd $n$, the sign cannot be removed, and the top eigenvalue of the two-body form is doubly degenerate. We therefore use the projector form, whose top eigenvector on the codewords is their uniform superposition for every $n$ ($k = 0$ above). On an open chain, the two forms are always equivalent. The projector form that Sec.~\ref{sec:benchmarks} uses for domain wall encoding therefore gives the same QAOA results as the mixer of Ref.~\cite{Chancellor2019}, up to a factor of 2 in the mixer angle, when both apply their factors in the same order and each starts from its own top eigenvector on the codewords.

\paragraph*{Relation to the one-hot XY mixer.}
One-hot encoding has its own constraint-preserving mixer, the XY mixer, which moves the single set qubit between values~\cite{Hadfield2019,Wang2020}. Its ring version moves the set qubit between neighboring values and therefore acts on the one-hot codewords as the same cycle $C_{2n}$. The standard circuit of this ring mixer, the parity ring mixer of Ref.~\cite{Wang2020}, applies $R_{xx}R_{yy}$ gates on the even edges and then on the odd edges, which is the brick order. Applying these gates in the symmetric order instead makes the one-hot layer identical to the twisted ring layer on the codewords. Written in terms of the values, the two encodings also start from the same state, the uniform superposition over all $2n$ values, and have the same cost up to a global phase. As a result, with the same angles, they produce the same distribution over values at every depth. However, the twisted ring produces it with fewer resources. It uses half the qubits of one-hot encoding, and a pair of its registers needs $n^2$ couplers instead of $(2n-1)^2$ (Table~\ref{tab:resources}). At $n = 4$, with two CNOTs per coupler, a cost layer therefore takes 32 instead of 98 CNOTs per pair of registers, about a third. The ratio $n^2/(2n-1)^2$ equals $16/49$ at $n = 4$ and approaches $1/4$ at large $n$. The mixer layer of the twisted ring also takes 18 instead of 24 CNOTs per register, counting two CNOTs for each XY edge of one-hot encoding. For odd $n$, edges $i$ and $i+n$ of each factor are one even and one odd, the even-odd grouping is not available, and the two layers differ.

\subsection{Uniform superposition over codewords}
\label{sec:prep}
The constraint-preserving formulation of QAOA (formulation (A) of Sec.~\ref{sec:qaoa}) starts from the top eigenvector of the mixer on the codewords, which for $\Hmix$ is the uniform superposition of the $2n$ codewords ($k = 0$ in Sec.~\ref{sec:mixer}). For one-hot encoding, the corresponding state is the W state, which has a preparation circuit of linear size~\cite{Bartschi2019Dicke}. Proposition~\ref{prop:prep} gives a circuit of linear size for the twisted ring.

\begin{proposition}[Uniform initial state]
\label{prop:prep}
The following circuit uses no ancillas and $4n-7$ CNOTs, counting two for each controlled rotation, and prepares $(2n)^{-1/2}\sum_{v} \ket{s(v)}$:
\begin{enumerate}
\item Apply $H$ to $q_0$.
\item Apply $R_y(\phi_1)$ to $q_1$, with $\phi_1 = 2\arcsin(1/\sqrt{n})$.
\item For $k = 2,\dots,n-1$: apply $R_y(\phi_k)$ to $q_k$ controlled on $q_{k-1} = 0$, with $\phi_k = 2\arcsin\big(1/\sqrt{n-k+1}\big)$, and then apply $\mathrm{CNOT}(q_{k-1} \to q_k)$.
\item Apply $\mathrm{CNOT}(q_0 \to q_k)$ for $k = 1,\dots,n-1$.
\end{enumerate}
\end{proposition}

The circuit builds the state in two parts. Steps 2--3 put qubits $1,\dots,n-1$ in an equal superposition of the $n$ single-wall strings, which equals a W-type state followed by a prefix-XOR~\cite{Bartschi2019Dicke,RamosCalderer2021} (the transformation from wall to spin variables). Step 4 then attaches the orientation bit $q_0$, which selects between a codeword and its complement. Appendix~\ref{app:prep} proves that the result is the equal superposition of the codewords.

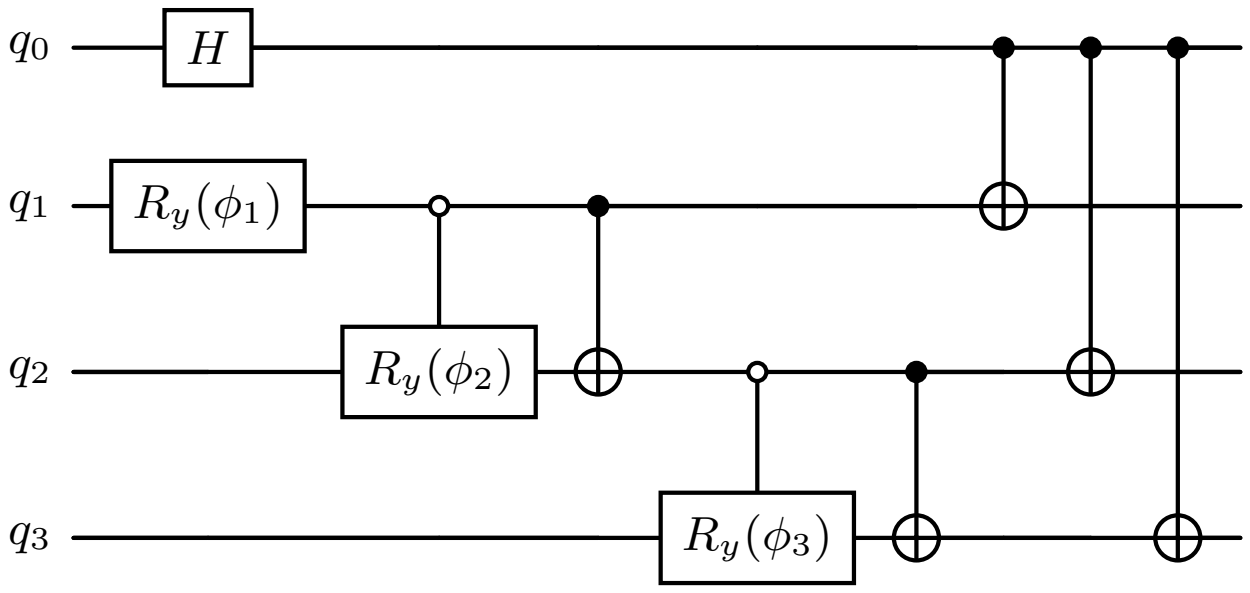
\begin{figure}[tb]
\centering
\begin{quantikz}[column sep=0.25cm]
\lstick{$q_0$} & \gate{H} & \qw & \qw & \qw & \qw & \ctrl{1} & \ctrl{2} & \ctrl{3} & \qw \\
\lstick{$q_1$} & \gate{R_y(\phi_1)} & \octrl{1} & \ctrl{1} & \qw & \qw & \targ{} & \qw & \qw & \qw \\
\lstick{$q_2$} & \qw & \gate{R_y(\phi_2)} & \targ{} & \octrl{1} & \ctrl{1} & \qw & \targ{} & \qw & \qw \\
\lstick{$q_3$} & \qw & \qw & \qw & \gate{R_y(\phi_3)} & \targ{} & \qw & \qw & \targ{} & \qw
\end{quantikz}
\caption{Uniform-superposition preparation for $n = 4$, with $\phi_1 = 60^\circ$, $\phi_2 = 2\arcsin(1/\sqrt3) \approx 70.5^\circ$, and $\phi_3 = 90^\circ$. Open circles denote control on $\ket{0}$.}
\label{fig:prep}
\end{figure}

The CNOT count follows from the steps. Step 3 runs $n-2$ times, and each run uses one controlled $R_y$, which takes two CNOTs as $R_y(\phi_k/2)$, CNOT, $R_y(-\phi_k/2)$, CNOT on the target (with $X$ gates on the control for the open control), and one CNOT. Step 4 adds $n-1$ CNOTs, for a total of $3(n-2) + (n-1) = 4n-7$. Figure~\ref{fig:prep} shows the circuit for $n = 4$, which uses nine CNOTs, five drawn as CNOTs and two inside each of the two controlled rotations.

\subsection{QAOA with the twisted ring}
\label{sec:qaoa}
With the mixer and the initial state in place, we can write QAOA for $R$ registers. Its depth-$p$ state is
\begin{equation}
\begin{split}
\ket{\psi(\gamma,\beta)} &= U_M(\beta_p)\, e^{-\iu\gamma_p H_C} \cdots\\
&\quad \times U_M(\beta_1)\, e^{-\iu\gamma_1 H_C} \ket{\psi_0},
\end{split}
\label{eq:qaoa}
\end{equation}
where layer $k$ applies the phase separator generated by the cost Hamiltonian $H_C$ with angle $\gamma_k$ and then the mixer layer $U_M(\beta_k)$ generated by $H_M$ with angle $\beta_k$~\cite{Farhi2014}. The mixer layer equals $e^{-\iu\beta H_M}$ when the terms of $H_M$ commute, and otherwise a product formula approximates it (Sec.~\ref{sec:mixer}). The encoding admits two choices of $H_C$, $H_M$, and $\ket{\psi_0}$, which differ in how they treat the non-codeword bitstrings.

\emph{(A) Constraint-preserving.} The wall-hopping mixer acts on every register, starting from the uniform superposition of codewords:
\begin{equation}
\begin{aligned}
H_C &= H_{\mathrm{cost}},\\
H_M &= \sum_{a=1}^{R} \Hmix^{(a)},\\
\ket{\psi_0} &= \bigotimes_{a=1}^{R} \frac{1}{\sqrt{2n}} \sum_{v \in \Ztn} \ket{s(v)}_a ,
\end{aligned}
\label{eq:qaoaA}
\end{equation}
where $\ket{\psi_0}$ is prepared by Proposition~\ref{prop:prep} on every register. Here, $U_M(\beta)$ is the symmetric layer of Fig.~\ref{fig:mixer} on every register. The initial state, every complete mixer factor, and every diagonal operator keep the state inside the codewords. Within that subspace, each $\Hring^{(a)}$ equals $E_{\min}$ and contributes only a global phase. Therefore, the phase separator is $H_{\mathrm{cost}}$ alone, the ring couplings never appear in the circuit, and the penalty weight of Remark~\ref{rem:penalty} plays no role. The search space is the $(2n)^R$ valid assignments, and in the absence of noise every measured bitstring is valid.

\emph{(B) Penalty with a transverse field.} The ring can instead act as a penalty, which allows the standard transverse-field mixer. We define the penalty of register $a$ as
\begin{equation}
H_{\mathrm{pen}}^{(a)} = \frac{\Hring^{(a)} - E_{\min}}{2\Jp} = \frac12 \sum_{i=0}^{n-1} \big(1 - \varepsilon_i Z^{(a)}_i Z^{(a)}_{i+1}\big) - 1 ,
\label{eq:Hpen}
\end{equation}
which by Eq.~\eqref{eq:Ef} equals $f - 1$, with $f$ the number of unsatisfied bonds in register $a$, and therefore counts the domain walls beyond the first. It is zero on the codewords and at least 2 on every other bitstring. The QAOA state is again Eq.~\eqref{eq:qaoa}, now with
\begin{equation}
\begin{aligned}
H_C &= H_{\mathrm{cost}} + \lambda \sum_{a=1}^{R} H_{\mathrm{pen}}^{(a)},\\
H_M &= \sum_{a=1}^{R} \sum_{i=0}^{n-1} X^{(a)}_i,\\
\ket{\psi_0} &= \ket{+}^{\otimes Rn},
\end{aligned}
\label{eq:qaoaB}
\end{equation}
where $\lambda > 0$ is the penalty weight. This $H_C$ is $H_P$ of Eq.~\eqref{eq:HP} with $\lambda = 2\Jp$, up to a constant, and Remark~\ref{rem:penalty} gives $\lambda > C_a$ for every register as a sufficient condition for every ground state of $H_C$ to be valid.

The two formulations show the usual tradeoff between penalties and constraint-preserving mixers~\cite{Hadfield2019,Fuchs2022}. Formulation (B) adds the $n$ ring bonds of each register to every cost layer, which take $2n$ CNOTs per register when the cost has no bond adjustments, as in the benchmarks. Otherwise, they merge with the bond adjustments on the same pairs of qubits, and only the bonds without an adjustment can add CNOTs. The mixer and initial state of (B) are single-qubit gates. In comparison, for even $n$, the mixer layer of (A) takes $6n$ CNOTs per register in every layer, reduced to 18 at $n = 4$ by the shared parities, and the initial state takes $4n-7$ once. For $n = 4$, (B) therefore needs 10 fewer CNOTs per register in every layer and 9 fewer per register in the initial state. In return, (B) leaves the codewords. It searches all $2^{nR}$ bitstrings rather than the $(2n)^R$ valid assignments, its samples can contain invalid registers, which must be discarded, and the penalty competes with the objective for the available energy scale (Sec.~\ref{sec:intro}).

\paragraph*{Angle signs.}
The signs of the QAOA angles follow from reading QAOA as a discretized annealing schedule, which starts in an eigenstate of the mixer and ends with the cost~\cite{Farhi2014,Zhou2020}. The initial state of (A) is the top eigenvector of its mixer on the codewords, with eigenvalue $2R$, and that of (B) is the top eigenvector of the transverse field, with eigenvalue $Rn$. For even $n$, the initial state of (A) is also an eigenvector of the symmetric layer, as hopping on disjoint edges that cover every value multiplies the uniform superposition by a phase. For minimization, these initial states are ground states of $-H_M$ (on the codewords for (A)), and an annealing-like schedule therefore has $\gamma_k > 0$ and $\beta_k < 0$. Flipping the signs of all angles gives the same measurement statistics, as $H_C$, $H_M$, and $\ket{\psi_0}$ are real in the computational basis.

\section{Benchmarks}
\label{sec:benchmarks}
We now compare the twisted ring with binary, domain wall, and one-hot encodings in QAOA. The test problem is 8-PSK MIMO detection (Sec.~\ref{sec:compilation}), which is dense and has an exact classical reference. The study compares encodings and does not claim an advantage over classical methods such as sphere decoding~\cite{Agrell2002}, which solve every instance here exactly. Instead, it asks how many circuit resources each encoding needs for the same solution quality, as this sets the problem sizes that fit on current hardware. For each encoding, we use a mixer whose moves connect neighboring values, implement the explicit circuits of Sec.~\ref{sec:setup}, and tune the QAOA angles separately. These are the circuits we tested, and each of them could likely be improved further, meaning that the comparison concerns these circuits rather than the best possible circuit of each encoding. Without noise, every encoding applies the same cost layers to the values, meaning that differences in solution quality come from the mixers and initial states, and from the angles tuned for them, rather than from how the values are stored. To separate the two, we also run binary encoding with the mixer of the twisted ring, which gives the same algorithm on the values and leaves only the resources of the two encodings to compare. We count gates and circuit depth with all-to-all connectivity, which does not depend on a particular device. Routing to specific hardware, the effects of noise, comparisons between QAOA schedules, and other problem classes are left to future work.

Section~\ref{sec:setup} describes the instances, the circuits of the four encodings, the metrics, the angle schedule and its tuning, and the simulation method. We then compare the resources each encoding needs (Sec.~\ref{sec:resources}), its solution quality at fixed QAOA depth (Sec.~\ref{sec:quality}), and the solution quality it reaches for a given circuit resource cost (Sec.~\ref{sec:qualitycost}).

\subsection{Setup}
\label{sec:setup}

\paragraph*{Instances.}
Each instance is the MIMO detection problem of Sec.~\ref{sec:compilation} with $R$ transmit and $R$ receive antennas and a Rayleigh-fading channel, whose entries are independent circularly symmetric complex Gaussians of unit variance. The transmitted symbols are uniform 8-PSK, and the noise variance $\sigma_w^2$ is set by a signal-to-noise ratio $R/\sigma_w^2$ of 10~dB. We tune the angles on ten training instances with $R = 4$ and evaluate them on separate test instances. The test sets hold twenty instances at each of the six sizes $R = 2, 3, 4, 5, 6$, and $8$. The reference for every instance, training and test, is the exact maximum-likelihood solution. We find it by exhaustive search over all $8^R$ assignments, from 64 at $R = 2$ to about $1.7\times10^7$ at $R = 8$. At this signal-to-noise ratio, the maximum-likelihood solution differs from the transmitted symbols in more than half of the test instances from $R = 4$ on (11 of the 20 at $R = 4$, 15 of the 20 at $R = 6$, and 16 of the 20 at $R = 8$). We score QAOA against the maximum-likelihood solution, as it is the best that any optimizer of the cost can find.

\paragraph*{Encodings and circuits.}
All four encodings compile the same cost and use the angle signs of Sec.~\ref{sec:qaoa}, and they differ in their mixers, initial states, and cost-layer circuits. The twisted ring uses formulation (A) with the symmetric mixer layer of Fig.~\ref{fig:mixer}. Binary encoding stores each value as its reflected Gray code, in which neighboring values differ in one bit~\cite{Sawaya2020}, and starts from the uniform superposition. Its transverse-field mixer is an $R_x$ rotation on each qubit and needs no CNOTs. Storing the natural binary digits instead gives the same algorithm on the values, but two CNOTs must then switch each register into Gray order before the $R_x$ rotations and two must switch it back. A transverse field on the natural binary digits, in comparison, connects only half of the neighboring values by single flips, and binary encoding then reaches a lower approximation ratio ($0.71$ instead of $0.78$ at $R = 6$ and $p = 4$, Sec.~\ref{sec:quality}). At $m = 8$, binary encoding has no invalid bitstrings. Domain wall encoding uses the projector form of the wall-hopping mixer on the open chain (the open-chain analog of Eq.~\eqref{eq:mixer}), which acts on the values as a path rather than a cycle, and starts from its top eigenvector on the codewords. Its even and odd factors also form two commuting groups, and its layer uses the same symmetric order. Each factor away from the ends is an $R_x$ rotation controlled on the parity of the two neighbors of its qubit, which takes four CNOTs, and each of the two end factors is controlled on its single neighbor, which takes two. This gives 36 CNOTs per register and layer at $m = 8$. One-hot encoding uses the parity XY ring mixer~\cite{Hadfield2019,Wang2020} in the same symmetric order and starts from the W state~\cite{Bartschi2019Dicke}. Its cost omits one qubit per register, as in Table~\ref{tab:resources}, and each XY edge takes two CNOTs. On the codewords, its circuit behaves identically to that of the twisted ring (Sec.~\ref{sec:mixer}).

The cost layer of binary encoding needs more care, as its terms act on up to four qubits. The standard circuit for a multi-qubit $Z$ rotation computes the parity of its qubits with a ladder of CNOTs, applies an $R_z$ rotation, and uncomputes the parity~\cite{NielsenChuang2010}. A separate ladder for each term would take 400 CNOTs per cost layer at $R = 4$. Instead, we compile all terms on one register, or on one pair of registers, as a single parity network~\cite{Welch2014,Amy2019}. One CNOT from the most significant qubit of each register into the next one first turns these two qubits into the two highest natural binary digits, after which every term contains the most significant qubit of each register it acts on. For a pair of registers, the network writes the parity of the two most significant qubits into one of them and copies it onto one of the other four qubits. These two targets then walk the Gray code of the remaining three qubits at the same time, the second one step ahead of the first, which reaches the parity of every term once. The $R_z$ rotation of each term is applied when its parity is reached, and a second CNOT per register undoes the first after the cost layer. This takes 20 CNOTs per pair of registers, at a two-qubit depth of 12, and 6 per register, or 144 per cost layer at $R = 4$. This is the best binary circuit we found. The second target lets two CNOTs act at each step of the Gray code, which keeps the network shallow for the comparison at equal two-qubit depth in Sec.~\ref{sec:qualitycost}.

Binary registers can also run the mixer of the twisted ring. In the Gray code, the edge between the values $v$ and $v + 1$ of the cycle $C_8$ flips the lowest bit $g_0$ when $v$ is even, and when $v$ is odd it flips $g_1$ if $g_0 = 1$ and $g_2$ if $g_0 = 0$. The two matchings of the cycle are therefore $A_e = X_0$ and $A_o = \tfrac12(1 - Z_0)X_1 + \tfrac12(1 + Z_0)X_2$, and the layer $e^{-\iu\beta A_e/2} e^{-\iu\beta A_o} e^{-\iu\beta A_e/2}$ acts on the values exactly as the symmetric layer of the twisted ring. Its even groups are single $R_x$ rotations, and its odd group consists of two $R_x$ rotations controlled on $g_0$, which take four CNOTs per register and layer. The same construction applies for every $m = 2^K$, where an odd edge flips a higher bit under a condition on the lower ones. With the uniform superposition as its initial state and the cost layer above, this circuit runs the same algorithm on the values as the twisted ring and one-hot encoding. We call it binary encoding with the cycle mixer, and binary encoding without this qualifier uses the transverse field.

\paragraph*{Metrics.}
We score each QAOA state by two metrics. The first is the approximation ratio relative to random guessing
\begin{equation}
r = \frac{E_{\mathrm{rand}} - \langle E \rangle}{E_{\mathrm{rand}} - E_{\mathrm{opt}}},
\label{eq:approxratio}
\end{equation}
where $\langle E \rangle$ is the expected cost of a measured assignment, $E_{\mathrm{opt}}$ is the cost of the reference solution, and $E_{\mathrm{rand}}$ is the mean cost over uniformly random assignments, which equals $\|y\|^2 + \operatorname{tr}(H^\dagger H)$. It is 0 for uniform random guessing and 1 when every shot returns the optimum. We use this form rather than the ratio $E_{\mathrm{opt}}/\langle E \rangle$, as the cost of the optimum is not zero but roughly the noise energy. At the signal-to-noise ratio of the benchmarks, $E_{\mathrm{opt}}$ is typically only a few percent of $E_{\mathrm{rand}}$. That ratio would then average about $0.04$ for random guessing and only about $0.16$ at $r = 0.8$, compressing most states into a narrow range near zero. Equation~\eqref{eq:approxratio} instead fixes random guessing at 0 and the optimum at 1 for every instance, and it does not change when the cost is shifted by a constant or rescaled by a positive factor. 

The second metric is the gain 
\begin{equation}
G = P_{\mathrm{opt}}/P_{\mathrm{rand}},
\end{equation}
the ratio of the probability $P_{\mathrm{opt}}$ of sampling an optimal assignment to the probability $P_{\mathrm{rand}} = N_{\mathrm{opt}}\, m^{-R}$ that random guessing returns one of the $N_{\mathrm{opt}}$ optimal assignments. Every test instance here has a single optimal assignment, meaning that $G = P_{\mathrm{opt}}\, m^R$.

\paragraph*{Angle schedule and tuning.}
QAOA angles can be scheduled and tuned in many ways, and the best choice depends on the problem. For this comparison, we use one simple protocol for all four encodings. We measure $\gamma$ in units of the cost scale, applying $e^{-\iu\gamma_k H_C/\sigma_C}$, where $\sigma_C$ is the standard deviation of the cost over uniformly random assignments. For $m \ge 3$ and $f_a = 0$, the single-angle and pairwise terms of Eq.~\eqref{eq:qp} are uncorrelated, with variances $2|u_a|^2$ and $2|Q_{ab}|^2$, giving
\begin{equation}
\sigma_C^2 = 2\Big( \sum_{a} |u_a|^2 + \sum_{a<b} |Q_{ab}|^2 \Big).
\label{eq:sigmaC}
\end{equation}
This normalization puts the cost layers of different instances and sizes on a common scale, which lets us tune one set of angles at $R = 4$ and reuse it at every size. Such transfer has been observed in other QAOA settings~\cite{Brandao2018,Zhou2020,galda2023similarity}, and instance-independent angle optimization has also been investigated for MIMO detection~\cite{gulbahar2024maximum}. For the schedule, we use a linear ramp, which shifts the weight from the mixer to the cost over the circuit, as in annealing~\cite{Sack2021,MontanezBarrera2024}. We sample the ramp at the midpoint of each layer, which is the average of a continuous linear schedule over that layer, as
\begin{equation}
\begin{gathered}
\gamma_k = \tau_k\, \Delta\gamma, \qquad
\beta_k = -(1 - \tau_k)\, \Delta\beta,\\
\tau_k = \frac{k - 1/2}{p}, \quad k = 1,\dots,p.
\end{gathered}
\label{eq:ramp}
\end{equation}
This is a variant of the schedules of Refs.~\cite{Sack2021,MontanezBarrera2024} that samples $\gamma$ and $\beta$ at the same point of each layer and sets no angle to zero.

For each distinct algorithm on the values and each QAOA depth, we tune one set of angles on the training instances and reuse it unchanged on every test instance. The angles follow the linear ramp of Eq.~\eqref{eq:ramp}, and we tune its slopes $\Delta\gamma$ and $\Delta\beta$ to maximize the mean approximation ratio over the training instances. A grid search over 48 values of $\Delta\gamma$ from $0.25$ to $12$ and 35 values of $\Delta\beta$ from $0.05$ to $3.5$, followed by a Nelder--Mead refinement~\cite{NelderMead1965} in SciPy~\cite{Virtanen2020} with at most 200 iterations and tolerances of $10^{-3}$ in the slopes and $10^{-6}$ in the mean approximation ratio, selects the best slopes found. The tuned slopes differ between encodings. For $p \ge 2$, binary encoding prefers $\Delta\beta$ between $0.6$ and $0.8$, while the twisted ring and domain wall encodings prefer $\Delta\beta$ between $1.2$ and $1.6$. A single shared schedule would therefore favor one encoding over the others.

\paragraph*{Simulation.}
After every complete layer, each QAOA state in this comparison lies in the span of the codewords of its registers, although gates inside a mixer factor can briefly leave it (Sec.~\ref{sec:mixer}). We therefore simulate each state exactly on the $8^R$ codeword assignments rather than on all bitstrings. Each cost layer multiplies every assignment by a phase, and each mixer layer applies the unitary of its Qiskit circuit, restricted to the eight codewords, to every register. This gives exact probabilities without shot noise, and it reaches $R = 8$, where one-hot encoding would use 64 qubits. One-hot encoding and binary encoding with the cycle mixer act on the codewords exactly as the twisted ring does. Therefore, we take their results from those of the twisted ring, with the same angles, after checking that their mixer layers and initial states agree with those of the twisted ring on the codewords to within $10^{-15}$, and we simulate binary encoding with the transverse field and domain wall encoding separately. For every encoding, the computed probabilities agree with a statevector simulation of the full circuit in Qiskit~\cite{JavadiAbhari2024} to within $2\times10^{-15}$ at $R = 2$ and $p = 2$. Sampling the circuits through the sampler primitive of Qiskit IBM Runtime also reproduces the approximation ratio within shot noise.

\subsection{Resources}

\begin{table*}[tbp]
\caption{Resources for 8-PSK MIMO detection on $R$ variables, with all-to-all connectivity. Terms counts the compiled cost terms, with the largest number of qubits in a term in parentheses. Initial state, cost layer, and mixer layer give CNOT counts, and Total is their sum for $p = 1$. Depth is the two-qubit depth of the full $p = 1$ circuit. The circuits are those of Sec.~\ref{sec:setup}, with Gray-code storage and two-target parity networks for binary encoding, with either its transverse-field mixer or the cycle mixer, and symmetric mixer layers for the other three encodings. The counts are for one instance per size and are the same with the tuned angles of every encoding and QAOA depth. Every encoding applies its cost terms in rounds of disjoint register pairs (Sec.~\ref{sec:resources}).}
\label{tab:benchres}
\begin{ruledtabular}
\begin{tabular}{lrrrrrrr}
Encoding & Qubits & Terms & Initial state & Cost layer & Mixer layer & Total & Depth \\
\hline
\multicolumn{8}{l}{$R = 4$} \\
Twisted ring & 16 & 112 (2) & 36 & 192 & 72 & 300 & 48 \\
Binary & 12 & 112 (4) & 0 & 144 & 0 & 144 & 42 \\
Binary, cycle mixer & 12 & 112 (4) & 0 & 144 & 16 & 160 & 46 \\
Domain wall & 28 & 322 (2) & 48 & 588 & 144 & 780 & 76 \\
One-hot & 32 & 322 (2) & 84 & 588 & 96 & 768 & 69 \\
\multicolumn{8}{l}{$R = 8$} \\
Twisted ring & 32 & 480 (2) & 72 & 896 & 144 & 1112 & 80 \\
Binary & 24 & 480 (4) & 0 & 608 & 0 & 608 & 90 \\
Binary, cycle mixer & 24 & 480 (4) & 0 & 608 & 32 & 640 & 94 \\
Domain wall & 56 & 1428 (2) & 96 & 2744 & 288 & 3128 & 132 \\
One-hot & 64 & 1428 (2) & 168 & 2744 & 192 & 3104 & 125 \\
\end{tabular}
\end{ruledtabular}
\end{table*}

\label{sec:resources}
We first compare the resources of the four encodings, which are constant per encoding for generic dense instances of a given size. Table~\ref{tab:benchres} lists them at $R = 4$ and $R = 8$, together with those of binary encoding with the cycle mixer. For each problem size, we count the resources of each circuit on one instance with fixed QAOA angles after transpiling to CNOTs and single-qubit gates in Qiskit at optimization level~1. We obtain the same counts using the tuned angles for each encoding and QAOA depth. At these sizes, the cost layer dominates the CNOT count of every encoding. For the three encodings with only two-body terms (twisted ring, domain wall, and one-hot), the CNOT count of the cost layer is twice the number of couplers per pair times $R(R-1)/2$. As a result, the twisted ring needs about a third of the CNOTs per cost layer of domain wall and one-hot encodings. Binary encoding needs the fewest qubits and compiles the same number of terms as the twisted ring, but its terms act on up to four qubits, as it cannot express the cost with two-body couplers (Sec.~\ref{sec:representability}). With its parity networks, it still needs the fewest CNOTs, about half as many as the twisted ring (608 versus 1112 for the full $p = 1$ circuit at $R = 8$). The cycle mixer adds four CNOTs per register to each layer, or 640 CNOTs for the same circuit. 

The qubit and CNOT counts alone do not set how long a circuit runs or guarantee a better circuit result. Gates on disjoint qubits run in parallel, and we therefore also report the two-qubit depth, the largest number of two-qubit gates on any path through the circuit. It depends on the order in which the commuting cost terms are applied. For every encoding, we apply single-register terms first, followed by inter-register terms in rounds of disjoint register pairs. For the encodings with two-body cost terms, we apply the couplers within each pair in a Latin-square order. For an even number of registers, the cost layers of the twisted ring, domain wall, and one-hot encodings then reach the lower bound on the two-qubit depth of a cost layer with a separate $ZZ$ rotation for each coupler, two layers for each coupler of a qubit.

By this measure, binary encoding loses its lead. Its $p = 1$ circuit at $R = 8$ has a two-qubit depth of 90, or 94 with the cycle mixer, compared with 80 for the twisted ring, 125 for one-hot encoding, and 132 for domain wall encoding. Each binary encoding parity network still applies its CNOTs to only two target qubits, and the networks of different pairs share the most significant qubits. In contrast, the couplers of the other encodings commute and run in parallel on different qubits. The depths in Table~\ref{tab:benchres} include the initial state, which adds 8 to the two-qubit depth of the twisted ring and nothing to that of binary encoding. Per QAOA layer, binary encoding therefore needs 1.25 times the two-qubit depth of the twisted ring at $R = 8$ (90 versus 72) and 1.18 times at $R = 6$ (66 versus 56). The cycle mixer adds four to the two-qubit depth of each layer, as its controlled rotations share the control qubit $g_0$, which gives 1.31 times the depth of the twisted ring per layer at $R = 8$ (94 versus 72) and 1.25 times at $R = 6$ (70 versus 56). Other syntheses of the parity networks, such as depth-optimized circuits for diagonal unitaries~\cite{Zhang2024diagonal}, could reduce this depth further, and we do not claim that ours minimizes it. On hardware with limited connectivity, routing adds SWAP gates that increase the CNOT count and the two-qubit depth by amounts that depend on the coupling map and can differ between encodings. For a specific problem and device, the encodings should therefore be compared after routing their circuits to that device.

\subsection{Solution quality at fixed QAOA depth}
\label{sec:quality}
\begin{figure*}[tbp]
\centering
\includegraphics[width=\textwidth]{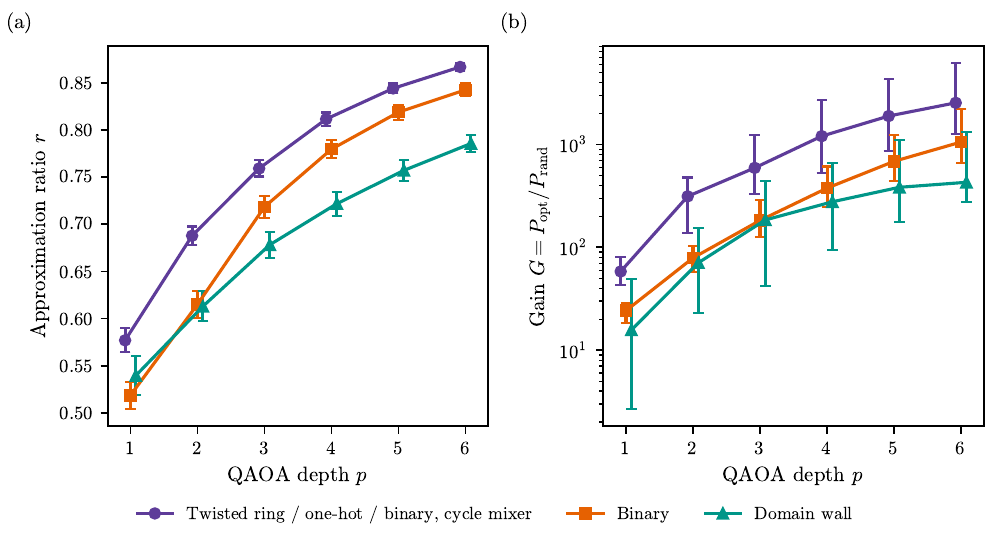}
\caption{Fixed-depth QAOA on 8-PSK MIMO detection with $R = 6$ variables. (a) Mean approximation ratio over twenty test instances, with standard errors. (b) Median gain $G = P_{\mathrm{opt}}/P_{\mathrm{rand}}$ over random guessing, with the interquartile range. The linear-ramp slopes were tuned once per encoding and QAOA depth on ten training instances with $R = 4$. The twisted ring, one-hot encoding, and binary encoding with the cycle mixer give identical results, and Binary denotes binary encoding with the transverse-field mixer.}
\label{fig:quality}
\end{figure*}

Next, we compare the solution quality of the four encodings at the same QAOA depth, using the angles tuned for each encoding. This comparison gives every encoding the same number of cost and mixer layers and asks how much each layer achieves. Table~\ref{tab:fixedp} shows the results on the test instances, which are the same for every encoding and allow paired comparisons. Figure~\ref{fig:quality} additionally displays these results for $R = 6$, and the $R = 4$ and $R = 8$ counterparts are shown in Figs.~\ref{fig:sizes} and~\ref{fig:sizes8} of Appendix~\ref{app:sizes}. Table~\ref{tab:allsizes} in the same appendix lists all six test sizes, from $R = 2$ to $R = 8$. The twisted ring reaches the highest mean approximation ratio at every tested QAOA depth and size. For example, at $R = 6$ and $p = 4$, it reaches $r = 0.81$, compared with $0.78$ for binary and $0.72$ for domain wall encoding. Its median gain is also about three times that of binary encoding, 1205 versus 377, which corresponds to a median probability of sampling the optimum of 0.46\% versus 0.14\%. Twisted ring results at $p = 3$ already come close to binary encoding results at $p = 4$ ($0.76$ versus $0.78$). The ranking is the same at $R = 8$, using the angles tuned at $R = 4$. There, the twisted ring reaches $0.79$ at $p = 4$, compared with $0.75$ for binary and $0.69$ for domain wall encoding. From $p = 3$ on, binary encoding is also ahead of domain wall encoding at every size, by $0.03$ to $0.08$. At $R = 6$ and $p = 4$, the twisted ring leads binary encoding by $0.032$ (95\% confidence interval $0.026$ to $0.038$) and is ahead on all twenty instances. At $R = 4$ and $p = 6$, however, its lead of $0.014$ over binary encoding is within the uncertainty (95\% confidence interval $-0.002$ to $0.030$).

\begin{table*}[tbp]
\caption{Fixed-depth QAOA on 8-PSK MIMO detection at a signal-to-noise ratio of 10~dB. Each entry is the mean approximation ratio $r$ of Eq.~\eqref{eq:approxratio}, with its standard error in the last digits in parentheses, followed by the median gain $G$ over random guessing in brackets. The test sets hold twenty instances at each size. Angles are linear ramps tuned once per encoding and QAOA depth at $R = 4$, and the states are computed exactly on the codewords. The twisted ring, one-hot encoding, and binary encoding with the cycle mixer give identical results and share one row, and Binary denotes binary encoding with the transverse-field mixer.}
\label{tab:fixedp}
\begin{ruledtabular}
\begin{tabular}{llccc}
Encoding & $p$ & $R = 4$ & $R = 6$ & $R = 8$ \\
\hline
Twisted ring / one-hot / binary, cycle mixer & 1 & 0.592(21) [26] & 0.577(13) [58] & 0.557(9) [134] \\
& 2 & 0.699(15) [67] & 0.688(10) [313] & 0.665(7) [1165] \\
& 4 & 0.819(12) [158] & 0.812(7) [1205] & 0.788(8) [7279] \\
& 6 & 0.869(8) [314] & 0.867(4) [2541] & 0.848(7) [24366] \\
\hline
Binary & 1 & 0.533(23) [12] & 0.519(15) [24] & 0.489(10) [52] \\
& 2 & 0.615(25) [25] & 0.615(14) [79] & 0.595(10) [216] \\
& 4 & 0.792(19) [72] & 0.780(9) [377] & 0.748(9) [1463] \\
& 6 & 0.855(15) [151] & 0.843(7) [1056] & 0.814(8) [5415] \\
\hline
Domain wall & 1 & 0.543(18) [9] & 0.540(21) [16] & 0.494(12) [14] \\
& 2 & 0.621(14) [30] & 0.613(16) [71] & 0.567(11) [101] \\
& 4 & 0.718(11) [76] & 0.722(13) [277] & 0.687(10) [1573] \\
& 6 & 0.785(10) [95] & 0.786(9) [429] & 0.757(9) [3415] \\
\end{tabular}
\end{ruledtabular}
\end{table*}

As the twisted ring, one-hot encoding, and binary encoding with the cycle mixer run the same algorithm on the values (Secs.~\ref{sec:mixer} and~\ref{sec:setup}), the twisted ring matches the solution quality of the other two by construction, and the comparison with them concerns resources (Secs.~\ref{sec:resources} and~\ref{sec:qualitycost}). Binary encoding with the transverse field starts from the same uniform superposition of the values as the twisted ring, meaning that the lead of the twisted ring over it at equal QAOA depth comes from the mixer. At $R = 8$, the twisted ring uses half the qubits of one-hot encoding and just over a third of its CNOTs, with about two-thirds of its two-qubit depth (Table~\ref{tab:benchres}).

The linear ramp restricts the angles of every encoding, and it could favor one encoding over another. To test this, we optimize all $2p$ angles on the training instances with the gradient-based optimizer L-BFGS-B~\cite{Byrd1995} for at most 300 iterations. We start from the tuned ramp, as random starting angles often end in poor local optima~\cite{Zhou2020,Sack2021}. This raises the approximation ratio of every encoding for $p \ge 2$, where the ramp has fewer parameters than angles, but leaves the ranking at $R = 6$ unchanged. At $R = 6$ and $p = 4$, the twisted ring then reaches $0.85$, compared with $0.81$ for binary and $0.78$ for domain wall encoding.

\subsection{Solution quality against circuit cost}
\label{sec:qualitycost}
\begin{figure*}[tbp]
\centering
\includegraphics[width=\textwidth]{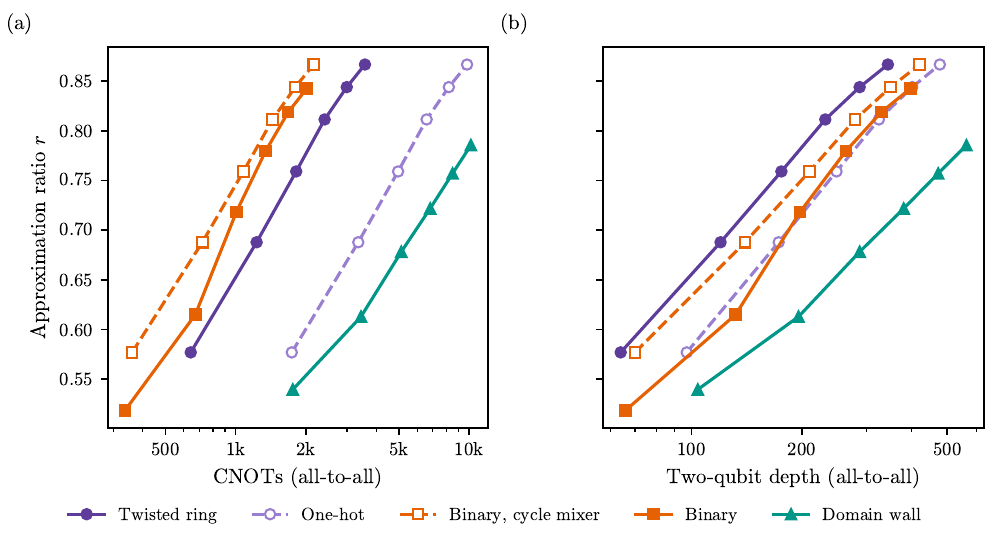}
\caption{Approximation ratio at $R = 6$ for $p = 1, \dots, 6$ against (a) the CNOT count and (b) the two-qubit depth of the full circuit, both with all-to-all connectivity. One-hot encoding and binary encoding with the cycle mixer reach the same approximation ratios as the twisted ring, the first with more CNOTs and more depth and the second with fewer CNOTs and more depth, while domain wall encoding and binary encoding with the transverse field reach lower ratios at every QAOA depth tested. The cost axes are logarithmic, and the differences at equal cost quoted in the text interpolate linearly in the cost itself between neighboring markers.}
\label{fig:cost}
\end{figure*}

The two comparisons above point in different directions for binary encoding, which needs the fewest CNOTs per layer but reaches a lower approximation ratio at each QAOA depth. We therefore compare the encodings at equal circuit cost, using the two measures of Sec.~\ref{sec:resources}. Figure~\ref{fig:cost} places each QAOA depth at its CNOT count and at its two-qubit depth for $R = 6$ ($R = 4$ and $R = 8$ in Figs.~\ref{fig:sizes} and~\ref{fig:sizes8} of Appendix~\ref{app:sizes}). To compare two encodings at the same cost, we interpolate the mean approximation ratio of each linearly in the cost between its tested QAOA depths. These interpolated values describe the tradeoff between quality and cost, but they do not correspond to circuits with a fractional number of layers. At equal CNOT counts (Fig.~\ref{fig:cost}(a)), the smaller CNOT count of binary encoding more than offsets the better quality per layer of the twisted ring, and binary encoding is ahead by $0.03$ to $0.08$ in approximation ratio. For example, binary encoding reaches $r = 0.78$ at $p = 4$ with 1344 CNOTs, and the twisted ring reaches $0.69$ at $p = 2$ with 1230. With the cycle mixer, binary encoding reaches the approximation ratios of the twisted ring with 0.56 to 0.60 times its CNOTs and is ahead by $0.08$ to $0.10$ at equal CNOT counts.

At equal two-qubit depth (Fig.~\ref{fig:cost}(b)), the order of binary encoding and the twisted ring reverses. The twisted ring reaches the highest approximation ratio at every depth, ahead of binary encoding by $0.04$ to $0.09$ with the transverse field and by $0.01$ to $0.04$ with the cycle mixer, whose circuits need 1.09 to 1.22 times the two-qubit depth of the twisted ring at each QAOA depth. Binary encoding with the transverse field and one-hot encoding stay within about $0.02$ of each other, and both are ahead of domain wall encoding. For example, the twisted ring reaches $r = 0.81$ at $p = 4$ with a two-qubit depth of 232, while binary encoding reaches $0.78$ at $p = 4$ with a depth of 264, or $0.81$ at a depth of 280 with the cycle mixer. Among the other encodings, one-hot encoding reaches the quality of the twisted ring with about 2.7 times its CNOTs and 1.4 to 1.5 times its two-qubit depth, and domain wall encoding needs the most CNOTs for a given quality. At $R = 8$, binary encoding is likewise ahead at equal CNOT counts and the twisted ring at equal two-qubit depth (Fig.~\ref{fig:sizes8}). At $R = 4$, binary encoding is also ahead at equal CNOT counts, but its circuits are about as deep as those of the twisted ring at each QAOA depth. The lead of the twisted ring at equal two-qubit depth is then close to its lead at equal QAOA depth, which falls within the uncertainty at $p = 6$ (Sec.~\ref{sec:quality}).

For a fixed budget, one can instead compare the best tested circuit of each encoding that fits within it, without interpolation. With a budget of two-qubit depth, the twisted ring is then ahead of binary encoding with the transverse field at every budget within the tested range, by $0.025$ to $0.169$ at $R = 6$ and by $0.040$ to $0.176$ at $R = 8$, and ahead of or level with binary encoding with the cycle mixer. At a budget equal to the depth of the twisted ring at $p = 4$, the twisted ring fits four layers and binary encoding with the cycle mixer fits three, and the twisted ring is ahead by $0.052$ at both $R = 6$ and $R = 8$ (95\% confidence intervals $0.047$ to $0.058$ and $0.048$ to $0.056$), on all twenty instances at both sizes. With a CNOT budget, binary encoding with the cycle mixer is ahead of or level with the twisted ring at every budget, while with the transverse field the order depends on which QAOA depths fit. At $R = 6$ and 642 CNOTs, for example, the twisted ring fits one layer and reaches $r = 0.58$, while binary encoding fits one layer but not two and reaches $0.52$. At $R = 4$, binary encoding with the transverse field is also ahead at some depth budgets (Appendix~\ref{app:sizes}). These depths depend on how the binary cost layer is synthesized, and syntheses that target depth more aggressively than ours could narrow the gap at equal two-qubit depth. Overall, whether the CNOT count or the two-qubit depth matters more depends on whether gate errors or decoherence dominate on a given device, which studies with noise can settle.

\paragraph*{Code availability.}
The code for every result in this section uses Qiskit~2.5, Qiskit Aer~0.17, and Qiskit IBM Runtime~0.50 and will be made available upon acceptance of the manuscript. Its package builds the encodings and their QAOA circuits in Qiskit and runs them through the sampler interface. It includes a walkthrough notebook for each encoding on MIMO detection and on the XY gauge glass of Sec.~\ref{sec:compilation}. A separate folder reproduces this section. One script regenerates the tuned angles, the test results, and the gate counts, and a second script draws Figs.~\ref{fig:quality}--\ref{fig:sizes8} and Tables~\ref{tab:benchres}, \ref{tab:fixedp}, and~\ref{tab:allsizes} from them, and it computes the paired differences, the differences at equal circuit cost and at fixed budgets, and the ranks of Appendix~\ref{app:span} quoted in the text. A notebook in the same folder collects the mixer-layer distances of Sec.~\ref{sec:mixer}, the light cones and mixer gaps of Sec.~\ref{sec:discussion}, the checks of the simulation, and the variants cited in the text. The circuit diagrams of Figs.~\ref{fig:mixer} and~\ref{fig:prep} were drawn with quantikz~\cite{Kay2018quantikz}.

\section{Discussion}
\label{sec:discussion}
\paragraph*{Reading the benchmarks.}
For even $n$, the twisted ring and one-hot encoding with the parity ring mixer implement the same QAOA on the codewords when both apply their mixer factors in the same order (Sec.~\ref{sec:mixer}), and their approximation ratios are therefore equal by construction. In the absence of noise, the two implementations differ only in their circuit resource requirements. As a result, noiseless QAOA results for one-hot encoding with this mixer carry over to the twisted ring with half the qubits, provided that the problem lies in the class of Theorem~\ref{thm:representability} and both use the same initial state on the values and the same QAOA angles. In the benchmarks, the twisted ring also requires roughly a third of the CNOTs of one-hot encoding. The gate savings depend on how the initial state and cost layer are synthesized, as well as on the form of the single-angle costs. Nonconstant even harmonics of these costs require two-body terms in the twisted ring but only single-qubit fields in one-hot encoding.

Whenever $m$ is a power of two, as in the benchmarks, binary encoding with the cycle mixer also implements the same algorithm. In contrast, binary encoding with the transverse-field mixer and domain wall encoding implement different algorithms, both yielding lower mean approximation ratios than the twisted ring at every tested depth. The equivalence obtained by switching to the cycle mixer shows that the lower approximation ratios of transverse-field binary QAOA arise from the choice of mixer rather than the encoding itself. For the circuits tested, the interpolated curves favor binary encoding with either mixer at equal CNOT counts, but favor the twisted ring at equal two-qubit depth for six and eight variables. However, when comparisons are restricted to integer QAOA depths under a fixed CNOT budget, binary encoding with the transverse-field mixer can fall behind the twisted ring (Sec.~\ref{sec:qualitycost}).

Gate-model QAOA itself favors binary encoding, as two-qubit gates implement its multi-qubit cost terms exactly, at the price of additional CNOTs. The number of these CNOTs depends on how the terms are synthesized. With a separate CNOT ladder for each term, the cost layer of binary encoding at $R = 4$ would take 400 CNOTs instead of 144, more than a full layer of the twisted ring, which takes 264 with its mixer (Table~\ref{tab:benchres}). Annealers and Ising machines instead implement the cost Hamiltonian directly with fields and two-body couplers, where binary encoding needs auxiliary qubits, and typically penalty terms, to express these costs (Sec.~\ref{sec:intro} and Remark~\ref{rem:rem_assumptions}). In contrast, the twisted ring needs no auxiliary qubits, and its ring term keeps every ground state valid at any positive strength when every $f_a = 0$ (Remark~\ref{rem:penalty}).

The benchmarks stop at six QAOA layers, while larger problems may require more layers to obtain high-quality solutions. The circuit requirements are already substantial at shallow depths, as even two layers of the twisted ring at $R = 6$ require 1230 CNOTs with all-to-all connectivity. For the circuit syntheses considered here, the CNOT savings over domain wall and one-hot encodings accumulate with each additional QAOA layer, as do the two-qubit depth savings over binary encoding with either mixer at $R = 6$ and $R = 8$.

\paragraph*{Mixer dynamics.}
The mixers of the four encodings also differ in how they move amplitude between values. On the codewords, the exact mixer of each twisted ring register is a continuous-time quantum walk of the wall on the cycle $C_{2n}$ (Sec.~\ref{sec:mixer}), which its plane-wave eigenvectors make exactly solvable. Starting from the value $0$, the evolution $e^{-\iu\beta\Hmix}$ gives the value $v$ the amplitude
\begin{equation}
\psi_v(\beta) = \sum_{w \in \mathbb{Z}} (-\iu)^{v + 2nw} \mathcal{J}_{v + 2nw}(2\beta),
\label{eq:bessel}
\end{equation}
where $\mathcal{J}_d$ is the Bessel function of the first kind of order $d$, and the sum over $w$ counts the windings around the ring. On an infinite line, only the term $w = 0$ remains, and the amplitude spreads ballistically~\cite{Konno2005}, with a front that advances by two values per unit of $|\beta|$. On the ring, the front therefore reaches the opposite angle, $n$ values away, at $|\beta| \approx n/2$.

For even $n$, the twisted ring mixer layer of Sec.~\ref{sec:mixer} instead alternates between groups that hop on the even and odd edges of the cycle, as in a staggered quantum walk with Hamiltonians~\cite{Portugal2017}. This factorization imposes a strict light cone. Each group moves amplitude by at most one value, and the final even group of one symmetric layer and the initial even group of the next act on the same pairs of values, with only a diagonal cost layer between them. Thus, after $p$ symmetric layers, amplitude initially localized at one value can propagate by at most $2p+1$ edges and occupies at most $4p+2$ values. The opposite angle becomes reachable only when $p \ge (n-1)/2$, corresponding to two layers at $n=4$. On the open path of domain wall encoding with the same $2n$ values, amplitude from one endpoint requires $n-1$ layers to reach the other, corresponding to three layers at $m=8$. Therefore, the cycle requires about half as many layers as the path for amplitude to propagate between its most distant values. Both counts grow linearly with $n$. More generally, any mixer built from a fixed number of stages of disjoint hops between neighboring values requires at least a number of layers linear in $n$ for amplitude to reach all values from a single starting value, meaning that finer angular discretizations require more layers. In contrast, the exact mixer $e^{-\iu\beta\Hmix}$ has no strict light cone. A single application at a generic nonzero $\beta$ produces nonzero amplitude at every value, although the propagation front advances ballistically. The transverse-field mixer of binary encoding has no light cone either, as one layer rotates every bit, but its single flips also connect values that are not neighbors on the circle. These bounds characterize the spread of initially localized amplitude, not the QAOA depth required to optimize a cost starting from the uniform superposition.

The spectral gap of the twisted ring mixer provides another indication of how finer angular discretizations may affect QAOA. The gap between its two largest eigenvalues on the codewords, $2 - 2\cos(\pi/n) \approx (\pi/n)^2$, closes as $n^{-2}$. In the adiabatic picture of QAOA~\cite{Farhi2014}, this suggests that finer angular discretizations may require more layers, although the relevant adiabatic gap depends on the full interpolating Hamiltonian. The ring mixer of one-hot encoding has the same gap, whereas the path of domain wall encoding has a smaller one (0.35 instead of 0.59 at $m = 8$). With the cycle mixer, binary registers apply the layer of the twisted ring and share its light cone and spectral gap.

\paragraph*{Scaling and simulation limits.}
The twisted ring uses $m/2$ qubits per variable, a linear growth that it shares with domain wall and one-hot encodings, while binary encoding grows as $\log_2 m$. A dense instance generically requires $n^2$ couplers per pair of registers (Eq.~\eqref{eq:termcount}), giving $n^2 R(R-1)$ CNOTs per cost layer for the inter-register couplers when each is implemented with two CNOTs, as in our circuits. This quadratic growth in both the number of levels and the number of variables is also present in the domain wall and one-hot formulations considered here, which use $(m-1)^2$ couplers per pair for generic dense instances. For first-harmonic costs, the coefficients also shrink with $n$ relative to the cost, as $\sin(\pi/2n)$ for the fields and as $\sin^2(\pi/2n)$ for the couplers (Sec.~\ref{sec:representability}). These are the same sizes as in domain wall encoding, meaning that finer angles need finer control of the coefficients on analog hardware such as annealers and Ising machines.

The simulations of Sec.~\ref{sec:benchmarks} reach $R = 8$ because every QAOA state lies in the span of the codewords after each layer, where it has one amplitude per assignment, $(2n)^R$ in total, or about $1.7\times10^7$ at $R = 8$. The exhaustive search for the reference solution visits as many assignments. A statevector simulation of the full circuit stores one amplitude per bitstring instead, $2^{32}$ at $R = 8$ for the twisted ring, or 64~GiB in double precision, and $2^{64}$ for one-hot encoding. The number of levels enters the codeword simulation only through the base $2n$, as each layer keeps every register in the span of its $2n$ codewords. The optimization instances considered here remain tractable for classical solvers, and as stated in Sec.~\ref{sec:benchmarks}, the comparison concerns the encodings rather than an advantage over classical methods.

\paragraph*{Noise and hardware.}
The encodings also differ in how they respond to noise. In the twisted ring, domain wall, and one-hot encodings, noise can produce measurement outcomes outside the code space, which can be identified and discarded by post-selection. Not all errors are detectable, however. From a codeword of the twisted ring, the two single-bit flips adjacent to the wall lead to neighboring codewords, changing the angle by only one step, $\pi/n$, whereas the remaining $n-2$ single-bit flips produce invalid bitstrings. Domain wall encoding similarly fails to detect flips that move its wall, while one-hot encoding detects every single-bit flip of a codeword. In contrast, binary encoding at $m = 8$ has no invalid bitstrings and cannot detect errors this way. Furthermore, a single-bit flip can change the angle by up to three steps in Gray-code storage or by a half-turn when flipping the most significant bit in natural binary order. How these differences affect solution quality depends on the noise characteristics of the device, and we leave this comparison to future work.

Like domain wall encoding, the twisted ring is compatible with NDAR~\cite{Maciejewski2025,Hadfield2026NDAR}. For NDAR with an all-zeros noise attractor, the attractor is already a valid codeword ($v = 0$) of every twisted ring register, and the bit flips that remap the best solution onto it are relabelings $s_i \to -s_i$ that keep the $\pi$ flux (Sec.~\ref{sec:encoding}). Therefore, the remapped register is again a twisted ring, and a hardware experiment could remap between rounds without adding two-qubit gates. On annealers and Ising machines, any $\Jp > 0$ keeps every ground state valid when every $f_a = 0$ (Remark~\ref{rem:penalty}). Whether the choice of ring strength affects the ability of annealing to reach these ground states is left to future work. As in domain wall encoding, the shrinking cost coefficients and stray fields that bias the wall position are likely to matter on analog hardware. Such biases have been observed in experiments with open Ising chains on annealing hardware~\cite{Chancellor2022}.

\paragraph*{Further applications.}
Section~\ref{sec:compilation} cast MIMO detection, phase-only beamforming with phased arrays and RISs, the XY gauge glass, and angular synchronization in the form of Eq.~\eqref{eq:qp}. These problems are specific instances of a broader class. The twisted ring provides an exact two-body formulation for costs consisting of arbitrary single-angle terms and pairwise terms built only from odd harmonics of each angle, where each variable takes one of $2n$ equally spaced values around the circle. For instance, consider a planar arm with link lengths $L_k$ whose joint angles take values on a common full-circle grid. Its end-effector position is $\sum_k L_k x_k$, where $x_k$ is the phase factor of the absolute angle of link $k$, which also lies on this grid. Reaching a target point $z$ therefore amounts to solving the inverse kinematics problem of a discretely actuated arm~\cite{Suthakorn2001} by minimizing $|\sum_k L_k x_k - z|^2$. Up to an additive constant, this is Eq.~\eqref{eq:qp} with $Q = LL^{\mathsf T}$ and $u = -zL$, corresponding to the MIMO formulation with a single receive antenna. Discretized planar inverse kinematics has also been mapped to quantum annealers using one-hot encoded joint angles~\cite{Salloum2026}. However, limits on the angle between neighboring links can add pairwise costs outside the two-body representability class of the twisted ring, and the forward kinematics of a three-dimensional arm generally couples several joint angles at once, with an interaction order that depends on the chosen coordinates and encoding.

Two further examples arise in vibration control. In the influence-coefficient model of balancing, the residual vibration of a rotor is linear in its balance corrections~\cite{Goodman1964}, and therefore in the phase factors of balancing weights of given mass placed at predefined angular positions~\cite{Messager2013}. Likewise, the vibration produced at a given point by several propellers or other synchronous sources is linear in the phase factors of their relative phases when the structure responds linearly~\cite{Dench2013}. Therefore, minimizing the squared amplitude of the vibration takes the form of Eq.~\eqref{eq:qp} in both problems. Problems whose pairwise costs treat parallel and antiparallel angles alike, such as nematic interactions, or that reward equal values, as Potts-type costs do, fall outside the class and are better served by domain wall or one-hot encodings (Sec.~\ref{sec:representability}).

\paragraph*{Physics models.}
The Hamiltonian
\begin{equation}
-\sum_{(a,b)\in \mathcal{E}} J_{ab}\cos(\theta_a - \theta_b - \phi_{ab})
\end{equation}
of Sec.~\ref{sec:compilation} contains several classical models of planar spins with discrete angles. Quenched random offsets give a discrete-angle version of the gauge glass, a model of a disordered superconductor~\cite{HuseSeung1990}. Setting every offset $\phi_{ab}$ to zero, with positive couplings $J_{ab}$, gives the ferromagnetic clock model~\cite{Jose1977}, and a uniform nonzero offset on oriented bonds gives the chiral clock model~\cite{Ostlund1981,Huse1981}, in which the offset generically introduces a Dzyaloshinskii--Moriya-type interaction~\cite{Dzyaloshinsky1958,Moriya1960}. Offsets whose oriented sum equals $\pi$ modulo $2\pi$ around every plaquette of a square lattice give a discrete-angle version of the fully frustrated XY model, which describes Josephson-junction arrays with half a flux quantum per plaquette~\cite{Teitel1983}. Single-angle costs are unrestricted, meaning that the symmetry-breaking fields $h_q \cos(q\theta_a)$ of every order $q$~\cite{Jose1977} compile as well, where the even orders appear through bond adjustments and a constant (Theorem~\ref{thm:representability}).

The encoding also provides a qubit representation of $\mathbb{Z}_{2n}$ quantum clock models. On the codewords, the clock operator $e^{\iu\theta}$ is linear in the spins, and the wall-hopping mixer realizes the sum of the clock shift and its inverse, the transverse term of quantum clock models~\cite{fendley2012parafermionic}. Consequently, on the codewords, the quantum clock Hamiltonian
\begin{equation}
-J\sum_{(a,b)\in\mathcal{E}}\cos(\theta_a-\theta_b)-h\sum_a\Hmix^{(a)}
\end{equation}
is represented exactly using two-body interactions between registers and at most three-body terms within each register, independently of $n$. Its real-time evolution can be approximated with Trotter steps that alternate the interaction and wall-hopping layers, which are the cost and mixer layers of QAOA (Sec.~\ref{sec:qaoa}). Each complete layer keeps the state in the span of the codewords, meaning that a noiseless simulation that starts there needs no penalty terms. Comparing the simulation resources and accuracy of this representation with those of other encodings is left to future work.

\paragraph*{Origins of the encoding.}
The twisted ring can be reached from multiple directions, and here we discuss two of them. We found it by asking which models of frustrated magnetism already have the properties an encoding needs, namely a degenerate ground manifold, a topologically enforced defect, and local moves between ground states, rather than by searching over encodings directly. The Ising ring with antiperiodic boundary conditions has all three. Its encoded value is the position and orientation of a single domain wall, its constraint-preserving mixer is the tight-binding hopping of that wall, and the class of costs it represents follows from the symmetry of the encoded vector order parameter (Sec.~\ref{sec:representability}). Encodings that mirror physical models also inherit their analytic tools, as the Bessel-function dynamics of the wall above illustrate. From digital electronics, the four encodings compared here match classic codes: one-hot encoding the ring counter, domain wall encoding the thermometer code, binary encoding the binary counter, and the twisted ring the Johnson counter~\cite{Wakerly}. The Johnson code is also a coil-in-the-box, a cyclic code in which only consecutive codewords differ in one bit, meaning that every single flip other than a wall hop lands on a non-codeword~\cite{Kautz1958}. Longer coils encode more values on the same qubits, for example 14 values on five qubits~\cite{mutze2023combinatorial}. However, when $2n$ is a power of two or $n$ is an odd prime, as for these 14 values, Proposition~\ref{prop:firstharmonic} rules out realizing the first-harmonic interaction exactly with two-body couplers on fewer qubits than the twisted ring. In these cases, the qubit savings offered by longer coils come at the expense of exact two-body representability of the first-harmonic interaction. Digital electronics uses many more codes than the four above~\cite{Wakerly}. Some already serve as encodings, such as the Gray code for $d$-level systems and discrete variables~\cite{Sawaya2020,DiMatteo2021,Sawaya2023}. Other codes, circuit architectures, and digital logic primitives
may likewise inspire new approaches in quantum computing.

\section{Conclusions}
\label{sec:conclusion}

Discrete angles are cyclic variables that often enter costs through smooth functions of their phase factors. For the angular costs considered here, the approaches discussed in Sec.~\ref{sec:intro} either approximate these costs, require interactions beyond two-body terms, or use about twice as many qubits as the twisted ring. The twisted ring avoids all three limitations for pairwise costs built only from odd harmonics of each angle. It stores a $2n$-level angle in the position and orientation of the single domain wall of a frustrated Ising ring of $n$ qubits. Its $2n$ degenerate ground states are the codewords of the Johnson code, and the encoded phase factor is an exact linear function of the spins. The reduction in qubit count follows from matching the symmetries of the encoding to those of the cost. A half-turn of the angle flips every spin of its register and reverses the sign of every odd harmonic, so the spin functions span exactly the odd-harmonic functions of a single angle. Therefore, two-body terms realize every pairwise cost in this class, as well as arbitrary single-angle costs, with coefficients that follow directly from the values of the target cost. No encoding with one codeword per value, a separate register for each variable, only two-body couplers between registers, and no ancillas can represent this entire class with fewer qubits. For the first-harmonic interaction alone, we establish a lower bound of $\varphi(2n)$ qubits per variable when $2n$ is a power of two and $\varphi(2n)+1$ otherwise. In particular, the twisted ring remains qubit-optimal for this interaction when $2n$ is a power of two, as for $2^k$-PSK, or when $n$ is an odd prime. The tradeoff is a restricted interaction class, as genuine pairwise interactions involving nonconstant even harmonics, such as nematic interactions, require higher-order terms in the twisted ring.

For complex quadratic programs over discrete phases, the linear representation of the phase factor yields an exact two-body formulation with at most $n^2$ couplers per pair of variables. The geometry of the encoding further guarantees that, in the absence of single-angle costs beyond the linear term, any positive ring strength keeps every ground state of the problem Hamiltonian valid. For QAOA, a three-body mixer hops the wall between neighboring values without leaving the codewords, and a circuit with $4n - 7$ CNOTs prepares the uniform superposition of the codewords. For even $n$, the resulting algorithm reproduces one-hot QAOA with the parity ring mixer at half the qubits. In noiseless simulations of 8-PSK MIMO detection, the twisted ring and one-hot encoding reach the highest mean approximation ratio of the four encodings at every tested QAOA depth, with the twisted ring requiring about a third of the CNOTs of one-hot encoding. Binary encoding reaches the same approximation ratios when its registers run the mixer of the twisted ring instead of a transverse field. With this substitution, binary encoding requires fewer qubits and CNOTs and is ahead at equal CNOT counts, while the twisted ring is ahead at equal two-qubit depth for six and eight variables. These comparisons reflect the particular circuits tested, each of which likely admits further optimization, and do not establish an intrinsic ranking of the encodings. Gate-model QAOA is also particularly favorable to binary encoding because its multi-qubit cost terms admit decompositions into single- and two-qubit gates. On annealers and Ising machines restricted to fields and two-body couplers, however, binary encoding requires auxiliary qubits to represent the angular costs considered here, while the twisted ring represents them directly. Relative to domain wall and one-hot encodings, the savings in qubits and two-qubit gates could allow larger problems to be implemented within the resource constraints of existing hardware.

The twisted ring was constructed by shaping the topology and flux of a coupling graph rather than by selecting individual codewords. Its uniform bond strengths and single $\pi$ flux around the ring determine the structure of its ground manifold. Open questions include its performance under hardware noise, particularly the benefits of post-selection and NDAR, its performance on annealers and Ising machines, and the scaling of its constraint-preserving dynamics with angular resolution and QAOA depth. Beyond optimization, the encoding provides a qubit representation of $\mathbb{Z}_{2n}$ clock degrees of freedom that could be used to simulate quantum clock models and quantum walks on a cycle.

From a broader perspective, the twisted ring illustrates how matching the symmetries of an optimization problem to those of the ground manifold of an interacting spin system can yield an efficient encoding with natural constraint-preserving dynamics. It remains to be seen whether this approach extends to other classes of variables and interactions.


\section*{Author contributions}
The author conceived the initial research idea and directed the development of the twisted ring encoding and its application to QAOA. Claude Opus 5.5 (Anthropic), a large language model, was used as the main research and development assistant throughout this work. It helped identify applications of the encoding and develop the mathematical arguments and proofs for its properties, including the linear readout, the representable problem classes, the constraint-preserving mixer, and the initial-state circuit. It also assisted with the design and implementation of the benchmarks, and it was used for code development (including the code that draws the figures), numerical calculations and checks, and bibliographic research. ChatGPT 6.2 (OpenAI), another large language model, was used in conjunction with Claude Opus 5.5 for manuscript preparation. The author critically evaluated the suggestions and outputs of both models, checked the mathematical derivations and proofs, verified the circuits and benchmark implementations, and takes full responsibility for the accuracy and integrity of the work.

\makeatletter\@booleantrue\raggedcolumn@sw\makeatother 
\bibliography{refs}

\begin{thebibliography}{115}%
\makeatletter
\providecommand \@ifxundefined [1]{%
 \@ifx{#1\undefined}
}%
\providecommand \@ifnum [1]{%
 \ifnum #1\expandafter \@firstoftwo
 \else \expandafter \@secondoftwo
 \fi
}%
\providecommand \@ifx [1]{%
 \ifx #1\expandafter \@firstoftwo
 \else \expandafter \@secondoftwo
 \fi
}%
\providecommand \natexlab [1]{#1}%
\providecommand \enquote  [1]{``#1''}%
\providecommand \bibnamefont  [1]{#1}%
\providecommand \bibfnamefont [1]{#1}%
\providecommand \citenamefont [1]{#1}%
\providecommand \href@noop [0]{\@secondoftwo}%
\providecommand \href [0]{\begingroup \@sanitize@url \@href}%
\providecommand \@href[1]{\@@startlink{#1}\@@href}%
\providecommand \@@href[1]{\endgroup#1\@@endlink}%
\providecommand \@sanitize@url [0]{\catcode `\\12\catcode `\$12\catcode
  `\&12\catcode `\#12\catcode `\^12\catcode `\_12\catcode `\%12\relax}%
\providecommand \@@startlink[1]{}%
\providecommand \@@endlink[0]{}%
\providecommand \url  [0]{\begingroup\@sanitize@url \@url }%
\providecommand \@url [1]{\endgroup\@href {#1}{\urlprefix }}%
\providecommand \urlprefix  [0]{URL }%
\providecommand \Eprint [0]{\href }%
\providecommand \doibase [0]{https://doi.org/}%
\providecommand \selectlanguage [0]{\@gobble}%
\providecommand \bibinfo  [0]{\@secondoftwo}%
\providecommand \bibfield  [0]{\@secondoftwo}%
\providecommand \translation [1]{[#1]}%
\providecommand \BibitemOpen [0]{}%
\providecommand \bibitemStop [0]{}%
\providecommand \bibitemNoStop [0]{.\EOS\space}%
\providecommand \EOS [0]{\spacefactor3000\relax}%
\providecommand \BibitemShut  [1]{\csname bibitem#1\endcsname}%
\let\auto@bib@innerbib\@empty
\bibitem [{\citenamefont {Abbas}\ \emph {et~al.}(2024)\citenamefont {Abbas}
  \emph {et~al.}}]{Abbas2024}%
  \BibitemOpen
  \bibfield  {author} {\bibinfo {author} {\bibfnamefont {A.}~\bibnamefont
  {Abbas}} \emph {et~al.},\ }\bibfield  {title} {\bibinfo {title} {Challenges
  and opportunities in quantum optimization},\ }\href
  {https://doi.org/10.1038/s42254-024-00770-9} {\bibfield  {journal} {\bibinfo
  {journal} {Nature Reviews Physics}\ }\textbf {\bibinfo {volume} {6}},\
  \bibinfo {pages} {718} (\bibinfo {year} {2024})},\ \Eprint
  {https://arxiv.org/abs/2312.02279} {arXiv:2312.02279} \BibitemShut {NoStop}%
\bibitem [{\citenamefont {Farhi}\ \emph {et~al.}(2014)\citenamefont {Farhi},
  \citenamefont {Goldstone},\ and\ \citenamefont {Gutmann}}]{Farhi2014}%
  \BibitemOpen
  \bibfield  {author} {\bibinfo {author} {\bibfnamefont {E.}~\bibnamefont
  {Farhi}}, \bibinfo {author} {\bibfnamefont {J.}~\bibnamefont {Goldstone}},\
  and\ \bibinfo {author} {\bibfnamefont {S.}~\bibnamefont {Gutmann}},\
  }\href@noop {} {\bibinfo {title} {A quantum approximate optimization
  algorithm}} (\bibinfo {year} {2014}),\ \Eprint
  {https://arxiv.org/abs/1411.4028} {arXiv:1411.4028} \BibitemShut {NoStop}%
\bibitem [{\citenamefont {Hadfield}\ \emph {et~al.}(2019)\citenamefont
  {Hadfield}, \citenamefont {Wang}, \citenamefont {O'Gorman}, \citenamefont
  {Rieffel}, \citenamefont {Venturelli},\ and\ \citenamefont
  {Biswas}}]{Hadfield2019}%
  \BibitemOpen
  \bibfield  {author} {\bibinfo {author} {\bibfnamefont {S.}~\bibnamefont
  {Hadfield}}, \bibinfo {author} {\bibfnamefont {Z.}~\bibnamefont {Wang}},
  \bibinfo {author} {\bibfnamefont {B.}~\bibnamefont {O'Gorman}}, \bibinfo
  {author} {\bibfnamefont {E.~G.}\ \bibnamefont {Rieffel}}, \bibinfo {author}
  {\bibfnamefont {D.}~\bibnamefont {Venturelli}},\ and\ \bibinfo {author}
  {\bibfnamefont {R.}~\bibnamefont {Biswas}},\ }\bibfield  {title} {\bibinfo
  {title} {From the quantum approximate optimization algorithm to a quantum
  alternating operator ansatz},\ }\href {https://doi.org/10.3390/a12020034}
  {\bibfield  {journal} {\bibinfo  {journal} {Algorithms}\ }\textbf {\bibinfo
  {volume} {12}},\ \bibinfo {pages} {34} (\bibinfo {year} {2019})}\BibitemShut
  {NoStop}%
\bibitem [{\citenamefont {Kadowaki}\ and\ \citenamefont
  {Nishimori}(1998)}]{Kadowaki1998}%
  \BibitemOpen
  \bibfield  {author} {\bibinfo {author} {\bibfnamefont {T.}~\bibnamefont
  {Kadowaki}}\ and\ \bibinfo {author} {\bibfnamefont {H.}~\bibnamefont
  {Nishimori}},\ }\bibfield  {title} {\bibinfo {title} {Quantum annealing in
  the transverse {Ising} model},\ }\href
  {https://doi.org/10.1103/PhysRevE.58.5355} {\bibfield  {journal} {\bibinfo
  {journal} {Physical Review E}\ }\textbf {\bibinfo {volume} {58}},\ \bibinfo
  {pages} {5355} (\bibinfo {year} {1998})}\BibitemShut {NoStop}%
\bibitem [{\citenamefont {Powell}(1994)}]{Powell1994}%
  \BibitemOpen
  \bibfield  {author} {\bibinfo {author} {\bibfnamefont {M.~J.~D.}\
  \bibnamefont {Powell}},\ }\bibfield  {title} {\bibinfo {title} {A direct
  search optimization method that models the objective and constraint functions
  by linear interpolation},\ }in\ \href
  {https://doi.org/10.1007/978-94-015-8330-5_4} {\emph {\bibinfo {booktitle}
  {Advances in Optimization and Numerical Analysis}}},\ \bibinfo {editor}
  {edited by\ \bibinfo {editor} {\bibfnamefont {S.}~\bibnamefont {Gomez}}\ and\
  \bibinfo {editor} {\bibfnamefont {J.-P.}\ \bibnamefont {Hennart}}}\ (\bibinfo
   {publisher} {Springer Netherlands},\ \bibinfo {address} {Dordrecht},\
  \bibinfo {year} {1994})\ pp.\ \bibinfo {pages} {51--67}\BibitemShut {NoStop}%
\bibitem [{\citenamefont {Virtanen}\ \emph {et~al.}(2020)\citenamefont
  {Virtanen}, \citenamefont {Gommers}, \citenamefont {Oliphant} \emph
  {et~al.}}]{Virtanen2020}%
  \BibitemOpen
  \bibfield  {author} {\bibinfo {author} {\bibfnamefont {P.}~\bibnamefont
  {Virtanen}}, \bibinfo {author} {\bibfnamefont {R.}~\bibnamefont {Gommers}},
  \bibinfo {author} {\bibfnamefont {T.~E.}\ \bibnamefont {Oliphant}}, \emph
  {et~al.},\ }\bibfield  {title} {\bibinfo {title} {{SciPy} 1.0: fundamental
  algorithms for scientific computing in {Python}},\ }\href
  {https://doi.org/10.1038/s41592-019-0686-2} {\bibfield  {journal} {\bibinfo
  {journal} {Nature Methods}\ }\textbf {\bibinfo {volume} {17}},\ \bibinfo
  {pages} {261} (\bibinfo {year} {2020})},\ \Eprint
  {https://arxiv.org/abs/1907.10121} {arXiv:1907.10121} \BibitemShut {NoStop}%
\bibitem [{\citenamefont {Monta{\~n}ez-Barrera}\ and\ \citenamefont
  {Michielsen}(2025)}]{MontanezBarrera2024}%
  \BibitemOpen
  \bibfield  {author} {\bibinfo {author} {\bibfnamefont {J.~A.}\ \bibnamefont
  {Monta{\~n}ez-Barrera}}\ and\ \bibinfo {author} {\bibfnamefont
  {K.}~\bibnamefont {Michielsen}},\ }\bibfield  {title} {\bibinfo {title}
  {Toward a linear-ramp {QAOA} protocol: evidence of a scaling advantage in
  solving some combinatorial optimization problems},\ }\href
  {https://doi.org/10.1038/s41534-025-01082-1} {\bibfield  {journal} {\bibinfo
  {journal} {npj Quantum Information}\ }\textbf {\bibinfo {volume} {11}},\
  \bibinfo {pages} {131} (\bibinfo {year} {2025})},\ \Eprint
  {https://arxiv.org/abs/2405.09169} {arXiv:2405.09169} \BibitemShut {NoStop}%
\bibitem [{\citenamefont {McDowall}\ \emph {et~al.}(2026)\citenamefont
  {McDowall}, \citenamefont {Georgopoulos},\ and\ \citenamefont
  {Wallden}}]{McDowall2026}%
  \BibitemOpen
  \bibfield  {author} {\bibinfo {author} {\bibfnamefont {K.}~\bibnamefont
  {McDowall}}, \bibinfo {author} {\bibfnamefont {K.}~\bibnamefont
  {Georgopoulos}},\ and\ \bibinfo {author} {\bibfnamefont {P.}~\bibnamefont
  {Wallden}},\ }\href@noop {} {\bibinfo {title} {Spectral gap informed ramp
  {QAOA}}} (\bibinfo {year} {2026}),\ \Eprint
  {https://arxiv.org/abs/2604.24580} {arXiv:2604.24580} \BibitemShut {NoStop}%
\bibitem [{\citenamefont {Zhou}\ \emph {et~al.}(2020)\citenamefont {Zhou},
  \citenamefont {Wang}, \citenamefont {Choi}, \citenamefont {Pichler},\ and\
  \citenamefont {Lukin}}]{Zhou2020}%
  \BibitemOpen
  \bibfield  {author} {\bibinfo {author} {\bibfnamefont {L.}~\bibnamefont
  {Zhou}}, \bibinfo {author} {\bibfnamefont {S.-T.}\ \bibnamefont {Wang}},
  \bibinfo {author} {\bibfnamefont {S.}~\bibnamefont {Choi}}, \bibinfo {author}
  {\bibfnamefont {H.}~\bibnamefont {Pichler}},\ and\ \bibinfo {author}
  {\bibfnamefont {M.~D.}\ \bibnamefont {Lukin}},\ }\bibfield  {title} {\bibinfo
  {title} {Quantum approximate optimization algorithm: performance, mechanism,
  and implementation on near-term devices},\ }\href
  {https://doi.org/10.1103/PhysRevX.10.021067} {\bibfield  {journal} {\bibinfo
  {journal} {Physical Review X}\ }\textbf {\bibinfo {volume} {10}},\ \bibinfo
  {pages} {021067} (\bibinfo {year} {2020})}\BibitemShut {NoStop}%
\bibitem [{\citenamefont {Blekos}\ \emph {et~al.}(2024)\citenamefont {Blekos},
  \citenamefont {Brand}, \citenamefont {Ceschini}, \citenamefont {Chou},
  \citenamefont {Li}, \citenamefont {Pandya},\ and\ \citenamefont
  {Summer}}]{Blekos2024}%
  \BibitemOpen
  \bibfield  {author} {\bibinfo {author} {\bibfnamefont {K.}~\bibnamefont
  {Blekos}}, \bibinfo {author} {\bibfnamefont {D.}~\bibnamefont {Brand}},
  \bibinfo {author} {\bibfnamefont {A.}~\bibnamefont {Ceschini}}, \bibinfo
  {author} {\bibfnamefont {C.-H.}\ \bibnamefont {Chou}}, \bibinfo {author}
  {\bibfnamefont {R.-H.}\ \bibnamefont {Li}}, \bibinfo {author} {\bibfnamefont
  {K.}~\bibnamefont {Pandya}},\ and\ \bibinfo {author} {\bibfnamefont
  {A.}~\bibnamefont {Summer}},\ }\bibfield  {title} {\bibinfo {title} {A review
  on quantum approximate optimization algorithm and its variants},\ }\href
  {https://doi.org/10.1016/j.physrep.2024.03.002} {\bibfield  {journal}
  {\bibinfo  {journal} {Physics Reports}\ }\textbf {\bibinfo {volume} {1068}},\
  \bibinfo {pages} {1} (\bibinfo {year} {2024})},\ \Eprint
  {https://arxiv.org/abs/2306.09198} {arXiv:2306.09198} \BibitemShut {NoStop}%
\bibitem [{\citenamefont {Lucas}(2014)}]{Lucas2014}%
  \BibitemOpen
  \bibfield  {author} {\bibinfo {author} {\bibfnamefont {A.}~\bibnamefont
  {Lucas}},\ }\bibfield  {title} {\bibinfo {title} {Ising formulations of many
  {NP} problems},\ }\href {https://doi.org/10.3389/fphy.2014.00005} {\bibfield
  {journal} {\bibinfo  {journal} {Frontiers in Physics}\ }\textbf {\bibinfo
  {volume} {2}},\ \bibinfo {pages} {5} (\bibinfo {year} {2014})}\BibitemShut
  {NoStop}%
\bibitem [{\citenamefont {Glover}\ \emph {et~al.}(2019)\citenamefont {Glover},
  \citenamefont {Kochenberger},\ and\ \citenamefont {Du}}]{Glover2019}%
  \BibitemOpen
  \bibfield  {author} {\bibinfo {author} {\bibfnamefont {F.}~\bibnamefont
  {Glover}}, \bibinfo {author} {\bibfnamefont {G.}~\bibnamefont
  {Kochenberger}},\ and\ \bibinfo {author} {\bibfnamefont {Y.}~\bibnamefont
  {Du}},\ }\bibfield  {title} {\bibinfo {title} {Quantum bridge analytics {I}:
  a tutorial on formulating and using {QUBO} models},\ }\href
  {https://doi.org/10.1007/s10288-019-00424-y} {\bibfield  {journal} {\bibinfo
  {journal} {4OR}\ }\textbf {\bibinfo {volume} {17}},\ \bibinfo {pages} {335}
  (\bibinfo {year} {2019})}\BibitemShut {NoStop}%
\bibitem [{\citenamefont {Nagies}\ \emph {et~al.}(2025)\citenamefont {Nagies},
  \citenamefont {Geier}, \citenamefont {Akram}, \citenamefont {Bantounas},
  \citenamefont {Johanning},\ and\ \citenamefont {Hauke}}]{nagies2025boosting}%
  \BibitemOpen
  \bibfield  {author} {\bibinfo {author} {\bibfnamefont {S.}~\bibnamefont
  {Nagies}}, \bibinfo {author} {\bibfnamefont {K.~T.}\ \bibnamefont {Geier}},
  \bibinfo {author} {\bibfnamefont {J.}~\bibnamefont {Akram}}, \bibinfo
  {author} {\bibfnamefont {D.}~\bibnamefont {Bantounas}}, \bibinfo {author}
  {\bibfnamefont {M.}~\bibnamefont {Johanning}},\ and\ \bibinfo {author}
  {\bibfnamefont {P.}~\bibnamefont {Hauke}},\ }\bibfield  {title} {\bibinfo
  {title} {Boosting quantum annealing performance through direct polynomial
  unconstrained binary optimization},\ }\href
  {https://doi.org/10.1088/2058-9565/adcae6} {\bibfield  {journal} {\bibinfo
  {journal} {Quantum Science and Technology}\ }\textbf {\bibinfo {volume}
  {10}},\ \bibinfo {pages} {035008} (\bibinfo {year} {2025})},\ \Eprint
  {https://arxiv.org/abs/2412.04398} {arXiv:2412.04398} \BibitemShut {NoStop}%
\bibitem [{\citenamefont {Wang}\ \emph {et~al.}(2020)\citenamefont {Wang},
  \citenamefont {Rubin}, \citenamefont {Dominy},\ and\ \citenamefont
  {Rieffel}}]{Wang2020}%
  \BibitemOpen
  \bibfield  {author} {\bibinfo {author} {\bibfnamefont {Z.}~\bibnamefont
  {Wang}}, \bibinfo {author} {\bibfnamefont {N.~C.}\ \bibnamefont {Rubin}},
  \bibinfo {author} {\bibfnamefont {J.~M.}\ \bibnamefont {Dominy}},\ and\
  \bibinfo {author} {\bibfnamefont {E.~G.}\ \bibnamefont {Rieffel}},\
  }\bibfield  {title} {\bibinfo {title} {{XY} mixers: analytical and numerical
  results for the quantum alternating operator ansatz},\ }\href
  {https://doi.org/10.1103/PhysRevA.101.012320} {\bibfield  {journal} {\bibinfo
   {journal} {Physical Review A}\ }\textbf {\bibinfo {volume} {101}},\ \bibinfo
  {pages} {012320} (\bibinfo {year} {2020})},\ \Eprint
  {https://arxiv.org/abs/1904.09314} {arXiv:1904.09314} \BibitemShut {NoStop}%
\bibitem [{\citenamefont {B{\"a}rtschi}\ and\ \citenamefont
  {Eidenbenz}(2020)}]{Bartschi2020}%
  \BibitemOpen
  \bibfield  {author} {\bibinfo {author} {\bibfnamefont {A.}~\bibnamefont
  {B{\"a}rtschi}}\ and\ \bibinfo {author} {\bibfnamefont {S.}~\bibnamefont
  {Eidenbenz}},\ }\bibfield  {title} {\bibinfo {title} {Grover mixers for
  {QAOA}: shifting complexity from mixer design to state preparation},\ }in\
  \href {https://doi.org/10.1109/QCE49297.2020.00020} {\emph {\bibinfo
  {booktitle} {2020 IEEE International Conference on Quantum Computing and
  Engineering (QCE)}}}\ (\bibinfo {year} {2020})\ pp.\ \bibinfo {pages}
  {72--82},\ \Eprint {https://arxiv.org/abs/2006.00354} {arXiv:2006.00354}
  \BibitemShut {NoStop}%
\bibitem [{\citenamefont {Fuchs}\ \emph {et~al.}(2022)\citenamefont {Fuchs},
  \citenamefont {Lye}, \citenamefont {Nilsen}, \citenamefont {Stasik},\ and\
  \citenamefont {Sartor}}]{Fuchs2022}%
  \BibitemOpen
  \bibfield  {author} {\bibinfo {author} {\bibfnamefont {F.~G.}\ \bibnamefont
  {Fuchs}}, \bibinfo {author} {\bibfnamefont {K.~O.}\ \bibnamefont {Lye}},
  \bibinfo {author} {\bibfnamefont {H.~M.}\ \bibnamefont {Nilsen}}, \bibinfo
  {author} {\bibfnamefont {A.~J.}\ \bibnamefont {Stasik}},\ and\ \bibinfo
  {author} {\bibfnamefont {G.}~\bibnamefont {Sartor}},\ }\bibfield  {title}
  {\bibinfo {title} {Constraint preserving mixers for the quantum approximate
  optimization algorithm},\ }\href {https://doi.org/10.3390/a15060202}
  {\bibfield  {journal} {\bibinfo  {journal} {Algorithms}\ }\textbf {\bibinfo
  {volume} {15}},\ \bibinfo {pages} {202} (\bibinfo {year} {2022})},\ \Eprint
  {https://arxiv.org/abs/2203.06095} {arXiv:2203.06095} \BibitemShut {NoStop}%
\bibitem [{\citenamefont {Sawaya}\ \emph {et~al.}(2023)\citenamefont {Sawaya},
  \citenamefont {Schmitz},\ and\ \citenamefont {Hadfield}}]{Sawaya2023}%
  \BibitemOpen
  \bibfield  {author} {\bibinfo {author} {\bibfnamefont {N.~P.~D.}\
  \bibnamefont {Sawaya}}, \bibinfo {author} {\bibfnamefont {A.~T.}\
  \bibnamefont {Schmitz}},\ and\ \bibinfo {author} {\bibfnamefont
  {S.}~\bibnamefont {Hadfield}},\ }\bibfield  {title} {\bibinfo {title}
  {Encoding trade-offs and design toolkits in quantum algorithms for discrete
  optimization: coloring, routing, scheduling, and other problems},\ }\href
  {https://doi.org/10.22331/q-2023-09-14-1111} {\bibfield  {journal} {\bibinfo
  {journal} {Quantum}\ }\textbf {\bibinfo {volume} {7}},\ \bibinfo {pages}
  {1111} (\bibinfo {year} {2023})},\ \Eprint {https://arxiv.org/abs/2203.14432}
  {arXiv:2203.14432} \BibitemShut {NoStop}%
\bibitem [{\citenamefont {Titiloye}\ and\ \citenamefont
  {Crispin}(2011)}]{Titiloye2011}%
  \BibitemOpen
  \bibfield  {author} {\bibinfo {author} {\bibfnamefont {O.}~\bibnamefont
  {Titiloye}}\ and\ \bibinfo {author} {\bibfnamefont {A.}~\bibnamefont
  {Crispin}},\ }\bibfield  {title} {\bibinfo {title} {Quantum annealing of the
  graph coloring problem},\ }\href
  {https://doi.org/10.1016/j.disopt.2010.12.001} {\bibfield  {journal}
  {\bibinfo  {journal} {Discrete Optimization}\ }\textbf {\bibinfo {volume}
  {8}},\ \bibinfo {pages} {376} (\bibinfo {year} {2011})}\BibitemShut {NoStop}%
\bibitem [{\citenamefont {Venturelli}\ \emph {et~al.}(2015)\citenamefont
  {Venturelli}, \citenamefont {Marchand},\ and\ \citenamefont
  {Rojo}}]{Venturelli2015}%
  \BibitemOpen
  \bibfield  {author} {\bibinfo {author} {\bibfnamefont {D.}~\bibnamefont
  {Venturelli}}, \bibinfo {author} {\bibfnamefont {D.~J.~J.}\ \bibnamefont
  {Marchand}},\ and\ \bibinfo {author} {\bibfnamefont {G.}~\bibnamefont
  {Rojo}},\ }\href@noop {} {\bibinfo {title} {Quantum annealing implementation
  of job-shop scheduling}} (\bibinfo {year} {2015}),\ \Eprint
  {https://arxiv.org/abs/1506.08479} {arXiv:1506.08479} \BibitemShut {NoStop}%
\bibitem [{\citenamefont {Stollenwerk}\ \emph {et~al.}(2020)\citenamefont
  {Stollenwerk}, \citenamefont {O'Gorman}, \citenamefont {Venturelli},
  \citenamefont {Mandr{\`a}}, \citenamefont {Rodionova}, \citenamefont {Ng},
  \citenamefont {Sridhar}, \citenamefont {Rieffel},\ and\ \citenamefont
  {Biswas}}]{Stollenwerk2019atm}%
  \BibitemOpen
  \bibfield  {author} {\bibinfo {author} {\bibfnamefont {T.}~\bibnamefont
  {Stollenwerk}}, \bibinfo {author} {\bibfnamefont {B.}~\bibnamefont
  {O'Gorman}}, \bibinfo {author} {\bibfnamefont {D.}~\bibnamefont
  {Venturelli}}, \bibinfo {author} {\bibfnamefont {S.}~\bibnamefont
  {Mandr{\`a}}}, \bibinfo {author} {\bibfnamefont {O.}~\bibnamefont
  {Rodionova}}, \bibinfo {author} {\bibfnamefont {H.}~\bibnamefont {Ng}},
  \bibinfo {author} {\bibfnamefont {B.}~\bibnamefont {Sridhar}}, \bibinfo
  {author} {\bibfnamefont {E.~G.}\ \bibnamefont {Rieffel}},\ and\ \bibinfo
  {author} {\bibfnamefont {R.}~\bibnamefont {Biswas}},\ }\bibfield  {title}
  {\bibinfo {title} {Quantum annealing applied to de-conflicting optimal
  trajectories for air traffic management},\ }\href
  {https://doi.org/10.1109/TITS.2019.2891235} {\bibfield  {journal} {\bibinfo
  {journal} {IEEE Transactions on Intelligent Transportation Systems}\ }\textbf
  {\bibinfo {volume} {21}},\ \bibinfo {pages} {285} (\bibinfo {year} {2020})},\
  \Eprint {https://arxiv.org/abs/1711.04889} {arXiv:1711.04889} \BibitemShut
  {NoStop}%
\bibitem [{\citenamefont {Stollenwerk}\ \emph {et~al.}(2019)\citenamefont
  {Stollenwerk}, \citenamefont {Lobe},\ and\ \citenamefont
  {Jung}}]{Stollenwerk2019gate}%
  \BibitemOpen
  \bibfield  {author} {\bibinfo {author} {\bibfnamefont {T.}~\bibnamefont
  {Stollenwerk}}, \bibinfo {author} {\bibfnamefont {E.}~\bibnamefont {Lobe}},\
  and\ \bibinfo {author} {\bibfnamefont {M.}~\bibnamefont {Jung}},\ }\bibfield
  {title} {\bibinfo {title} {Flight gate assignment with a quantum annealer},\
  }in\ \href {https://doi.org/10.1007/978-3-030-14082-3_9} {\emph {\bibinfo
  {booktitle} {Quantum Technology and Optimization Problems}}},\ \bibinfo
  {series} {Lecture Notes in Computer Science}, Vol.\ \bibinfo {volume}
  {11413},\ \bibinfo {editor} {edited by\ \bibinfo {editor} {\bibfnamefont
  {S.}~\bibnamefont {Feld}}\ and\ \bibinfo {editor} {\bibfnamefont
  {C.}~\bibnamefont {Linnhoff-Popien}}}\ (\bibinfo  {publisher} {Springer
  International Publishing},\ \bibinfo {address} {Cham},\ \bibinfo {year}
  {2019})\ pp.\ \bibinfo {pages} {99--110},\ \Eprint
  {https://arxiv.org/abs/1811.09465} {arXiv:1811.09465} \BibitemShut {NoStop}%
\bibitem [{\citenamefont {Tamura}\ \emph {et~al.}(2021)\citenamefont {Tamura},
  \citenamefont {Shirai}, \citenamefont {Katsura}, \citenamefont {Tanaka},\
  and\ \citenamefont {Togawa}}]{Tamura2021}%
  \BibitemOpen
  \bibfield  {author} {\bibinfo {author} {\bibfnamefont {K.}~\bibnamefont
  {Tamura}}, \bibinfo {author} {\bibfnamefont {T.}~\bibnamefont {Shirai}},
  \bibinfo {author} {\bibfnamefont {H.}~\bibnamefont {Katsura}}, \bibinfo
  {author} {\bibfnamefont {S.}~\bibnamefont {Tanaka}},\ and\ \bibinfo {author}
  {\bibfnamefont {N.}~\bibnamefont {Togawa}},\ }\bibfield  {title} {\bibinfo
  {title} {Performance comparison of typical binary-integer encodings in an
  {Ising} machine},\ }\href {https://doi.org/10.1109/ACCESS.2021.3081685}
  {\bibfield  {journal} {\bibinfo  {journal} {IEEE Access}\ }\textbf {\bibinfo
  {volume} {9}},\ \bibinfo {pages} {81032} (\bibinfo {year}
  {2021})}\BibitemShut {NoStop}%
\bibitem [{\citenamefont {Sawaya}\ \emph {et~al.}(2020)\citenamefont {Sawaya},
  \citenamefont {Menke}, \citenamefont {Kyaw}, \citenamefont {Johri},
  \citenamefont {Aspuru-Guzik},\ and\ \citenamefont {Guerreschi}}]{Sawaya2020}%
  \BibitemOpen
  \bibfield  {author} {\bibinfo {author} {\bibfnamefont {N.~P.~D.}\
  \bibnamefont {Sawaya}}, \bibinfo {author} {\bibfnamefont {T.}~\bibnamefont
  {Menke}}, \bibinfo {author} {\bibfnamefont {T.~H.}\ \bibnamefont {Kyaw}},
  \bibinfo {author} {\bibfnamefont {S.}~\bibnamefont {Johri}}, \bibinfo
  {author} {\bibfnamefont {A.}~\bibnamefont {Aspuru-Guzik}},\ and\ \bibinfo
  {author} {\bibfnamefont {G.~G.}\ \bibnamefont {Guerreschi}},\ }\bibfield
  {title} {\bibinfo {title} {Resource-efficient digital quantum simulation of
  $d$-level systems for photonic, vibrational, and spin-$s$ {Hamiltonians}},\
  }\href {https://doi.org/10.1038/s41534-020-0278-0} {\bibfield  {journal}
  {\bibinfo  {journal} {npj Quantum Information}\ }\textbf {\bibinfo {volume}
  {6}},\ \bibinfo {pages} {49} (\bibinfo {year} {2020})}\BibitemShut {NoStop}%
\bibitem [{\citenamefont {Chancellor}(2019)}]{Chancellor2019}%
  \BibitemOpen
  \bibfield  {author} {\bibinfo {author} {\bibfnamefont {N.}~\bibnamefont
  {Chancellor}},\ }\bibfield  {title} {\bibinfo {title} {Domain wall encoding
  of discrete variables for quantum annealing and {QAOA}},\ }\href
  {https://doi.org/10.1088/2058-9565/ab33c2} {\bibfield  {journal} {\bibinfo
  {journal} {Quantum Science and Technology}\ }\textbf {\bibinfo {volume}
  {4}},\ \bibinfo {pages} {045004} (\bibinfo {year} {2019})},\ \Eprint
  {https://arxiv.org/abs/1903.05068} {arXiv:1903.05068} \BibitemShut {NoStop}%
\bibitem [{\citenamefont {Berwald}\ \emph {et~al.}(2023)\citenamefont
  {Berwald}, \citenamefont {Chancellor},\ and\ \citenamefont
  {Dridi}}]{Berwald2023}%
  \BibitemOpen
  \bibfield  {author} {\bibinfo {author} {\bibfnamefont {J.}~\bibnamefont
  {Berwald}}, \bibinfo {author} {\bibfnamefont {N.}~\bibnamefont
  {Chancellor}},\ and\ \bibinfo {author} {\bibfnamefont {R.}~\bibnamefont
  {Dridi}},\ }\bibfield  {title} {\bibinfo {title} {Understanding domain-wall
  encoding theoretically and experimentally},\ }\href
  {https://doi.org/10.1098/rsta.2021.0410} {\bibfield  {journal} {\bibinfo
  {journal} {Philosophical Transactions of the Royal Society A}\ }\textbf
  {\bibinfo {volume} {381}},\ \bibinfo {pages} {20210410} (\bibinfo {year}
  {2023})},\ \Eprint {https://arxiv.org/abs/2108.12004} {arXiv:2108.12004}
  \BibitemShut {NoStop}%
\bibitem [{\citenamefont {Chen}\ \emph {et~al.}(2021)\citenamefont {Chen},
  \citenamefont {Stollenwerk},\ and\ \citenamefont {Chancellor}}]{Chen2021}%
  \BibitemOpen
  \bibfield  {author} {\bibinfo {author} {\bibfnamefont {J.}~\bibnamefont
  {Chen}}, \bibinfo {author} {\bibfnamefont {T.}~\bibnamefont {Stollenwerk}},\
  and\ \bibinfo {author} {\bibfnamefont {N.}~\bibnamefont {Chancellor}},\
  }\bibfield  {title} {\bibinfo {title} {Performance of domain-wall encoding
  for quantum annealing},\ }\href {https://doi.org/10.1109/TQE.2021.3094280}
  {\bibfield  {journal} {\bibinfo  {journal} {IEEE Transactions on Quantum
  Engineering}\ }\textbf {\bibinfo {volume} {2}},\ \bibinfo {pages} {1}
  (\bibinfo {year} {2021})},\ \Eprint {https://arxiv.org/abs/2102.12224}
  {arXiv:2102.12224} \BibitemShut {NoStop}%
\bibitem [{\citenamefont {Hadfield}\ \emph {et~al.}(2026)\citenamefont
  {Hadfield}, \citenamefont {Maciejewski},\ and\ \citenamefont
  {Venturelli}}]{Hadfield2026NDAR}%
  \BibitemOpen
  \bibfield  {author} {\bibinfo {author} {\bibfnamefont {S.}~\bibnamefont
  {Hadfield}}, \bibinfo {author} {\bibfnamefont {F.~B.}\ \bibnamefont
  {Maciejewski}},\ and\ \bibinfo {author} {\bibfnamefont {D.}~\bibnamefont
  {Venturelli}},\ }\href@noop {} {\bibinfo {title} {Noise-directed adaptive
  remapping for integer optimization: from qubits to (encoded) qudits}}
  (\bibinfo {year} {2026}),\ \Eprint {https://arxiv.org/abs/2606.28234}
  {arXiv:2606.28234} \BibitemShut {NoStop}%
\bibitem [{\citenamefont {Maciejewski}\ \emph {et~al.}(2025)\citenamefont
  {Maciejewski}, \citenamefont {Biamonte}, \citenamefont {Hadfield},\ and\
  \citenamefont {Venturelli}}]{Maciejewski2025}%
  \BibitemOpen
  \bibfield  {author} {\bibinfo {author} {\bibfnamefont {F.~B.}\ \bibnamefont
  {Maciejewski}}, \bibinfo {author} {\bibfnamefont {J.}~\bibnamefont
  {Biamonte}}, \bibinfo {author} {\bibfnamefont {S.}~\bibnamefont {Hadfield}},\
  and\ \bibinfo {author} {\bibfnamefont {D.}~\bibnamefont {Venturelli}},\
  }\bibfield  {title} {\bibinfo {title} {Improving quantum approximate
  optimization by noise-directed adaptive remapping},\ }\href
  {https://doi.org/10.22331/q-2025-11-06-1906} {\bibfield  {journal} {\bibinfo
  {journal} {Quantum}\ }\textbf {\bibinfo {volume} {9}},\ \bibinfo {pages}
  {1906} (\bibinfo {year} {2025})},\ \Eprint {https://arxiv.org/abs/2404.01412}
  {arXiv:2404.01412} \BibitemShut {NoStop}%
\bibitem [{\citenamefont {Chancellor}\ \emph {et~al.}(2022)\citenamefont
  {Chancellor}, \citenamefont {Crowley}, \citenamefont {Duri\'c}, \citenamefont
  {Vinci}, \citenamefont {Amin}, \citenamefont {Green}, \citenamefont
  {Warburton},\ and\ \citenamefont {Aeppli}}]{Chancellor2022}%
  \BibitemOpen
  \bibfield  {author} {\bibinfo {author} {\bibfnamefont {N.}~\bibnamefont
  {Chancellor}}, \bibinfo {author} {\bibfnamefont {P.~J.~D.}\ \bibnamefont
  {Crowley}}, \bibinfo {author} {\bibfnamefont {T.}~\bibnamefont {Duri\'c}},
  \bibinfo {author} {\bibfnamefont {W.}~\bibnamefont {Vinci}}, \bibinfo
  {author} {\bibfnamefont {M.~H.}\ \bibnamefont {Amin}}, \bibinfo {author}
  {\bibfnamefont {A.~G.}\ \bibnamefont {Green}}, \bibinfo {author}
  {\bibfnamefont {P.~A.}\ \bibnamefont {Warburton}},\ and\ \bibinfo {author}
  {\bibfnamefont {G.}~\bibnamefont {Aeppli}},\ }\bibfield  {title} {\bibinfo
  {title} {Error measurements for a quantum annealer using the one-dimensional
  {Ising} model with twisted boundaries},\ }\href
  {https://doi.org/10.1038/s41534-022-00580-w} {\bibfield  {journal} {\bibinfo
  {journal} {npj Quantum Information}\ }\textbf {\bibinfo {volume} {8}},\
  \bibinfo {pages} {73} (\bibinfo {year} {2022})},\ \Eprint
  {https://arxiv.org/abs/2006.07685} {arXiv:2006.07685} \BibitemShut {NoStop}%
\bibitem [{\citenamefont {Lim}\ \emph {et~al.}(2024)\citenamefont {Lim},
  \citenamefont {Ross}, \citenamefont {Ghosh}, \citenamefont {Vook},
  \citenamefont {Gradoni},\ and\ \citenamefont {Peng}}]{Lim2024}%
  \BibitemOpen
  \bibfield  {author} {\bibinfo {author} {\bibfnamefont {Q.~J.}\ \bibnamefont
  {Lim}}, \bibinfo {author} {\bibfnamefont {C.}~\bibnamefont {Ross}}, \bibinfo
  {author} {\bibfnamefont {A.}~\bibnamefont {Ghosh}}, \bibinfo {author}
  {\bibfnamefont {F.~W.}\ \bibnamefont {Vook}}, \bibinfo {author}
  {\bibfnamefont {G.}~\bibnamefont {Gradoni}},\ and\ \bibinfo {author}
  {\bibfnamefont {Z.}~\bibnamefont {Peng}},\ }\bibfield  {title} {\bibinfo
  {title} {Quantum-assisted combinatorial optimization for reconfigurable
  intelligent surfaces in smart electromagnetic environments},\ }\href
  {https://doi.org/10.1109/TAP.2023.3298134} {\bibfield  {journal} {\bibinfo
  {journal} {IEEE Transactions on Antennas and Propagation}\ }\textbf {\bibinfo
  {volume} {72}},\ \bibinfo {pages} {147} (\bibinfo {year} {2024})}\BibitemShut
  {NoStop}%
\bibitem [{\citenamefont {Hama}\ \emph {et~al.}(2026)\citenamefont {Hama},
  \citenamefont {Kitayama}, \citenamefont {Inaba}, \citenamefont {Honjo},
  \citenamefont {Takesue}, \citenamefont {Ishikawa},\ and\ \citenamefont
  {Takahashi}}]{Hama2026}%
  \BibitemOpen
  \bibfield  {author} {\bibinfo {author} {\bibfnamefont {Y.}~\bibnamefont
  {Hama}}, \bibinfo {author} {\bibfnamefont {D.}~\bibnamefont {Kitayama}},
  \bibinfo {author} {\bibfnamefont {K.}~\bibnamefont {Inaba}}, \bibinfo
  {author} {\bibfnamefont {T.}~\bibnamefont {Honjo}}, \bibinfo {author}
  {\bibfnamefont {H.}~\bibnamefont {Takesue}}, \bibinfo {author} {\bibfnamefont
  {N.}~\bibnamefont {Ishikawa}},\ and\ \bibinfo {author} {\bibfnamefont
  {H.}~\bibnamefont {Takahashi}},\ }\href@noop {} {\bibinfo {title} {Scalable
  and near-optimal discrete phase shift optimization for reconfigurable
  intelligent surfaces with over 20,000 elements}} (\bibinfo {year} {2026}),\
  \Eprint {https://arxiv.org/abs/2603.29144} {arXiv:2603.29144} \BibitemShut
  {NoStop}%
\bibitem [{\citenamefont {Jiang}\ \emph {et~al.}(2024)\citenamefont {Jiang},
  \citenamefont {Ge}, \citenamefont {Wang}, \citenamefont {Yuan}, \citenamefont
  {Pan}, \citenamefont {Xu}, \citenamefont {Cui}, \citenamefont {Yung},
  \citenamefont {Liu},\ and\ \citenamefont {Sha}}]{Jiang2024}%
  \BibitemOpen
  \bibfield  {author} {\bibinfo {author} {\bibfnamefont {Y.}~\bibnamefont
  {Jiang}}, \bibinfo {author} {\bibfnamefont {H.}~\bibnamefont {Ge}}, \bibinfo
  {author} {\bibfnamefont {B.-Y.}\ \bibnamefont {Wang}}, \bibinfo {author}
  {\bibfnamefont {S.~S.~A.}\ \bibnamefont {Yuan}}, \bibinfo {author}
  {\bibfnamefont {S.-J.}\ \bibnamefont {Pan}}, \bibinfo {author} {\bibfnamefont
  {H.}~\bibnamefont {Xu}}, \bibinfo {author} {\bibfnamefont {X.}~\bibnamefont
  {Cui}}, \bibinfo {author} {\bibfnamefont {M.-H.}\ \bibnamefont {Yung}},
  \bibinfo {author} {\bibfnamefont {F.}~\bibnamefont {Liu}},\ and\ \bibinfo
  {author} {\bibfnamefont {W.~E.~I.}\ \bibnamefont {Sha}},\ }\href@noop {}
  {\bibinfo {title} {Quantum-inspired beamforming optimization for quantized
  phase-only massive {MIMO} arrays}} (\bibinfo {year} {2024}),\ \Eprint
  {https://arxiv.org/abs/2409.19938} {arXiv:2409.19938} \BibitemShut {NoStop}%
\bibitem [{\citenamefont {Kim}\ \emph {et~al.}(2023)\citenamefont {Kim},
  \citenamefont {Stockley}, \citenamefont {Briggs},\ and\ \citenamefont
  {Jamieson}}]{Kim2023}%
  \BibitemOpen
  \bibfield  {author} {\bibinfo {author} {\bibfnamefont {M.}~\bibnamefont
  {Kim}}, \bibinfo {author} {\bibfnamefont {A.}~\bibnamefont {Stockley}},
  \bibinfo {author} {\bibfnamefont {K.}~\bibnamefont {Briggs}},\ and\ \bibinfo
  {author} {\bibfnamefont {K.}~\bibnamefont {Jamieson}},\ }\href@noop {}
  {\bibinfo {title} {Physics-inspired discrete-phase optimization for {3D}
  beamforming with {PIN}-diode extra-large antenna arrays}} (\bibinfo {year}
  {2023}),\ \Eprint {https://arxiv.org/abs/2311.16128} {arXiv:2311.16128}
  \BibitemShut {NoStop}%
\bibitem [{\citenamefont {Cui}\ and\ \citenamefont
  {Tellambura}(2006)}]{cui2006polynomial}%
  \BibitemOpen
  \bibfield  {author} {\bibinfo {author} {\bibfnamefont {T.}~\bibnamefont
  {Cui}}\ and\ \bibinfo {author} {\bibfnamefont {C.}~\bibnamefont
  {Tellambura}},\ }\bibfield  {title} {\bibinfo {title} {Polynomial-constrained
  detection using a penalty function and a differential-equation algorithm for
  {MIMO} systems},\ }\href {https://doi.org/10.1109/LSP.2005.862619} {\bibfield
   {journal} {\bibinfo  {journal} {IEEE Signal Processing Letters}\ }\textbf
  {\bibinfo {volume} {13}},\ \bibinfo {pages} {133} (\bibinfo {year}
  {2006})}\BibitemShut {NoStop}%
\bibitem [{\citenamefont {Verd{\'u}}(1989)}]{Verdu1989}%
  \BibitemOpen
  \bibfield  {author} {\bibinfo {author} {\bibfnamefont {S.}~\bibnamefont
  {Verd{\'u}}},\ }\bibfield  {title} {\bibinfo {title} {Computational
  complexity of optimum multiuser detection},\ }\href
  {https://doi.org/10.1007/BF01553893} {\bibfield  {journal} {\bibinfo
  {journal} {Algorithmica}\ }\textbf {\bibinfo {volume} {4}},\ \bibinfo {pages}
  {303} (\bibinfo {year} {1989})}\BibitemShut {NoStop}%
\bibitem [{\citenamefont {Kim}\ \emph {et~al.}(2019)\citenamefont {Kim},
  \citenamefont {Venturelli},\ and\ \citenamefont {Jamieson}}]{Kim2019}%
  \BibitemOpen
  \bibfield  {author} {\bibinfo {author} {\bibfnamefont {M.}~\bibnamefont
  {Kim}}, \bibinfo {author} {\bibfnamefont {D.}~\bibnamefont {Venturelli}},\
  and\ \bibinfo {author} {\bibfnamefont {K.}~\bibnamefont {Jamieson}},\
  }\bibfield  {title} {\bibinfo {title} {Leveraging quantum annealing for large
  {MIMO} processing in centralized radio access networks},\ }in\ \href
  {https://doi.org/10.1145/3341302.3342072} {\emph {\bibinfo {booktitle}
  {Proceedings of the {ACM} Special Interest Group on Data Communication
  ({SIGCOMM} '19)}}}\ (\bibinfo  {publisher} {ACM},\ \bibinfo {address} {New
  York},\ \bibinfo {year} {2019})\ pp.\ \bibinfo {pages} {241--255}\BibitemShut
  {NoStop}%
\bibitem [{\citenamefont {Cui}\ \emph {et~al.}(2022{\natexlab{a}})\citenamefont
  {Cui}, \citenamefont {Xiong}, \citenamefont {Ng},\ and\ \citenamefont
  {Hanzo}}]{Cui2022}%
  \BibitemOpen
  \bibfield  {author} {\bibinfo {author} {\bibfnamefont {J.}~\bibnamefont
  {Cui}}, \bibinfo {author} {\bibfnamefont {Y.}~\bibnamefont {Xiong}}, \bibinfo
  {author} {\bibfnamefont {S.~X.}\ \bibnamefont {Ng}},\ and\ \bibinfo {author}
  {\bibfnamefont {L.}~\bibnamefont {Hanzo}},\ }\bibfield  {title} {\bibinfo
  {title} {Quantum approximate optimization algorithm based maximum likelihood
  detection},\ }\href {https://doi.org/10.1109/TCOMM.2022.3185287} {\bibfield
  {journal} {\bibinfo  {journal} {IEEE Transactions on Communications}\
  }\textbf {\bibinfo {volume} {70}},\ \bibinfo {pages} {5386} (\bibinfo {year}
  {2022}{\natexlab{a}})},\ \Eprint {https://arxiv.org/abs/2107.05020}
  {arXiv:2107.05020} \BibitemShut {NoStop}%
\bibitem [{\citenamefont {Liu}\ \emph {et~al.}(2024)\citenamefont {Liu},
  \citenamefont {Meng}, \citenamefont {Li}, \citenamefont {Yu},\ and\
  \citenamefont {Zhang}}]{Liu2024}%
  \BibitemOpen
  \bibfield  {author} {\bibinfo {author} {\bibfnamefont {Y.}~\bibnamefont
  {Liu}}, \bibinfo {author} {\bibfnamefont {F.}~\bibnamefont {Meng}}, \bibinfo
  {author} {\bibfnamefont {Z.}~\bibnamefont {Li}}, \bibinfo {author}
  {\bibfnamefont {X.}~\bibnamefont {Yu}},\ and\ \bibinfo {author}
  {\bibfnamefont {Z.}~\bibnamefont {Zhang}},\ }\bibfield  {title} {\bibinfo
  {title} {Quantum approximate optimization algorithm for maximum likelihood
  detection in massive {MIMO}},\ }in\ \href
  {https://doi.org/10.1109/WCNC57260.2024.10571165} {\emph {\bibinfo
  {booktitle} {2024 IEEE Wireless Communications and Networking Conference
  (WCNC)}}}\ (\bibinfo {year} {2024})\ pp.\ \bibinfo {pages} {1--6},\ \Eprint
  {https://arxiv.org/abs/2510.13350} {arXiv:2510.13350} \BibitemShut {NoStop}%
\bibitem [{\citenamefont {Liu}\ \emph {et~al.}(2025)\citenamefont {Liu},
  \citenamefont {Qian}, \citenamefont {Wang}, \citenamefont {Zhang},\ and\
  \citenamefont {Yu}}]{liu2025rapidly}%
  \BibitemOpen
  \bibfield  {author} {\bibinfo {author} {\bibfnamefont {Y.}~\bibnamefont
  {Liu}}, \bibinfo {author} {\bibfnamefont {Y.}~\bibnamefont {Qian}}, \bibinfo
  {author} {\bibfnamefont {L.}~\bibnamefont {Wang}}, \bibinfo {author}
  {\bibfnamefont {Z.}~\bibnamefont {Zhang}},\ and\ \bibinfo {author}
  {\bibfnamefont {X.}~\bibnamefont {Yu}},\ }\bibfield  {title} {\bibinfo
  {title} {Rapidly trainable and shallow-compiled quantum approximate
  optimization algorithm for maximum likelihood detection},\ }\href
  {https://doi.org/10.1016/j.physleta.2025.130541} {\bibfield  {journal}
  {\bibinfo  {journal} {Physics Letters A}\ }\textbf {\bibinfo {volume}
  {548}},\ \bibinfo {pages} {130541} (\bibinfo {year} {2025})}\BibitemShut
  {NoStop}%
\bibitem [{\citenamefont {Siriwardena}\ \emph {et~al.}(2026)\citenamefont
  {Siriwardena}, \citenamefont {Luckshan}, \citenamefont {Gayan}, \citenamefont
  {Inaltekin},\ and\ \citenamefont {Shin}}]{Siriwardena2026}%
  \BibitemOpen
  \bibfield  {author} {\bibinfo {author} {\bibfnamefont {C.}~\bibnamefont
  {Siriwardena}}, \bibinfo {author} {\bibfnamefont {C.}~\bibnamefont
  {Luckshan}}, \bibinfo {author} {\bibfnamefont {S.}~\bibnamefont {Gayan}},
  \bibinfo {author} {\bibfnamefont {H.}~\bibnamefont {Inaltekin}},\ and\
  \bibinfo {author} {\bibfnamefont {W.}~\bibnamefont {Shin}},\ }\href@noop {}
  {\bibinfo {title} {Beyond binary encoding: Qudit-based {QAOA} framework for
  {ML} detection in {$M$-QAM} {MIMO} systems}} (\bibinfo {year} {2026}),\
  \Eprint {https://arxiv.org/abs/2610.30925} {arXiv:2610.30925} \BibitemShut
  {NoStop}%
\bibitem [{\citenamefont {Cui}\ \emph {et~al.}(2022{\natexlab{b}})\citenamefont
  {Cui}, \citenamefont {Long},\ and\ \citenamefont {Hanzo}}]{cui2022general}%
  \BibitemOpen
  \bibfield  {author} {\bibinfo {author} {\bibfnamefont {J.}~\bibnamefont
  {Cui}}, \bibinfo {author} {\bibfnamefont {G.~L.}\ \bibnamefont {Long}},\ and\
  \bibinfo {author} {\bibfnamefont {L.}~\bibnamefont {Hanzo}},\ }\href@noop {}
  {\bibinfo {title} {General {Hamiltonian} representation of {ML} detection
  relying on the quantum approximate optimization algorithm}} (\bibinfo {year}
  {2022}{\natexlab{b}}),\ \Eprint {https://arxiv.org/abs/2204.05126}
  {arXiv:2204.05126} \BibitemShut {NoStop}%
\bibitem [{\citenamefont {Krikidis}\ and\ \citenamefont
  {Gilbert}(2026)}]{KrikidisGilbert2025}%
  \BibitemOpen
  \bibfield  {author} {\bibinfo {author} {\bibfnamefont {I.}~\bibnamefont
  {Krikidis}}\ and\ \bibinfo {author} {\bibfnamefont {V.}~\bibnamefont
  {Gilbert}},\ }\bibfield  {title} {\bibinfo {title} {Quantum optimization in
  wireless communication systems: Principles and applications},\ }\href
  {https://doi.org/10.1109/MCOM.001.2500231} {\bibfield  {journal} {\bibinfo
  {journal} {IEEE Communications Magazine}\ }\textbf {\bibinfo {volume} {64}},\
  \bibinfo {pages} {204} (\bibinfo {year} {2026})},\ \Eprint
  {https://arxiv.org/abs/2512.02468} {arXiv:2512.02468} \BibitemShut {NoStop}%
\bibitem [{\citenamefont {Singer}(2011)}]{Singer2011}%
  \BibitemOpen
  \bibfield  {author} {\bibinfo {author} {\bibfnamefont {A.}~\bibnamefont
  {Singer}},\ }\bibfield  {title} {\bibinfo {title} {Angular synchronization by
  eigenvectors and semidefinite programming},\ }\href
  {https://doi.org/10.1016/j.acha.2010.02.001} {\bibfield  {journal} {\bibinfo
  {journal} {Applied and Computational Harmonic Analysis}\ }\textbf {\bibinfo
  {volume} {30}},\ \bibinfo {pages} {20} (\bibinfo {year} {2011})}\BibitemShut
  {NoStop}%
\bibitem [{\citenamefont {Presles}\ \emph {et~al.}(2024)\citenamefont
  {Presles}, \citenamefont {Enderli}, \citenamefont {Burel},\ and\
  \citenamefont {Baghious}}]{Presles2023}%
  \BibitemOpen
  \bibfield  {author} {\bibinfo {author} {\bibfnamefont {T.}~\bibnamefont
  {Presles}}, \bibinfo {author} {\bibfnamefont {C.}~\bibnamefont {Enderli}},
  \bibinfo {author} {\bibfnamefont {G.}~\bibnamefont {Burel}},\ and\ \bibinfo
  {author} {\bibfnamefont {E.~H.}\ \bibnamefont {Baghious}},\ }\bibfield
  {title} {\bibinfo {title} {Phase-coded radar waveform design with quantum
  annealing},\ }\href {https://doi.org/10.1049/rsn2.12490} {\bibfield
  {journal} {\bibinfo  {journal} {IET Radar, Sonar \& Navigation}\ }\textbf
  {\bibinfo {volume} {18}},\ \bibinfo {pages} {532} (\bibinfo {year} {2024})},\
  \Eprint {https://arxiv.org/abs/2305.17953} {arXiv:2305.17953} \BibitemShut
  {NoStop}%
\bibitem [{\citenamefont {Ross}\ \emph {et~al.}(2022)\citenamefont {Ross},
  \citenamefont {Gradoni}, \citenamefont {Lim},\ and\ \citenamefont
  {Peng}}]{Ross2022}%
  \BibitemOpen
  \bibfield  {author} {\bibinfo {author} {\bibfnamefont {C.}~\bibnamefont
  {Ross}}, \bibinfo {author} {\bibfnamefont {G.}~\bibnamefont {Gradoni}},
  \bibinfo {author} {\bibfnamefont {Q.~J.}\ \bibnamefont {Lim}},\ and\ \bibinfo
  {author} {\bibfnamefont {Z.}~\bibnamefont {Peng}},\ }\bibfield  {title}
  {\bibinfo {title} {Engineering reflective metasurfaces with {Ising}
  {Hamiltonian} and quantum annealing},\ }\href
  {https://doi.org/10.1109/TAP.2021.3137424} {\bibfield  {journal} {\bibinfo
  {journal} {IEEE Transactions on Antennas and Propagation}\ }\textbf {\bibinfo
  {volume} {70}},\ \bibinfo {pages} {2841} (\bibinfo {year}
  {2022})}\BibitemShut {NoStop}%
\bibitem [{\citenamefont {Krikidis}\ \emph {et~al.}(2025)\citenamefont
  {Krikidis}, \citenamefont {Psomas},\ and\ \citenamefont
  {Zheng}}]{Krikidis2025IM}%
  \BibitemOpen
  \bibfield  {author} {\bibinfo {author} {\bibfnamefont {I.}~\bibnamefont
  {Krikidis}}, \bibinfo {author} {\bibfnamefont {C.}~\bibnamefont {Psomas}},\
  and\ \bibinfo {author} {\bibfnamefont {G.}~\bibnamefont {Zheng}},\ }\bibfield
   {title} {\bibinfo {title} {1-bit {RIS}-aided index modulation with quantum
  annealing},\ }\href {https://doi.org/10.1109/JSTSP.2025.3615527} {\bibfield
  {journal} {\bibinfo  {journal} {IEEE Journal of Selected Topics in Signal
  Processing}\ }\textbf {\bibinfo {volume} {19}},\ \bibinfo {pages} {881}
  (\bibinfo {year} {2025})},\ \Eprint {https://arxiv.org/abs/2509.18932}
  {arXiv:2509.18932} \BibitemShut {NoStop}%
\bibitem [{\citenamefont {Okamoto}\ \emph {et~al.}(2026)\citenamefont
  {Okamoto}, \citenamefont {Ishikawa}, \citenamefont {Kitayama}, \citenamefont
  {Hama}, \citenamefont {Inaba}, \citenamefont {Honjo}, \citenamefont
  {Takesue},\ and\ \citenamefont {Takahashi}}]{Okamoto2026}%
  \BibitemOpen
  \bibfield  {author} {\bibinfo {author} {\bibfnamefont {T.}~\bibnamefont
  {Okamoto}}, \bibinfo {author} {\bibfnamefont {N.}~\bibnamefont {Ishikawa}},
  \bibinfo {author} {\bibfnamefont {D.}~\bibnamefont {Kitayama}}, \bibinfo
  {author} {\bibfnamefont {Y.}~\bibnamefont {Hama}}, \bibinfo {author}
  {\bibfnamefont {K.}~\bibnamefont {Inaba}}, \bibinfo {author} {\bibfnamefont
  {T.}~\bibnamefont {Honjo}}, \bibinfo {author} {\bibfnamefont
  {H.}~\bibnamefont {Takesue}},\ and\ \bibinfo {author} {\bibfnamefont
  {H.}~\bibnamefont {Takahashi}},\ }\href@noop {} {\bibinfo {title} {Low-cost
  {RIS} codebook design for mobile {mmWave} users with row-column phase
  control}} (\bibinfo {year} {2026}),\ \Eprint
  {https://arxiv.org/abs/2604.00480} {arXiv:2604.00480} \BibitemShut {NoStop}%
\bibitem [{\citenamefont {Pasquale}\ \emph {et~al.}(2026)\citenamefont
  {Pasquale}, \citenamefont {{\AA}sgrim}, \citenamefont {Markidis},\ and\
  \citenamefont {Quevedo-Teruel}}]{Pasquale2026}%
  \BibitemOpen
  \bibfield  {author} {\bibinfo {author} {\bibfnamefont {M.}~\bibnamefont
  {Pasquale}}, \bibinfo {author} {\bibfnamefont {E.~M.}\ \bibnamefont
  {{\AA}sgrim}}, \bibinfo {author} {\bibfnamefont {S.}~\bibnamefont
  {Markidis}},\ and\ \bibinfo {author} {\bibfnamefont {O.}~\bibnamefont
  {Quevedo-Teruel}},\ }\href@noop {} {\bibinfo {title} {Quantum optimization
  for electromagnetics: Physics-informed {QAOA} for reconfigurable intelligent
  surfaces}} (\bibinfo {year} {2026}),\ \Eprint
  {https://arxiv.org/abs/2605.06048} {arXiv:2605.06048} \BibitemShut {NoStop}%
\bibitem [{\citenamefont {Khalil}\ \emph {et~al.}(2025)\citenamefont {Khalil},
  \citenamefont {Wang},\ and\ \citenamefont {Choi}}]{Khalil2025}%
  \BibitemOpen
  \bibfield  {author} {\bibinfo {author} {\bibfnamefont {M.}~\bibnamefont
  {Khalil}}, \bibinfo {author} {\bibfnamefont {K.}~\bibnamefont {Wang}},\ and\
  \bibinfo {author} {\bibfnamefont {J.}~\bibnamefont {Choi}},\ }\href@noop {}
  {\bibinfo {title} {Enhancing satellite quantum key distribution with
  dual-band reconfigurable intelligent surfaces}} (\bibinfo {year} {2025}),\
  \Eprint {https://arxiv.org/abs/2507.03246} {arXiv:2507.03246} \BibitemShut
  {NoStop}%
\bibitem [{\citenamefont {Wakerly}(2006)}]{Wakerly}%
  \BibitemOpen
  \bibfield  {author} {\bibinfo {author} {\bibfnamefont {J.~F.}\ \bibnamefont
  {Wakerly}},\ }\href@noop {} {\emph {\bibinfo {title} {Digital Design:
  Principles and Practices}}},\ \bibinfo {edition} {4th}\ ed.\ (\bibinfo
  {publisher} {Pearson},\ \bibinfo {year} {2006})\BibitemShut {NoStop}%
\bibitem [{\citenamefont {Davies}(1969)}]{Davies1969}%
  \BibitemOpen
  \bibfield  {author} {\bibinfo {author} {\bibfnamefont {A.~C.}\ \bibnamefont
  {Davies}},\ }\bibfield  {title} {\bibinfo {title} {Digital generation of
  low-frequency sine waves},\ }\href {https://doi.org/10.1109/TIM.1969.4313775}
  {\bibfield  {journal} {\bibinfo  {journal} {IEEE Transactions on
  Instrumentation and Measurement}\ }\textbf {\bibinfo {volume} {18}},\
  \bibinfo {pages} {97} (\bibinfo {year} {1969})}\BibitemShut {NoStop}%
\bibitem [{\citenamefont {Dunbar}(2022)}]{Dunbar2022}%
  \BibitemOpen
  \bibfield  {author} {\bibinfo {author} {\bibfnamefont {S.}~\bibnamefont
  {Dunbar}},\ }\href@noop {} {\emph {\bibinfo {title} {The {Davies} sinusoidal
  generator}}},\ \bibinfo {type} {Application note}\ \bibinfo {number}
  {SBOA550}\ (\bibinfo  {institution} {Texas Instruments},\ \bibinfo {year}
  {2022})\BibitemShut {NoStop}%
\bibitem [{\citenamefont {Davies}\ \emph {et~al.}(2026)\citenamefont {Davies},
  \citenamefont {Aitsam}, \citenamefont {Stone}, \citenamefont {Di~Nuovo},\
  and\ \citenamefont {Han}}]{Davies2026}%
  \BibitemOpen
  \bibfield  {author} {\bibinfo {author} {\bibfnamefont {S.}~\bibnamefont
  {Davies}}, \bibinfo {author} {\bibfnamefont {M.}~\bibnamefont {Aitsam}},
  \bibinfo {author} {\bibfnamefont {M.-T.}\ \bibnamefont {Stone}}, \bibinfo
  {author} {\bibfnamefont {A.}~\bibnamefont {Di~Nuovo}},\ and\ \bibinfo
  {author} {\bibfnamefont {L.}~\bibnamefont {Han}},\ }\href@noop {} {\bibinfo
  {title} {Beyond the {Hamming} cliff: Compact spatial encodings preserving
  semantic distance in spiking neural networks}} (\bibinfo {year} {2026}),\
  \Eprint {https://arxiv.org/abs/2610.22083} {arXiv:2610.22083} \BibitemShut
  {NoStop}%
\bibitem [{\citenamefont {Dalzell}\ \emph {et~al.}(2025)\citenamefont
  {Dalzell}, \citenamefont {McArdle}, \citenamefont {Berta}, \citenamefont
  {Bienias}, \citenamefont {Chen}, \citenamefont {Gily{\'e}n}, \citenamefont
  {Hann}, \citenamefont {Kastoryano}, \citenamefont {Khabiboulline},
  \citenamefont {Kubica}, \citenamefont {Salton}, \citenamefont {Wang},\ and\
  \citenamefont {Brand{\~a}o}}]{Dalzell2025}%
  \BibitemOpen
  \bibfield  {author} {\bibinfo {author} {\bibfnamefont {A.~M.}\ \bibnamefont
  {Dalzell}}, \bibinfo {author} {\bibfnamefont {S.}~\bibnamefont {McArdle}},
  \bibinfo {author} {\bibfnamefont {M.}~\bibnamefont {Berta}}, \bibinfo
  {author} {\bibfnamefont {P.}~\bibnamefont {Bienias}}, \bibinfo {author}
  {\bibfnamefont {C.-F.}\ \bibnamefont {Chen}}, \bibinfo {author}
  {\bibfnamefont {A.}~\bibnamefont {Gily{\'e}n}}, \bibinfo {author}
  {\bibfnamefont {C.~T.}\ \bibnamefont {Hann}}, \bibinfo {author}
  {\bibfnamefont {M.~J.}\ \bibnamefont {Kastoryano}}, \bibinfo {author}
  {\bibfnamefont {E.~T.}\ \bibnamefont {Khabiboulline}}, \bibinfo {author}
  {\bibfnamefont {A.}~\bibnamefont {Kubica}}, \bibinfo {author} {\bibfnamefont
  {G.}~\bibnamefont {Salton}}, \bibinfo {author} {\bibfnamefont
  {S.}~\bibnamefont {Wang}},\ and\ \bibinfo {author} {\bibfnamefont {F.~G.
  S.~L.}\ \bibnamefont {Brand{\~a}o}},\ }\href
  {https://doi.org/10.1017/9781009639651} {\emph {\bibinfo {title} {Quantum
  Algorithms: A Survey of Applications and End-to-end Complexities}}}\
  (\bibinfo  {publisher} {Cambridge University Press},\ \bibinfo {address}
  {Cambridge},\ \bibinfo {year} {2025})\ \Eprint
  {https://arxiv.org/abs/2310.03011} {arXiv:2310.03011} \BibitemShut {NoStop}%
\bibitem [{\citenamefont {Babbush}\ \emph {et~al.}(2026)\citenamefont
  {Babbush}, \citenamefont {King}, \citenamefont {Boixo}, \citenamefont
  {Huggins}, \citenamefont {Khattar}, \citenamefont {Low}, \citenamefont
  {McClean}, \citenamefont {O'Brien},\ and\ \citenamefont
  {Rubin}}]{Babbush2026}%
  \BibitemOpen
  \bibfield  {author} {\bibinfo {author} {\bibfnamefont {R.}~\bibnamefont
  {Babbush}}, \bibinfo {author} {\bibfnamefont {R.}~\bibnamefont {King}},
  \bibinfo {author} {\bibfnamefont {S.}~\bibnamefont {Boixo}}, \bibinfo
  {author} {\bibfnamefont {W.}~\bibnamefont {Huggins}}, \bibinfo {author}
  {\bibfnamefont {T.}~\bibnamefont {Khattar}}, \bibinfo {author} {\bibfnamefont
  {G.~H.}\ \bibnamefont {Low}}, \bibinfo {author} {\bibfnamefont {J.~R.}\
  \bibnamefont {McClean}}, \bibinfo {author} {\bibfnamefont {T.}~\bibnamefont
  {O'Brien}},\ and\ \bibinfo {author} {\bibfnamefont {N.~C.}\ \bibnamefont
  {Rubin}},\ }\bibfield  {title} {\bibinfo {title} {Grand challenge of quantum
  applications},\ }\href {https://doi.org/10.1103/6r9l-lynr} {\bibfield
  {journal} {\bibinfo  {journal} {PRX Quantum}\ }\textbf {\bibinfo {volume}
  {7}},\ \bibinfo {pages} {020101} (\bibinfo {year} {2026})},\ \Eprint
  {https://arxiv.org/abs/2511.09124} {arXiv:2511.09124} \BibitemShut {NoStop}%
\bibitem [{\citenamefont {Toulouse}(1977)}]{Toulouse1977}%
  \BibitemOpen
  \bibfield  {author} {\bibinfo {author} {\bibfnamefont {G.}~\bibnamefont
  {Toulouse}},\ }\bibfield  {title} {\bibinfo {title} {Theory of the
  frustration effect in spin glasses: {I}},\ }\href@noop {} {\bibfield
  {journal} {\bibinfo  {journal} {Communications on Physics}\ }\textbf
  {\bibinfo {volume} {2}},\ \bibinfo {pages} {115} (\bibinfo {year}
  {1977})}\BibitemShut {NoStop}%
\bibitem [{\citenamefont {Villain}(1977)}]{Villain1977}%
  \BibitemOpen
  \bibfield  {author} {\bibinfo {author} {\bibfnamefont {J.}~\bibnamefont
  {Villain}},\ }\bibfield  {title} {\bibinfo {title} {Spin glass with
  non-random interactions},\ }\href
  {https://doi.org/10.1088/0022-3719/10/10/014} {\bibfield  {journal} {\bibinfo
   {journal} {Journal of Physics C: Solid State Physics}\ }\textbf {\bibinfo
  {volume} {10}},\ \bibinfo {pages} {1717} (\bibinfo {year}
  {1977})}\BibitemShut {NoStop}%
\bibitem [{\citenamefont {Mari\'c}\ \emph
  {et~al.}(2020{\natexlab{a}})\citenamefont {Mari\'c}, \citenamefont
  {Giampaolo}, \citenamefont {Kui\'c},\ and\ \citenamefont
  {Franchini}}]{Maric2020NJP}%
  \BibitemOpen
  \bibfield  {author} {\bibinfo {author} {\bibfnamefont {V.}~\bibnamefont
  {Mari\'c}}, \bibinfo {author} {\bibfnamefont {S.~M.}\ \bibnamefont
  {Giampaolo}}, \bibinfo {author} {\bibfnamefont {D.}~\bibnamefont {Kui\'c}},\
  and\ \bibinfo {author} {\bibfnamefont {F.}~\bibnamefont {Franchini}},\
  }\bibfield  {title} {\bibinfo {title} {The frustration of being odd: how
  boundary conditions can destroy local order},\ }\href
  {https://doi.org/10.1088/1367-2630/aba064} {\bibfield  {journal} {\bibinfo
  {journal} {New Journal of Physics}\ }\textbf {\bibinfo {volume} {22}},\
  \bibinfo {pages} {083024} (\bibinfo {year} {2020}{\natexlab{a}})},\ \Eprint
  {https://arxiv.org/abs/1908.10876} {arXiv:1908.10876} \BibitemShut {NoStop}%
\bibitem [{\citenamefont {Mari\'c}\ \emph
  {et~al.}(2020{\natexlab{b}})\citenamefont {Mari\'c}, \citenamefont
  {Giampaolo},\ and\ \citenamefont {Franchini}}]{Maric2020CP}%
  \BibitemOpen
  \bibfield  {author} {\bibinfo {author} {\bibfnamefont {V.}~\bibnamefont
  {Mari\'c}}, \bibinfo {author} {\bibfnamefont {S.~M.}\ \bibnamefont
  {Giampaolo}},\ and\ \bibinfo {author} {\bibfnamefont {F.}~\bibnamefont
  {Franchini}},\ }\bibfield  {title} {\bibinfo {title} {Quantum phase
  transition induced by topological frustration},\ }\href
  {https://doi.org/10.1038/s42005-020-00486-z} {\bibfield  {journal} {\bibinfo
  {journal} {Communications Physics}\ }\textbf {\bibinfo {volume} {3}},\
  \bibinfo {pages} {220} (\bibinfo {year} {2020}{\natexlab{b}})},\ \Eprint
  {https://arxiv.org/abs/2002.07197} {arXiv:2002.07197} \BibitemShut {NoStop}%
\bibitem [{\citenamefont {Roberts}\ \emph {et~al.}(2020)\citenamefont
  {Roberts}, \citenamefont {Cincio}, \citenamefont {Saxena}, \citenamefont
  {Petukhov},\ and\ \citenamefont {Knysh}}]{Roberts2020}%
  \BibitemOpen
  \bibfield  {author} {\bibinfo {author} {\bibfnamefont {D.}~\bibnamefont
  {Roberts}}, \bibinfo {author} {\bibfnamefont {L.}~\bibnamefont {Cincio}},
  \bibinfo {author} {\bibfnamefont {A.}~\bibnamefont {Saxena}}, \bibinfo
  {author} {\bibfnamefont {A.}~\bibnamefont {Petukhov}},\ and\ \bibinfo
  {author} {\bibfnamefont {S.}~\bibnamefont {Knysh}},\ }\bibfield  {title}
  {\bibinfo {title} {Noise amplification at spin-glass bottlenecks of quantum
  annealing: A solvable model},\ }\href
  {https://doi.org/10.1103/PhysRevA.101.042317} {\bibfield  {journal} {\bibinfo
   {journal} {Physical Review A}\ }\textbf {\bibinfo {volume} {101}},\ \bibinfo
  {pages} {042317} (\bibinfo {year} {2020})},\ \Eprint
  {https://arxiv.org/abs/1909.00322} {arXiv:1909.00322} \BibitemShut {NoStop}%
\bibitem [{\citenamefont {C\^ot\'e}\ \emph {et~al.}(2023)\citenamefont
  {C\^ot\'e}, \citenamefont {Sauvage}, \citenamefont {Larocca}, \citenamefont
  {Jonsson}, \citenamefont {Cincio},\ and\ \citenamefont {Albash}}]{Cote2023}%
  \BibitemOpen
  \bibfield  {author} {\bibinfo {author} {\bibfnamefont {J.}~\bibnamefont
  {C\^ot\'e}}, \bibinfo {author} {\bibfnamefont {F.}~\bibnamefont {Sauvage}},
  \bibinfo {author} {\bibfnamefont {M.}~\bibnamefont {Larocca}}, \bibinfo
  {author} {\bibfnamefont {M.}~\bibnamefont {Jonsson}}, \bibinfo {author}
  {\bibfnamefont {L.}~\bibnamefont {Cincio}},\ and\ \bibinfo {author}
  {\bibfnamefont {T.}~\bibnamefont {Albash}},\ }\bibfield  {title} {\bibinfo
  {title} {Diabatic quantum annealing for the frustrated ring model},\ }\href
  {https://doi.org/10.1088/2058-9565/acfbaa} {\bibfield  {journal} {\bibinfo
  {journal} {Quantum Science and Technology}\ }\textbf {\bibinfo {volume}
  {8}},\ \bibinfo {pages} {045033} (\bibinfo {year} {2023})}\BibitemShut
  {NoStop}%
\bibitem [{\citenamefont {Wang}\ \emph {et~al.}(2025)\citenamefont {Wang},
  \citenamefont {Arezzo}, \citenamefont {Thengil}, \citenamefont {Pecci},\ and\
  \citenamefont {Santoro}}]{Wang2025}%
  \BibitemOpen
  \bibfield  {author} {\bibinfo {author} {\bibfnamefont {R.}~\bibnamefont
  {Wang}}, \bibinfo {author} {\bibfnamefont {V.~R.}\ \bibnamefont {Arezzo}},
  \bibinfo {author} {\bibfnamefont {K.}~\bibnamefont {Thengil}}, \bibinfo
  {author} {\bibfnamefont {G.}~\bibnamefont {Pecci}},\ and\ \bibinfo {author}
  {\bibfnamefont {G.~E.}\ \bibnamefont {Santoro}},\ }\bibfield  {title}
  {\bibinfo {title} {From exponential to quadratic: Optimal control for a
  frustrated {Ising} ring model},\ }\href
  {https://doi.org/10.1088/2058-9565/ade6a5} {\bibfield  {journal} {\bibinfo
  {journal} {Quantum Science and Technology}\ }\textbf {\bibinfo {volume}
  {10}},\ \bibinfo {pages} {035052} (\bibinfo {year} {2025})},\ \Eprint
  {https://arxiv.org/abs/2502.17015} {arXiv:2502.17015} \BibitemShut {NoStop}%
\bibitem [{\citenamefont {Arezzo}\ \emph {et~al.}(2026)\citenamefont {Arezzo},
  \citenamefont {Thengil},\ and\ \citenamefont {Santoro}}]{Arezzo2026}%
  \BibitemOpen
  \bibfield  {author} {\bibinfo {author} {\bibfnamefont {V.~R.}\ \bibnamefont
  {Arezzo}}, \bibinfo {author} {\bibfnamefont {K.}~\bibnamefont {Thengil}},\
  and\ \bibinfo {author} {\bibfnamefont {G.~E.}\ \bibnamefont {Santoro}},\
  }\bibfield  {title} {\bibinfo {title} {Continuous-time quantum control across
  an exponentially small bottleneck in a frustrated {Ising} ring model},\
  }\href {https://doi.org/10.1103/wwqn-c9cb} {\bibfield  {journal} {\bibinfo
  {journal} {Physical Review A}\ }\textbf {\bibinfo {volume} {114}},\ \bibinfo
  {pages} {042438} (\bibinfo {year} {2026})},\ \Eprint
  {https://arxiv.org/abs/2606.07168} {arXiv:2606.07168} \BibitemShut {NoStop}%
\bibitem [{\citenamefont {Thengil}\ \emph {et~al.}(2026)\citenamefont
  {Thengil}, \citenamefont {Arezzo},\ and\ \citenamefont
  {Santoro}}]{Thengil2026}%
  \BibitemOpen
  \bibfield  {author} {\bibinfo {author} {\bibfnamefont {K.}~\bibnamefont
  {Thengil}}, \bibinfo {author} {\bibfnamefont {V.~R.}\ \bibnamefont
  {Arezzo}},\ and\ \bibinfo {author} {\bibfnamefont {G.~E.}\ \bibnamefont
  {Santoro}},\ }\href@noop {} {\bibinfo {title} {Digital techniques for the
  frustrated {Ising} ring: the role of counter-diabatic terms}} (\bibinfo
  {year} {2026}),\ \Eprint {https://arxiv.org/abs/2607.23074}
  {arXiv:2607.23074} \BibitemShut {NoStop}%
\bibitem [{\citenamefont {Wang}\ \emph {et~al.}(2026)\citenamefont {Wang},
  \citenamefont {Weidinger}, \citenamefont {Mbeng}, \citenamefont {Lechner},\
  and\ \citenamefont {Santoro}}]{Wang2026}%
  \BibitemOpen
  \bibfield  {author} {\bibinfo {author} {\bibfnamefont {R.}~\bibnamefont
  {Wang}}, \bibinfo {author} {\bibfnamefont {A.}~\bibnamefont {Weidinger}},
  \bibinfo {author} {\bibfnamefont {G.~B.}\ \bibnamefont {Mbeng}}, \bibinfo
  {author} {\bibfnamefont {W.}~\bibnamefont {Lechner}},\ and\ \bibinfo {author}
  {\bibfnamefont {G.~E.}\ \bibnamefont {Santoro}},\ }\bibfield  {title}
  {\bibinfo {title} {Parity mapping for quantum optimization on frustrated
  {Ising} rings},\ }\href {https://doi.org/10.1088/2058-9565/aec6d6} {\bibfield
   {journal} {\bibinfo  {journal} {Quantum Science and Technology}\ }\textbf
  {\bibinfo {volume} {11}},\ \bibinfo {pages} {0450f9} (\bibinfo {year}
  {2026})},\ \Eprint {https://arxiv.org/abs/2608.12213} {arXiv:2608.12213}
  \BibitemShut {NoStop}%
\bibitem [{\citenamefont {Nishimori}(2001)}]{Nishimori2001}%
  \BibitemOpen
  \bibfield  {author} {\bibinfo {author} {\bibfnamefont {H.}~\bibnamefont
  {Nishimori}},\ }\href
  {https://doi.org/10.1093/acprof:oso/9780198509417.001.0001} {\emph {\bibinfo
  {title} {Statistical Physics of Spin Glasses and Information Processing: An
  Introduction}}}\ (\bibinfo  {publisher} {Oxford University Press},\ \bibinfo
  {address} {Oxford},\ \bibinfo {year} {2001})\BibitemShut {NoStop}%
\bibitem [{\citenamefont {King}\ \emph {et~al.}(2018)\citenamefont {King} \emph
  {et~al.}}]{King2018}%
  \BibitemOpen
  \bibfield  {author} {\bibinfo {author} {\bibfnamefont {A.~D.}\ \bibnamefont
  {King}} \emph {et~al.},\ }\bibfield  {title} {\bibinfo {title} {Observation
  of topological phenomena in a programmable lattice of 1,800 qubits},\ }\href
  {https://doi.org/10.1038/s41586-018-0410-x} {\bibfield  {journal} {\bibinfo
  {journal} {Nature}\ }\textbf {\bibinfo {volume} {560}},\ \bibinfo {pages}
  {456} (\bibinfo {year} {2018})},\ \Eprint {https://arxiv.org/abs/1803.02047}
  {arXiv:1803.02047} \BibitemShut {NoStop}%
\bibitem [{\citenamefont {Schumm}\ \emph {et~al.}(2024)\citenamefont {Schumm},
  \citenamefont {Shao}, \citenamefont {Guo}, \citenamefont {Mila},\ and\
  \citenamefont {Sandvik}}]{Schumm2024}%
  \BibitemOpen
  \bibfield  {author} {\bibinfo {author} {\bibfnamefont {G.}~\bibnamefont
  {Schumm}}, \bibinfo {author} {\bibfnamefont {H.}~\bibnamefont {Shao}},
  \bibinfo {author} {\bibfnamefont {W.}~\bibnamefont {Guo}}, \bibinfo {author}
  {\bibfnamefont {F.}~\bibnamefont {Mila}},\ and\ \bibinfo {author}
  {\bibfnamefont {A.~W.}\ \bibnamefont {Sandvik}},\ }\bibfield  {title}
  {\bibinfo {title} {Primary and secondary order parameters in the fully
  frustrated transverse-field {Ising} model on the square lattice},\ }\href
  {https://doi.org/10.1103/PhysRevB.109.L140408} {\bibfield  {journal}
  {\bibinfo  {journal} {Physical Review B}\ }\textbf {\bibinfo {volume}
  {109}},\ \bibinfo {pages} {L140408} (\bibinfo {year} {2024})},\ \Eprint
  {https://arxiv.org/abs/2309.02407} {arXiv:2309.02407} \BibitemShut {NoStop}%
\bibitem [{\citenamefont {Ali}\ \emph {et~al.}(2024)\citenamefont {Ali},
  \citenamefont {Xu}, \citenamefont {Bernoudy}, \citenamefont {Nocera},
  \citenamefont {King},\ and\ \citenamefont {Banerjee}}]{Ali2024}%
  \BibitemOpen
  \bibfield  {author} {\bibinfo {author} {\bibfnamefont {A.}~\bibnamefont
  {Ali}}, \bibinfo {author} {\bibfnamefont {H.}~\bibnamefont {Xu}}, \bibinfo
  {author} {\bibfnamefont {W.}~\bibnamefont {Bernoudy}}, \bibinfo {author}
  {\bibfnamefont {A.}~\bibnamefont {Nocera}}, \bibinfo {author} {\bibfnamefont
  {A.~D.}\ \bibnamefont {King}},\ and\ \bibinfo {author} {\bibfnamefont
  {A.}~\bibnamefont {Banerjee}},\ }\bibfield  {title} {\bibinfo {title}
  {Quantum quench dynamics of geometrically frustrated {Ising} models},\ }\href
  {https://doi.org/10.1038/s41467-024-54701-4} {\bibfield  {journal} {\bibinfo
  {journal} {Nature Communications}\ }\textbf {\bibinfo {volume} {15}},\
  \bibinfo {pages} {10756} (\bibinfo {year} {2024})},\ \Eprint
  {https://arxiv.org/abs/2403.00091} {arXiv:2403.00091} \BibitemShut {NoStop}%
\bibitem [{\citenamefont {Ziegler}(1995)}]{Ziegler1995}%
  \BibitemOpen
  \bibfield  {author} {\bibinfo {author} {\bibfnamefont {G.~M.}\ \bibnamefont
  {Ziegler}},\ }\href {https://doi.org/10.1007/978-1-4613-8431-1} {\emph
  {\bibinfo {title} {Lectures on Polytopes}}},\ \bibinfo {series} {Graduate
  Texts in Mathematics}, Vol.\ \bibinfo {volume} {152}\ (\bibinfo  {publisher}
  {Springer},\ \bibinfo {address} {New York},\ \bibinfo {year}
  {1995})\BibitemShut {NoStop}%
\bibitem [{\citenamefont {Ostlund}(1981)}]{Ostlund1981}%
  \BibitemOpen
  \bibfield  {author} {\bibinfo {author} {\bibfnamefont {S.}~\bibnamefont
  {Ostlund}},\ }\bibfield  {title} {\bibinfo {title} {Incommensurate and
  commensurate phases in asymmetric clock models},\ }\href
  {https://doi.org/10.1103/PhysRevB.24.398} {\bibfield  {journal} {\bibinfo
  {journal} {Physical Review B}\ }\textbf {\bibinfo {volume} {24}},\ \bibinfo
  {pages} {398} (\bibinfo {year} {1981})}\BibitemShut {NoStop}%
\bibitem [{\citenamefont {Huse}(1981)}]{Huse1981}%
  \BibitemOpen
  \bibfield  {author} {\bibinfo {author} {\bibfnamefont {D.~A.}\ \bibnamefont
  {Huse}},\ }\bibfield  {title} {\bibinfo {title} {Simple three-state model
  with infinitely many phases},\ }\href
  {https://doi.org/10.1103/PhysRevB.24.5180} {\bibfield  {journal} {\bibinfo
  {journal} {Physical Review B}\ }\textbf {\bibinfo {volume} {24}},\ \bibinfo
  {pages} {5180} (\bibinfo {year} {1981})}\BibitemShut {NoStop}%
\bibitem [{\citenamefont {Mardia}\ and\ \citenamefont
  {Jupp}(2000)}]{MardiaJupp2000}%
  \BibitemOpen
  \bibfield  {author} {\bibinfo {author} {\bibfnamefont {K.~V.}\ \bibnamefont
  {Mardia}}\ and\ \bibinfo {author} {\bibfnamefont {P.~E.}\ \bibnamefont
  {Jupp}},\ }\href {https://doi.org/10.1002/9780470316979} {\emph {\bibinfo
  {title} {Directional Statistics}}},\ Wiley Series in Probability and
  Statistics\ (\bibinfo  {publisher} {John Wiley \& Sons},\ \bibinfo {address}
  {Chichester},\ \bibinfo {year} {2000})\BibitemShut {NoStop}%
\bibitem [{\citenamefont {Dummit}\ and\ \citenamefont
  {Foote}(2004)}]{DummitFoote2004}%
  \BibitemOpen
  \bibfield  {author} {\bibinfo {author} {\bibfnamefont {D.~S.}\ \bibnamefont
  {Dummit}}\ and\ \bibinfo {author} {\bibfnamefont {R.~M.}\ \bibnamefont
  {Foote}},\ }\href@noop {} {\emph {\bibinfo {title} {Abstract Algebra}}},\
  \bibinfo {edition} {3rd}\ ed.\ (\bibinfo  {publisher} {John Wiley \& Sons},\
  \bibinfo {address} {Hoboken, NJ},\ \bibinfo {year} {2004})\BibitemShut
  {NoStop}%
\bibitem [{\citenamefont {Zhang}\ and\ \citenamefont
  {Huang}(2006)}]{ZhangHuang2006}%
  \BibitemOpen
  \bibfield  {author} {\bibinfo {author} {\bibfnamefont {S.}~\bibnamefont
  {Zhang}}\ and\ \bibinfo {author} {\bibfnamefont {Y.}~\bibnamefont {Huang}},\
  }\bibfield  {title} {\bibinfo {title} {Complex quadratic optimization and
  semidefinite programming},\ }\href {https://doi.org/10.1137/04061341X}
  {\bibfield  {journal} {\bibinfo  {journal} {SIAM Journal on Optimization}\
  }\textbf {\bibinfo {volume} {16}},\ \bibinfo {pages} {871} (\bibinfo {year}
  {2006})}\BibitemShut {NoStop}%
\bibitem [{\citenamefont {Luo}\ \emph {et~al.}(2010)\citenamefont {Luo},
  \citenamefont {Ma}, \citenamefont {So}, \citenamefont {Ye},\ and\
  \citenamefont {Zhang}}]{Luo2010}%
  \BibitemOpen
  \bibfield  {author} {\bibinfo {author} {\bibfnamefont {Z.-Q.}\ \bibnamefont
  {Luo}}, \bibinfo {author} {\bibfnamefont {W.-K.}\ \bibnamefont {Ma}},
  \bibinfo {author} {\bibfnamefont {A.~M.-C.}\ \bibnamefont {So}}, \bibinfo
  {author} {\bibfnamefont {Y.}~\bibnamefont {Ye}},\ and\ \bibinfo {author}
  {\bibfnamefont {S.}~\bibnamefont {Zhang}},\ }\bibfield  {title} {\bibinfo
  {title} {Semidefinite relaxation of quadratic optimization problems},\ }\href
  {https://doi.org/10.1109/MSP.2010.936019} {\bibfield  {journal} {\bibinfo
  {journal} {IEEE Signal Processing Magazine}\ }\textbf {\bibinfo {volume}
  {27}},\ \bibinfo {pages} {20} (\bibinfo {year} {2010})}\BibitemShut {NoStop}%
\bibitem [{\citenamefont {Pekcan}\ and\ \citenamefont
  {Ayanoglu}(2024)}]{Pekcan2024}%
  \BibitemOpen
  \bibfield  {author} {\bibinfo {author} {\bibfnamefont {D.~K.}\ \bibnamefont
  {Pekcan}}\ and\ \bibinfo {author} {\bibfnamefont {E.}~\bibnamefont
  {Ayanoglu}},\ }\bibfield  {title} {\bibinfo {title} {Achieving optimum
  received power for discrete-phase {RIS}s with elementwise updates in the
  least number of steps},\ }\href {https://doi.org/10.1109/OJCOMS.2024.3386559}
  {\bibfield  {journal} {\bibinfo  {journal} {IEEE Open Journal of the
  Communications Society}\ }\textbf {\bibinfo {volume} {5}},\ \bibinfo {pages}
  {2706} (\bibinfo {year} {2024})},\ \Eprint {https://arxiv.org/abs/2311.07686}
  {arXiv:2311.07686} \BibitemShut {NoStop}%
\bibitem [{\citenamefont {Huse}\ and\ \citenamefont
  {Seung}(1990)}]{HuseSeung1990}%
  \BibitemOpen
  \bibfield  {author} {\bibinfo {author} {\bibfnamefont {D.~A.}\ \bibnamefont
  {Huse}}\ and\ \bibinfo {author} {\bibfnamefont {H.~S.}\ \bibnamefont
  {Seung}},\ }\bibfield  {title} {\bibinfo {title} {Possible vortex-glass
  transition in a model random superconductor},\ }\href
  {https://doi.org/10.1103/PhysRevB.42.1059} {\bibfield  {journal} {\bibinfo
  {journal} {Physical Review B}\ }\textbf {\bibinfo {volume} {42}},\ \bibinfo
  {pages} {1059} (\bibinfo {year} {1990})}\BibitemShut {NoStop}%
\bibitem [{\citenamefont {Brouwer}\ and\ \citenamefont
  {Haemers}(2012)}]{BrouwerHaemers2012}%
  \BibitemOpen
  \bibfield  {author} {\bibinfo {author} {\bibfnamefont {A.~E.}\ \bibnamefont
  {Brouwer}}\ and\ \bibinfo {author} {\bibfnamefont {W.~H.}\ \bibnamefont
  {Haemers}},\ }\href {https://doi.org/10.1007/978-1-4614-1939-6} {\emph
  {\bibinfo {title} {Spectra of Graphs}}},\ Universitext\ (\bibinfo
  {publisher} {Springer},\ \bibinfo {address} {New York},\ \bibinfo {year}
  {2012})\BibitemShut {NoStop}%
\bibitem [{\citenamefont {Trotter}(1959)}]{Trotter1959}%
  \BibitemOpen
  \bibfield  {author} {\bibinfo {author} {\bibfnamefont {H.~F.}\ \bibnamefont
  {Trotter}},\ }\bibfield  {title} {\bibinfo {title} {On the product of
  semi-groups of operators},\ }\href
  {https://doi.org/10.1090/S0002-9939-1959-0108732-6} {\bibfield  {journal}
  {\bibinfo  {journal} {Proceedings of the American Mathematical Society}\
  }\textbf {\bibinfo {volume} {10}},\ \bibinfo {pages} {545} (\bibinfo {year}
  {1959})}\BibitemShut {NoStop}%
\bibitem [{\citenamefont {Suzuki}(1991)}]{Suzuki1991}%
  \BibitemOpen
  \bibfield  {author} {\bibinfo {author} {\bibfnamefont {M.}~\bibnamefont
  {Suzuki}},\ }\bibfield  {title} {\bibinfo {title} {General theory of fractal
  path integrals with applications to many-body theories and statistical
  physics},\ }\href {https://doi.org/10.1063/1.529425} {\bibfield  {journal}
  {\bibinfo  {journal} {Journal of Mathematical Physics}\ }\textbf {\bibinfo
  {volume} {32}},\ \bibinfo {pages} {400} (\bibinfo {year} {1991})}\BibitemShut
  {NoStop}%
\bibitem [{\citenamefont {Strang}(1968)}]{Strang1968}%
  \BibitemOpen
  \bibfield  {author} {\bibinfo {author} {\bibfnamefont {G.}~\bibnamefont
  {Strang}},\ }\bibfield  {title} {\bibinfo {title} {On the construction and
  comparison of difference schemes},\ }\href {https://doi.org/10.1137/0705041}
  {\bibfield  {journal} {\bibinfo  {journal} {SIAM Journal on Numerical
  Analysis}\ }\textbf {\bibinfo {volume} {5}},\ \bibinfo {pages} {506}
  (\bibinfo {year} {1968})}\BibitemShut {NoStop}%
\bibitem [{\citenamefont {Barenco}\ \emph {et~al.}(1995)\citenamefont
  {Barenco}, \citenamefont {Bennett}, \citenamefont {Cleve}, \citenamefont
  {DiVincenzo}, \citenamefont {Margolus}, \citenamefont {Shor}, \citenamefont
  {Sleator}, \citenamefont {Smolin},\ and\ \citenamefont
  {Weinfurter}}]{Barenco1995}%
  \BibitemOpen
  \bibfield  {author} {\bibinfo {author} {\bibfnamefont {A.}~\bibnamefont
  {Barenco}}, \bibinfo {author} {\bibfnamefont {C.~H.}\ \bibnamefont
  {Bennett}}, \bibinfo {author} {\bibfnamefont {R.}~\bibnamefont {Cleve}},
  \bibinfo {author} {\bibfnamefont {D.~P.}\ \bibnamefont {DiVincenzo}},
  \bibinfo {author} {\bibfnamefont {N.}~\bibnamefont {Margolus}}, \bibinfo
  {author} {\bibfnamefont {P.}~\bibnamefont {Shor}}, \bibinfo {author}
  {\bibfnamefont {T.}~\bibnamefont {Sleator}}, \bibinfo {author} {\bibfnamefont
  {J.~A.}\ \bibnamefont {Smolin}},\ and\ \bibinfo {author} {\bibfnamefont
  {H.}~\bibnamefont {Weinfurter}},\ }\bibfield  {title} {\bibinfo {title}
  {Elementary gates for quantum computation},\ }\href
  {https://doi.org/10.1103/PhysRevA.52.3457} {\bibfield  {journal} {\bibinfo
  {journal} {Physical Review A}\ }\textbf {\bibinfo {volume} {52}},\ \bibinfo
  {pages} {3457} (\bibinfo {year} {1995})},\ \Eprint
  {https://arxiv.org/abs/quant-ph/9503016} {arXiv:quant-ph/9503016}
  \BibitemShut {NoStop}%
\bibitem [{\citenamefont {Childs}\ \emph {et~al.}(2021)\citenamefont {Childs},
  \citenamefont {Su}, \citenamefont {Tran}, \citenamefont {Wiebe},\ and\
  \citenamefont {Zhu}}]{Childs2021}%
  \BibitemOpen
  \bibfield  {author} {\bibinfo {author} {\bibfnamefont {A.~M.}\ \bibnamefont
  {Childs}}, \bibinfo {author} {\bibfnamefont {Y.}~\bibnamefont {Su}}, \bibinfo
  {author} {\bibfnamefont {M.~C.}\ \bibnamefont {Tran}}, \bibinfo {author}
  {\bibfnamefont {N.}~\bibnamefont {Wiebe}},\ and\ \bibinfo {author}
  {\bibfnamefont {S.}~\bibnamefont {Zhu}},\ }\bibfield  {title} {\bibinfo
  {title} {Theory of {Trotter} error with commutator scaling},\ }\href
  {https://doi.org/10.1103/PhysRevX.11.011020} {\bibfield  {journal} {\bibinfo
  {journal} {Physical Review X}\ }\textbf {\bibinfo {volume} {11}},\ \bibinfo
  {pages} {011020} (\bibinfo {year} {2021})},\ \Eprint
  {https://arxiv.org/abs/1912.08854} {arXiv:1912.08854} \BibitemShut {NoStop}%
\bibitem [{\citenamefont {Zaslavsky}(1982)}]{Zaslavsky1982}%
  \BibitemOpen
  \bibfield  {author} {\bibinfo {author} {\bibfnamefont {T.}~\bibnamefont
  {Zaslavsky}},\ }\bibfield  {title} {\bibinfo {title} {Signed graphs},\ }\href
  {https://doi.org/10.1016/0166-218X(82)90033-6} {\bibfield  {journal}
  {\bibinfo  {journal} {Discrete Applied Mathematics}\ }\textbf {\bibinfo
  {volume} {4}},\ \bibinfo {pages} {47} (\bibinfo {year} {1982})}\BibitemShut
  {NoStop}%
\bibitem [{\citenamefont {B{\"a}rtschi}\ and\ \citenamefont
  {Eidenbenz}(2019)}]{Bartschi2019Dicke}%
  \BibitemOpen
  \bibfield  {author} {\bibinfo {author} {\bibfnamefont {A.}~\bibnamefont
  {B{\"a}rtschi}}\ and\ \bibinfo {author} {\bibfnamefont {S.}~\bibnamefont
  {Eidenbenz}},\ }\bibfield  {title} {\bibinfo {title} {Deterministic
  preparation of {D}icke states},\ }in\ \href
  {https://doi.org/10.1007/978-3-030-25027-0_9} {\emph {\bibinfo {booktitle}
  {Fundamentals of Computation Theory (FCT 2019)}}},\ \bibinfo {series}
  {Lecture Notes in Computer Science}, Vol.\ \bibinfo {volume} {11651},\
  \bibinfo {editor} {edited by\ \bibinfo {editor} {\bibfnamefont {L.~A.}\
  \bibnamefont {G{\k{a}}sieniec}}, \bibinfo {editor} {\bibfnamefont
  {J.}~\bibnamefont {Jansson}},\ and\ \bibinfo {editor} {\bibfnamefont
  {C.}~\bibnamefont {Levcopoulos}}}\ (\bibinfo  {publisher} {Springer},\
  \bibinfo {address} {Cham},\ \bibinfo {year} {2019})\ pp.\ \bibinfo {pages}
  {126--139},\ \Eprint {https://arxiv.org/abs/1904.07358} {arXiv:1904.07358}
  \BibitemShut {NoStop}%
\bibitem [{\citenamefont {Ramos-Calderer}\ \emph {et~al.}(2021)\citenamefont
  {Ramos-Calderer}, \citenamefont {P{\'e}rez-Salinas}, \citenamefont
  {Garc{\'i}a-Mart{\'i}n}, \citenamefont {Bravo-Prieto}, \citenamefont
  {Cortada}, \citenamefont {Planagum{\`a}},\ and\ \citenamefont
  {Latorre}}]{RamosCalderer2021}%
  \BibitemOpen
  \bibfield  {author} {\bibinfo {author} {\bibfnamefont {S.}~\bibnamefont
  {Ramos-Calderer}}, \bibinfo {author} {\bibfnamefont {A.}~\bibnamefont
  {P{\'e}rez-Salinas}}, \bibinfo {author} {\bibfnamefont {D.}~\bibnamefont
  {Garc{\'i}a-Mart{\'i}n}}, \bibinfo {author} {\bibfnamefont {C.}~\bibnamefont
  {Bravo-Prieto}}, \bibinfo {author} {\bibfnamefont {J.}~\bibnamefont
  {Cortada}}, \bibinfo {author} {\bibfnamefont {J.}~\bibnamefont
  {Planagum{\`a}}},\ and\ \bibinfo {author} {\bibfnamefont {J.~I.}\
  \bibnamefont {Latorre}},\ }\bibfield  {title} {\bibinfo {title} {Quantum
  unary approach to option pricing},\ }\href
  {https://doi.org/10.1103/PhysRevA.103.032414} {\bibfield  {journal} {\bibinfo
   {journal} {Physical Review A}\ }\textbf {\bibinfo {volume} {103}},\ \bibinfo
  {pages} {032414} (\bibinfo {year} {2021})},\ \Eprint
  {https://arxiv.org/abs/1912.01618} {arXiv:1912.01618} \BibitemShut {NoStop}%
\bibitem [{\citenamefont {Agrell}\ \emph {et~al.}(2002)\citenamefont {Agrell},
  \citenamefont {Eriksson}, \citenamefont {Vardy},\ and\ \citenamefont
  {Zeger}}]{Agrell2002}%
  \BibitemOpen
  \bibfield  {author} {\bibinfo {author} {\bibfnamefont {E.}~\bibnamefont
  {Agrell}}, \bibinfo {author} {\bibfnamefont {T.}~\bibnamefont {Eriksson}},
  \bibinfo {author} {\bibfnamefont {A.}~\bibnamefont {Vardy}},\ and\ \bibinfo
  {author} {\bibfnamefont {K.}~\bibnamefont {Zeger}},\ }\bibfield  {title}
  {\bibinfo {title} {Closest point search in lattices},\ }\href
  {https://doi.org/10.1109/TIT.2002.800499} {\bibfield  {journal} {\bibinfo
  {journal} {IEEE Transactions on Information Theory}\ }\textbf {\bibinfo
  {volume} {48}},\ \bibinfo {pages} {2201} (\bibinfo {year}
  {2002})}\BibitemShut {NoStop}%
\bibitem [{\citenamefont {Nielsen}\ and\ \citenamefont
  {Chuang}(2010)}]{NielsenChuang2010}%
  \BibitemOpen
  \bibfield  {author} {\bibinfo {author} {\bibfnamefont {M.~A.}\ \bibnamefont
  {Nielsen}}\ and\ \bibinfo {author} {\bibfnamefont {I.~L.}\ \bibnamefont
  {Chuang}},\ }\href {https://doi.org/10.1017/CBO9780511976667} {\emph
  {\bibinfo {title} {Quantum Computation and Quantum Information: 10th
  Anniversary Edition}}}\ (\bibinfo  {publisher} {Cambridge University Press},\
  \bibinfo {address} {Cambridge},\ \bibinfo {year} {2010})\BibitemShut
  {NoStop}%
\bibitem [{\citenamefont {Welch}\ \emph {et~al.}(2014)\citenamefont {Welch},
  \citenamefont {Greenbaum}, \citenamefont {Mostame},\ and\ \citenamefont
  {Aspuru-Guzik}}]{Welch2014}%
  \BibitemOpen
  \bibfield  {author} {\bibinfo {author} {\bibfnamefont {J.}~\bibnamefont
  {Welch}}, \bibinfo {author} {\bibfnamefont {D.}~\bibnamefont {Greenbaum}},
  \bibinfo {author} {\bibfnamefont {S.}~\bibnamefont {Mostame}},\ and\ \bibinfo
  {author} {\bibfnamefont {A.}~\bibnamefont {Aspuru-Guzik}},\ }\bibfield
  {title} {\bibinfo {title} {Efficient quantum circuits for diagonal unitaries
  without ancillas},\ }\href {https://doi.org/10.1088/1367-2630/16/3/033040}
  {\bibfield  {journal} {\bibinfo  {journal} {New Journal of Physics}\ }\textbf
  {\bibinfo {volume} {16}},\ \bibinfo {pages} {033040} (\bibinfo {year}
  {2014})}\BibitemShut {NoStop}%
\bibitem [{\citenamefont {Amy}\ \emph {et~al.}(2019)\citenamefont {Amy},
  \citenamefont {Azimzadeh},\ and\ \citenamefont {Mosca}}]{Amy2019}%
  \BibitemOpen
  \bibfield  {author} {\bibinfo {author} {\bibfnamefont {M.}~\bibnamefont
  {Amy}}, \bibinfo {author} {\bibfnamefont {P.}~\bibnamefont {Azimzadeh}},\
  and\ \bibinfo {author} {\bibfnamefont {M.}~\bibnamefont {Mosca}},\ }\bibfield
   {title} {\bibinfo {title} {On the controlled-{NOT} complexity of
  controlled-{NOT}--phase circuits},\ }\href
  {https://doi.org/10.1088/2058-9565/aad8ca} {\bibfield  {journal} {\bibinfo
  {journal} {Quantum Science and Technology}\ }\textbf {\bibinfo {volume}
  {4}},\ \bibinfo {pages} {015002} (\bibinfo {year} {2019})},\ \Eprint
  {https://arxiv.org/abs/1712.01859} {arXiv:1712.01859} \BibitemShut {NoStop}%
\bibitem [{\citenamefont {Brand{\~a}o}\ \emph {et~al.}(2018)\citenamefont
  {Brand{\~a}o}, \citenamefont {Broughton}, \citenamefont {Farhi},
  \citenamefont {Gutmann},\ and\ \citenamefont {Neven}}]{Brandao2018}%
  \BibitemOpen
  \bibfield  {author} {\bibinfo {author} {\bibfnamefont {F.~G. S.~L.}\
  \bibnamefont {Brand{\~a}o}}, \bibinfo {author} {\bibfnamefont
  {M.}~\bibnamefont {Broughton}}, \bibinfo {author} {\bibfnamefont
  {E.}~\bibnamefont {Farhi}}, \bibinfo {author} {\bibfnamefont
  {S.}~\bibnamefont {Gutmann}},\ and\ \bibinfo {author} {\bibfnamefont
  {H.}~\bibnamefont {Neven}},\ }\href@noop {} {\bibinfo {title} {For fixed
  control parameters the quantum approximate optimization algorithm's objective
  function value concentrates for typical instances}} (\bibinfo {year}
  {2018}),\ \Eprint {https://arxiv.org/abs/1812.04170} {arXiv:1812.04170}
  \BibitemShut {NoStop}%
\bibitem [{\citenamefont {Galda}\ \emph {et~al.}(2023)\citenamefont {Galda},
  \citenamefont {Gupta}, \citenamefont {Falla}, \citenamefont {Liu},
  \citenamefont {Lykov}, \citenamefont {Alexeev},\ and\ \citenamefont
  {Safro}}]{galda2023similarity}%
  \BibitemOpen
  \bibfield  {author} {\bibinfo {author} {\bibfnamefont {A.}~\bibnamefont
  {Galda}}, \bibinfo {author} {\bibfnamefont {E.}~\bibnamefont {Gupta}},
  \bibinfo {author} {\bibfnamefont {J.}~\bibnamefont {Falla}}, \bibinfo
  {author} {\bibfnamefont {X.}~\bibnamefont {Liu}}, \bibinfo {author}
  {\bibfnamefont {D.}~\bibnamefont {Lykov}}, \bibinfo {author} {\bibfnamefont
  {Y.}~\bibnamefont {Alexeev}},\ and\ \bibinfo {author} {\bibfnamefont
  {I.}~\bibnamefont {Safro}},\ }\bibfield  {title} {\bibinfo {title}
  {Similarity-based parameter transferability in the quantum approximate
  optimization algorithm},\ }\href {https://doi.org/10.3389/frqst.2023.1200975}
  {\bibfield  {journal} {\bibinfo  {journal} {Frontiers in Quantum Science and
  Technology}\ }\textbf {\bibinfo {volume} {2}},\ \bibinfo {pages} {1200975}
  (\bibinfo {year} {2023})},\ \Eprint {https://arxiv.org/abs/2307.05420}
  {arXiv:2307.05420} \BibitemShut {NoStop}%
\bibitem [{\citenamefont {G{\"u}lbahar}(2024)}]{gulbahar2024maximum}%
  \BibitemOpen
  \bibfield  {author} {\bibinfo {author} {\bibfnamefont {B.}~\bibnamefont
  {G{\"u}lbahar}},\ }\bibfield  {title} {\bibinfo {title} {Maximum-likelihood
  detection with {QAOA} for massive {MIMO} and {Sherrington--Kirkpatrick} model
  with local field at infinite size},\ }\href
  {https://doi.org/10.1109/TWC.2024.3383101} {\bibfield  {journal} {\bibinfo
  {journal} {IEEE Transactions on Wireless Communications}\ }\textbf {\bibinfo
  {volume} {23}},\ \bibinfo {pages} {11567} (\bibinfo {year}
  {2024})}\BibitemShut {NoStop}%
\bibitem [{\citenamefont {Sack}\ and\ \citenamefont {Serbyn}(2021)}]{Sack2021}%
  \BibitemOpen
  \bibfield  {author} {\bibinfo {author} {\bibfnamefont {S.~H.}\ \bibnamefont
  {Sack}}\ and\ \bibinfo {author} {\bibfnamefont {M.}~\bibnamefont {Serbyn}},\
  }\bibfield  {title} {\bibinfo {title} {Quantum annealing initialization of
  the quantum approximate optimization algorithm},\ }\href
  {https://doi.org/10.22331/q-2021-07-01-491} {\bibfield  {journal} {\bibinfo
  {journal} {Quantum}\ }\textbf {\bibinfo {volume} {5}},\ \bibinfo {pages}
  {491} (\bibinfo {year} {2021})},\ \Eprint {https://arxiv.org/abs/2101.05742}
  {arXiv:2101.05742} \BibitemShut {NoStop}%
\bibitem [{\citenamefont {Nelder}\ and\ \citenamefont
  {Mead}(1965)}]{NelderMead1965}%
  \BibitemOpen
  \bibfield  {author} {\bibinfo {author} {\bibfnamefont {J.~A.}\ \bibnamefont
  {Nelder}}\ and\ \bibinfo {author} {\bibfnamefont {R.}~\bibnamefont {Mead}},\
  }\bibfield  {title} {\bibinfo {title} {A simplex method for function
  minimization},\ }\href {https://doi.org/10.1093/comjnl/7.4.308} {\bibfield
  {journal} {\bibinfo  {journal} {The Computer Journal}\ }\textbf {\bibinfo
  {volume} {7}},\ \bibinfo {pages} {308} (\bibinfo {year} {1965})}\BibitemShut
  {NoStop}%
\bibitem [{\citenamefont {Javadi-Abhari}\ \emph {et~al.}(2024)\citenamefont
  {Javadi-Abhari}, \citenamefont {Treinish}, \citenamefont {Krsulich},
  \citenamefont {Wood}, \citenamefont {Lishman}, \citenamefont {Gacon},
  \citenamefont {Martiel}, \citenamefont {Nation}, \citenamefont {Bishop},
  \citenamefont {Cross}, \citenamefont {Johnson},\ and\ \citenamefont
  {Gambetta}}]{JavadiAbhari2024}%
  \BibitemOpen
  \bibfield  {author} {\bibinfo {author} {\bibfnamefont {A.}~\bibnamefont
  {Javadi-Abhari}}, \bibinfo {author} {\bibfnamefont {M.}~\bibnamefont
  {Treinish}}, \bibinfo {author} {\bibfnamefont {K.}~\bibnamefont {Krsulich}},
  \bibinfo {author} {\bibfnamefont {C.~J.}\ \bibnamefont {Wood}}, \bibinfo
  {author} {\bibfnamefont {J.}~\bibnamefont {Lishman}}, \bibinfo {author}
  {\bibfnamefont {J.}~\bibnamefont {Gacon}}, \bibinfo {author} {\bibfnamefont
  {S.}~\bibnamefont {Martiel}}, \bibinfo {author} {\bibfnamefont {P.~D.}\
  \bibnamefont {Nation}}, \bibinfo {author} {\bibfnamefont {L.~S.}\
  \bibnamefont {Bishop}}, \bibinfo {author} {\bibfnamefont {A.~W.}\
  \bibnamefont {Cross}}, \bibinfo {author} {\bibfnamefont {B.~R.}\ \bibnamefont
  {Johnson}},\ and\ \bibinfo {author} {\bibfnamefont {J.~M.}\ \bibnamefont
  {Gambetta}},\ }\href@noop {} {\bibinfo {title} {Quantum computing with
  {Qiskit}}} (\bibinfo {year} {2024}),\ \Eprint
  {https://arxiv.org/abs/2405.08810} {arXiv:2405.08810} \BibitemShut {NoStop}%
\bibitem [{\citenamefont {Zhang}\ \emph {et~al.}(2024)\citenamefont {Zhang},
  \citenamefont {Huang},\ and\ \citenamefont {Li}}]{Zhang2024diagonal}%
  \BibitemOpen
  \bibfield  {author} {\bibinfo {author} {\bibfnamefont {S.}~\bibnamefont
  {Zhang}}, \bibinfo {author} {\bibfnamefont {K.}~\bibnamefont {Huang}},\ and\
  \bibinfo {author} {\bibfnamefont {L.}~\bibnamefont {Li}},\ }\bibfield
  {title} {\bibinfo {title} {Depth-optimized quantum circuit synthesis for
  diagonal unitary operators with asymptotically optimal gate count},\ }\href
  {https://doi.org/10.1103/PhysRevA.109.042601} {\bibfield  {journal} {\bibinfo
   {journal} {Physical Review A}\ }\textbf {\bibinfo {volume} {109}},\ \bibinfo
  {pages} {042601} (\bibinfo {year} {2024})},\ \Eprint
  {https://arxiv.org/abs/2212.01002} {arXiv:2212.01002} \BibitemShut {NoStop}%
\bibitem [{\citenamefont {Byrd}\ \emph {et~al.}(1995)\citenamefont {Byrd},
  \citenamefont {Lu}, \citenamefont {Nocedal},\ and\ \citenamefont
  {Zhu}}]{Byrd1995}%
  \BibitemOpen
  \bibfield  {author} {\bibinfo {author} {\bibfnamefont {R.~H.}\ \bibnamefont
  {Byrd}}, \bibinfo {author} {\bibfnamefont {P.}~\bibnamefont {Lu}}, \bibinfo
  {author} {\bibfnamefont {J.}~\bibnamefont {Nocedal}},\ and\ \bibinfo {author}
  {\bibfnamefont {C.}~\bibnamefont {Zhu}},\ }\bibfield  {title} {\bibinfo
  {title} {A limited memory algorithm for bound constrained optimization},\
  }\href {https://doi.org/10.1137/0916069} {\bibfield  {journal} {\bibinfo
  {journal} {SIAM Journal on Scientific Computing}\ }\textbf {\bibinfo {volume}
  {16}},\ \bibinfo {pages} {1190} (\bibinfo {year} {1995})}\BibitemShut
  {NoStop}%
\bibitem [{\citenamefont {Kay}(2018)}]{Kay2018quantikz}%
  \BibitemOpen
  \bibfield  {author} {\bibinfo {author} {\bibfnamefont {A.}~\bibnamefont
  {Kay}},\ }\href@noop {} {\bibinfo {title} {Tutorial on the {Quantikz}
  package}} (\bibinfo {year} {2018}),\ \Eprint
  {https://arxiv.org/abs/1809.03842} {arXiv:1809.03842} \BibitemShut {NoStop}%
\bibitem [{\citenamefont {Konno}(2005)}]{Konno2005}%
  \BibitemOpen
  \bibfield  {author} {\bibinfo {author} {\bibfnamefont {N.}~\bibnamefont
  {Konno}},\ }\bibfield  {title} {\bibinfo {title} {Limit theorem for
  continuous-time quantum walk on the line},\ }\href
  {https://doi.org/10.1103/PhysRevE.72.026113} {\bibfield  {journal} {\bibinfo
  {journal} {Physical Review E}\ }\textbf {\bibinfo {volume} {72}},\ \bibinfo
  {pages} {026113} (\bibinfo {year} {2005})},\ \Eprint
  {https://arxiv.org/abs/quant-ph/0408140} {arXiv:quant-ph/0408140}
  \BibitemShut {NoStop}%
\bibitem [{\citenamefont {Portugal}\ \emph {et~al.}(2017)\citenamefont
  {Portugal}, \citenamefont {de~Oliveira},\ and\ \citenamefont
  {Moqadam}}]{Portugal2017}%
  \BibitemOpen
  \bibfield  {author} {\bibinfo {author} {\bibfnamefont {R.}~\bibnamefont
  {Portugal}}, \bibinfo {author} {\bibfnamefont {M.~C.}\ \bibnamefont
  {de~Oliveira}},\ and\ \bibinfo {author} {\bibfnamefont {J.~K.}\ \bibnamefont
  {Moqadam}},\ }\bibfield  {title} {\bibinfo {title} {Staggered quantum walks
  with {Hamiltonians}},\ }\href {https://doi.org/10.1103/PhysRevA.95.012328}
  {\bibfield  {journal} {\bibinfo  {journal} {Physical Review A}\ }\textbf
  {\bibinfo {volume} {95}},\ \bibinfo {pages} {012328} (\bibinfo {year}
  {2017})},\ \Eprint {https://arxiv.org/abs/1605.02774} {arXiv:1605.02774}
  \BibitemShut {NoStop}%
\bibitem [{\citenamefont {Suthakorn}\ and\ \citenamefont
  {Chirikjian}(2001)}]{Suthakorn2001}%
  \BibitemOpen
  \bibfield  {author} {\bibinfo {author} {\bibfnamefont {J.}~\bibnamefont
  {Suthakorn}}\ and\ \bibinfo {author} {\bibfnamefont {G.~S.}\ \bibnamefont
  {Chirikjian}},\ }\bibfield  {title} {\bibinfo {title} {A new inverse
  kinematics algorithm for binary manipulators with many actuators},\ }\href
  {https://doi.org/10.1163/15685530152116245} {\bibfield  {journal} {\bibinfo
  {journal} {Advanced Robotics}\ }\textbf {\bibinfo {volume} {15}},\ \bibinfo
  {pages} {225} (\bibinfo {year} {2001})}\BibitemShut {NoStop}%
\bibitem [{\citenamefont {Salloum}\ \emph {et~al.}(2026)\citenamefont
  {Salloum}, \citenamefont {Savin}, \citenamefont {Kholodov}, \citenamefont
  {Ryzhakov}, \citenamefont {Farina},\ and\ \citenamefont
  {Oseledets}}]{Salloum2026}%
  \BibitemOpen
  \bibfield  {author} {\bibinfo {author} {\bibfnamefont {H.}~\bibnamefont
  {Salloum}}, \bibinfo {author} {\bibfnamefont {S.}~\bibnamefont {Savin}},
  \bibinfo {author} {\bibfnamefont {Y.}~\bibnamefont {Kholodov}}, \bibinfo
  {author} {\bibfnamefont {G.}~\bibnamefont {Ryzhakov}}, \bibinfo {author}
  {\bibfnamefont {M.}~\bibnamefont {Farina}},\ and\ \bibinfo {author}
  {\bibfnamefont {I.}~\bibnamefont {Oseledets}},\ }\bibfield  {title} {\bibinfo
  {title} {Quantum annealing for inverse kinematics in robotics},\ }\href
  {https://doi.org/10.1038/s41598-025-34346-z} {\bibfield  {journal} {\bibinfo
  {journal} {Scientific Reports}\ }\textbf {\bibinfo {volume} {16}},\ \bibinfo
  {pages} {4244} (\bibinfo {year} {2026})}\BibitemShut {NoStop}%
\bibitem [{\citenamefont {Goodman}(1964)}]{Goodman1964}%
  \BibitemOpen
  \bibfield  {author} {\bibinfo {author} {\bibfnamefont {T.~P.}\ \bibnamefont
  {Goodman}},\ }\bibfield  {title} {\bibinfo {title} {A least-squares method
  for computing balance corrections},\ }\href
  {https://doi.org/10.1115/1.3670532} {\bibfield  {journal} {\bibinfo
  {journal} {Journal of Engineering for Industry}\ }\textbf {\bibinfo {volume}
  {86}},\ \bibinfo {pages} {273} (\bibinfo {year} {1964})}\BibitemShut
  {NoStop}%
\bibitem [{\citenamefont {Messager}\ and\ \citenamefont
  {Pyrz}(2013)}]{Messager2013}%
  \BibitemOpen
  \bibfield  {author} {\bibinfo {author} {\bibfnamefont {T.}~\bibnamefont
  {Messager}}\ and\ \bibinfo {author} {\bibfnamefont {M.}~\bibnamefont
  {Pyrz}},\ }\bibfield  {title} {\bibinfo {title} {Discrete optimization of
  rigid rotor balancing},\ }\href {https://doi.org/10.1007/s12206-013-0605-x}
  {\bibfield  {journal} {\bibinfo  {journal} {Journal of Mechanical Science and
  Technology}\ }\textbf {\bibinfo {volume} {27}},\ \bibinfo {pages} {2231}
  (\bibinfo {year} {2013})}\BibitemShut {NoStop}%
\bibitem [{\citenamefont {Dench}\ \emph {et~al.}(2013)\citenamefont {Dench},
  \citenamefont {Brennan},\ and\ \citenamefont {Ferguson}}]{Dench2013}%
  \BibitemOpen
  \bibfield  {author} {\bibinfo {author} {\bibfnamefont {M.~R.}\ \bibnamefont
  {Dench}}, \bibinfo {author} {\bibfnamefont {M.~J.}\ \bibnamefont {Brennan}},\
  and\ \bibinfo {author} {\bibfnamefont {N.~S.}\ \bibnamefont {Ferguson}},\
  }\bibfield  {title} {\bibinfo {title} {On the control of vibrations using
  synchrophasing},\ }\href {https://doi.org/10.1016/j.jsv.2013.04.044}
  {\bibfield  {journal} {\bibinfo  {journal} {Journal of Sound and Vibration}\
  }\textbf {\bibinfo {volume} {332}},\ \bibinfo {pages} {4842} (\bibinfo {year}
  {2013})}\BibitemShut {NoStop}%
\bibitem [{\citenamefont {Jos\'e}\ \emph {et~al.}(1977)\citenamefont {Jos\'e},
  \citenamefont {Kadanoff}, \citenamefont {Kirkpatrick},\ and\ \citenamefont
  {Nelson}}]{Jose1977}%
  \BibitemOpen
  \bibfield  {author} {\bibinfo {author} {\bibfnamefont {J.~V.}\ \bibnamefont
  {Jos\'e}}, \bibinfo {author} {\bibfnamefont {L.~P.}\ \bibnamefont
  {Kadanoff}}, \bibinfo {author} {\bibfnamefont {S.}~\bibnamefont
  {Kirkpatrick}},\ and\ \bibinfo {author} {\bibfnamefont {D.~R.}\ \bibnamefont
  {Nelson}},\ }\bibfield  {title} {\bibinfo {title} {Renormalization, vortices,
  and symmetry-breaking perturbations in the two-dimensional planar model},\
  }\href {https://doi.org/10.1103/PhysRevB.16.1217} {\bibfield  {journal}
  {\bibinfo  {journal} {Physical Review B}\ }\textbf {\bibinfo {volume} {16}},\
  \bibinfo {pages} {1217} (\bibinfo {year} {1977})}\BibitemShut {NoStop}%
\bibitem [{\citenamefont {Dzyaloshinsky}(1958)}]{Dzyaloshinsky1958}%
  \BibitemOpen
  \bibfield  {author} {\bibinfo {author} {\bibfnamefont {I.}~\bibnamefont
  {Dzyaloshinsky}},\ }\bibfield  {title} {\bibinfo {title} {A thermodynamic
  theory of ``weak'' ferromagnetism of antiferromagnetics},\ }\href
  {https://doi.org/10.1016/0022-3697(58)90076-3} {\bibfield  {journal}
  {\bibinfo  {journal} {Journal of Physics and Chemistry of Solids}\ }\textbf
  {\bibinfo {volume} {4}},\ \bibinfo {pages} {241} (\bibinfo {year}
  {1958})}\BibitemShut {NoStop}%
\bibitem [{\citenamefont {Moriya}(1960)}]{Moriya1960}%
  \BibitemOpen
  \bibfield  {author} {\bibinfo {author} {\bibfnamefont {T.}~\bibnamefont
  {Moriya}},\ }\bibfield  {title} {\bibinfo {title} {Anisotropic superexchange
  interaction and weak ferromagnetism},\ }\href
  {https://doi.org/10.1103/PhysRev.120.91} {\bibfield  {journal} {\bibinfo
  {journal} {Physical Review}\ }\textbf {\bibinfo {volume} {120}},\ \bibinfo
  {pages} {91} (\bibinfo {year} {1960})}\BibitemShut {NoStop}%
\bibitem [{\citenamefont {Teitel}\ and\ \citenamefont
  {Jayaprakash}(1983)}]{Teitel1983}%
  \BibitemOpen
  \bibfield  {author} {\bibinfo {author} {\bibfnamefont {S.}~\bibnamefont
  {Teitel}}\ and\ \bibinfo {author} {\bibfnamefont {C.}~\bibnamefont
  {Jayaprakash}},\ }\bibfield  {title} {\bibinfo {title} {Phase transitions in
  frustrated two-dimensional {XY} models},\ }\href
  {https://doi.org/10.1103/PhysRevB.27.598} {\bibfield  {journal} {\bibinfo
  {journal} {Physical Review B}\ }\textbf {\bibinfo {volume} {27}},\ \bibinfo
  {pages} {598} (\bibinfo {year} {1983})}\BibitemShut {NoStop}%
\bibitem [{\citenamefont {Fendley}(2012)}]{fendley2012parafermionic}%
  \BibitemOpen
  \bibfield  {author} {\bibinfo {author} {\bibfnamefont {P.}~\bibnamefont
  {Fendley}},\ }\bibfield  {title} {\bibinfo {title} {Parafermionic edge zero
  modes in {$\mathbb{Z}_n$}-invariant spin chains},\ }\href
  {https://doi.org/10.1088/1742-5468/2012/11/P11020} {\bibfield  {journal}
  {\bibinfo  {journal} {Journal of Statistical Mechanics: Theory and
  Experiment}\ }\textbf {\bibinfo {volume} {2012}},\ \bibinfo {pages} {P11020}
  (\bibinfo {year} {2012})},\ \Eprint {https://arxiv.org/abs/1209.0472}
  {arXiv:1209.0472} \BibitemShut {NoStop}%
\bibitem [{\citenamefont {Kautz}(1958)}]{Kautz1958}%
  \BibitemOpen
  \bibfield  {author} {\bibinfo {author} {\bibfnamefont {W.~H.}\ \bibnamefont
  {Kautz}},\ }\bibfield  {title} {\bibinfo {title} {Unit-distance
  error-checking codes},\ }\href {https://doi.org/10.1109/TEC.1958.5222529}
  {\bibfield  {journal} {\bibinfo  {journal} {IRE Transactions on Electronic
  Computers}\ }\textbf {\bibinfo {volume} {EC-7}},\ \bibinfo {pages} {179}
  (\bibinfo {year} {1958})}\BibitemShut {NoStop}%
\bibitem [{\citenamefont {M{\"u}tze}(2023)}]{mutze2023combinatorial}%
  \BibitemOpen
  \bibfield  {author} {\bibinfo {author} {\bibfnamefont {T.}~\bibnamefont
  {M{\"u}tze}},\ }\href {https://doi.org/10.37236/11023} {\bibinfo {title}
  {Combinatorial {Gray} codes---an updated survey}},\ \bibinfo {howpublished}
  {The Electronic Journal of Combinatorics, Dynamic Surveys DS26} (\bibinfo
  {year} {2023})\BibitemShut {NoStop}%
\bibitem [{\citenamefont {Di~Matteo}\ \emph {et~al.}(2021)\citenamefont
  {Di~Matteo}, \citenamefont {McCoy}, \citenamefont {Gysbers}, \citenamefont
  {Miyagi}, \citenamefont {Woloshyn},\ and\ \citenamefont
  {Navr{\'a}til}}]{DiMatteo2021}%
  \BibitemOpen
  \bibfield  {author} {\bibinfo {author} {\bibfnamefont {O.}~\bibnamefont
  {Di~Matteo}}, \bibinfo {author} {\bibfnamefont {A.}~\bibnamefont {McCoy}},
  \bibinfo {author} {\bibfnamefont {P.}~\bibnamefont {Gysbers}}, \bibinfo
  {author} {\bibfnamefont {T.}~\bibnamefont {Miyagi}}, \bibinfo {author}
  {\bibfnamefont {R.~M.}\ \bibnamefont {Woloshyn}},\ and\ \bibinfo {author}
  {\bibfnamefont {P.}~\bibnamefont {Navr{\'a}til}},\ }\bibfield  {title}
  {\bibinfo {title} {Improving {Hamiltonian} encodings with the {Gray} code},\
  }\href {https://doi.org/10.1103/PhysRevA.103.042405} {\bibfield  {journal}
  {\bibinfo  {journal} {Physical Review A}\ }\textbf {\bibinfo {volume}
  {103}},\ \bibinfo {pages} {042405} (\bibinfo {year} {2021})},\ \Eprint
  {https://arxiv.org/abs/2008.05012} {arXiv:2008.05012} \BibitemShut {NoStop}%
\end{thebibliography}%

\onecolumngrid
\clearpage
\renewcommand{\dblfloatpagefraction}{0.9} 
\makeatletter\global\let\@fb@secFB\fb@secFB@saved\makeatother 
\appendix
\section{Proofs}
\label{app:proofs}

\subsection{Conventions}
\label{app:conventions}
Throughout, $i, j \in \{0,\dots,n-1\}$ label qubits (mod $n$), $a, b$ label registers, and $v \in \Ztn$ labels values (mod $2n$), with $v_a, v_b$ the values held by registers $a, b$. When a difference operator is evaluated on the first lap, its value argument lies in $\{0,\dots,n-1\}$ and is also written $i$ or $j$, matching the qubit that the step flips (Fact~(F)). We use $\omega = e^{\iu\pi/n}$, which satisfies $\omega^n = -1$ and $\omega^{2n} = 1$. We write $\iu$ for the imaginary unit, and an italic $i$ is always an index. We also use the codeword map~\eqref{eq:codewords}; the bond variables $b_i = \varepsilon_i s_i s_{i+1}$, with the signs $\varepsilon_i$ of Eq.~\eqref{eq:Hring}; the spaces $\Aspace$, $\Pspace$, $\Pprime$, and $\AxA$; and the difference operators of Sec.~\ref{sec:representability}.

\begin{fact}
For $v \in \{0,\dots,n-1\}$, the codeword of $v$ has ones exactly on qubits $0,\dots,v-1$, meaning that the codewords of $v$ and $v+1$ differ only on qubit $v$, which goes from spin $+1$ to $-1$. This gives, for every qubit $i$,
\begin{equation}
  (\Delta s_i)(v) = s_i(v) - s_i(v+1) = 2\,\delta_{iv}.
\end{equation}
On the first lap, each value step $v \to v+1$ is tied to the qubit with the same label. By antiperiodicity, for $v \in \{n,\dots,2n-1\}$, the step flips qubit $v-n$ back, and $s_i(v) - s_i(v+1) = -2\,\delta_{i,v-n}$.
\end{fact}

\subsection{Proposition~\ref{prop:readout} (linear readout)}
\label{app:readout}

\paragraph*{Derivation.}
Suppose coefficients $c_i$ exist with $\sum_i c_i s_i(v) = x(v) = \omega^v$ for every codeword. Take a first-lap step $v \to v+1$ with $v \in \{0,\dots,n-1\}$. By Fact~(F), this step flips only qubit $i = v$ from $+1$ to $-1$, and the sum changes by $c_i(-1) - c_i(+1) = -2c_i$, while $x$ must change by $\omega^{v+1} - \omega^v = \omega^{i+1} - \omega^i$. Setting these equal gives
\begin{equation}
  -2c_i = \omega^{i+1} - \omega^i
  \quad\Longrightarrow\quad
  c_i = \tfrac12\big(\omega^i - \omega^{i+1}\big) = \tfrac12\,\omega^i(1-\omega).
\end{equation}
Each first-lap step fixes one coefficient, and the $n$ steps together fix all $n$ of them, meaning that any linear readout must be this one. However, these equations used only the $n$ increments of the first lap. It is not automatic that the same $c_i$ also give the correct starting value $x(0)$ and the correct increments on the second lap, and the proof below checks both.

\begin{proof}[Proof of Proposition~\ref{prop:readout}]
Write $\hat x(v) = \sum_i c_i s_i(v)$ for the readout. We check that $\hat x(0) = \omega^0$ and that every increment $\hat x(v+1) - \hat x(v)$, for $v = 0,\dots,2n-2$, equals $\omega^{v+1} - \omega^v$.

\emph{Start, $v = 0$.} The codeword is $0\cdots0$ with every spin $+1$, and $\hat x(0)$ is the sum of all the coefficients, which telescopes:
\begin{equation}
  \hat x(0) = \sum_{i=0}^{n-1} c_i = \tfrac12\sum_{i=0}^{n-1}\big(\omega^i - \omega^{i+1}\big) = \tfrac12\big(1 - \omega^n\big) = \tfrac12\big(1 - (-1)\big) = 1 = \omega^0 .
\end{equation}

\emph{First lap, $0 \le v \le n-1$.} By Fact~(F), the step flips only qubit $i = v$ from $+1$ to $-1$, giving
\begin{equation}
  \hat x(v+1) - \hat x(v) = -2c_i = -(\omega^i - \omega^{i+1}) = \omega^{i+1} - \omega^i = \omega^{v+1} - \omega^v .
\end{equation}

\emph{Second lap, $n \le v \le 2n-2$.} By Fact~(F), the step flips only qubit $i = v - n$ from $-1$ back to $+1$, and the sum changes by $c_i(+1) - c_i(-1) = +2c_i$. Inserting $\omega^n = -1$ gives
\begin{equation}
  \hat x(v+1) - \hat x(v) = 2c_i = \omega^i - \omega^{i+1} = \omega^n\big(\omega^{i+1} - \omega^i\big) = \omega^{i+n+1} - \omega^{i+n} = \omega^{v+1} - \omega^v .
\end{equation}

\emph{Conclusion.} With the starting value $\hat x(0) = \omega^0$ and every increment from $v$ to $v+1$ equal to $\omega^{v+1} - \omega^v$ for $v = 0,\dots,2n-2$, the readout satisfies $\hat x(v) = \omega^v = x(v)$ for all $v \in \Ztn$. The remaining step $2n-1 \to 0$ is consistent with this result, as it flips qubit $n-1$ back to $+1$ and returns to $0\cdots0$, matching $\omega^{2n} = \omega^0$.
\end{proof}

\paragraph*{Why the second lap works.}
On the second lap, the same qubits flip in the opposite direction, making each increment of the spin sum the negative of its first-lap counterpart. The required increments of $x$ are negated too, as $x$ has picked up a factor $\omega^n = -1$ after $n$ steps. The antiperiodicity of the codewords, $s_i(v+n) = -s_i(v)$, matches that of the phase, $x(v+n) = -x(v)$. For spins without this property, the second-lap increments would not be tied to the first-lap ones, and the coefficients fixed on the first lap would in general fail on the second. In the language of Sec.~\ref{sec:representability}, $\cos\theta_v$ and $\sin\theta_v$ both lie in $\Aspace$, and the ring spins form a basis of $\Aspace$ (part~(1) of Theorem~\ref{thm:representability}). The field formula of part~(1), applied to $\cos\theta$ and to $\sin\theta$, returns $\operatorname{Re} c_i$ and $\operatorname{Im} c_i$. This is the complex form of the weighted-sum identity behind Johnson-counter sine-wave synthesis~\cite{Davies1969}, where the real coefficients $\operatorname{Re}(e^{-\iu\phi}c_i)$ produce the sinusoid $\cos(\theta_v - \phi)$.

\paragraph*{Closed form.}
Factoring $1 - \omega = e^{\iu\pi/2n}\big(e^{-\iu\pi/2n} - e^{\iu\pi/2n}\big) = -2\iu\sin(\pi/2n)\,e^{\iu\pi/2n}$ gives
\begin{equation}
  c_i = -\iu\sin\!\Big(\frac{\pi}{2n}\Big)\omega^{i+1/2},
  \qquad
  \bar c_i c_j = \sin^2\!\Big(\frac{\pi}{2n}\Big)\omega^{j-i},
\end{equation}
where $\omega^{i+1/2}$ means $\omega^i e^{\iu\pi/2n}$. The real and imaginary parts are $\operatorname{Re} c_i = \sin(\pi/2n)\sin(\pi(i+\tfrac12)/n)$ and $\operatorname{Im} c_i = -\sin(\pi/2n)\cos(\pi(i+\tfrac12)/n)$. The product $\bar c_i c_j$ gives the coupler closed form~\eqref{eq:Jclosed} (see the proof of part~(3) in Appendix~\ref{app:representability}) and the coupler formula of Sec.~\ref{sec:compilation}.

\subsection{Theorem~\ref{thm:representability} (representability)}
\label{app:representability}

On codewords, each $Z_i$ takes the value $s_i(v)$, and the two-register Hamiltonian $H^{(ab)}$ of Eq.~\eqref{eq:Hgeneral} becomes a function $E(v_a, v_b)$. We first prove two uniqueness lemmas.

\begin{lemma}
\label{lem:U1}
If $F \in \Aspace$ and $(\Delta F)(i) = 0$ for $i = 0,\dots,n-1$, then $F = 0$.
\end{lemma}
\begin{proof}
The hypothesis gives $F(0) = F(1) = \dots = F(n)$. Antiperiodicity also gives $F(n) = -F(0)$, and together these require $F(0) = 0$. Hence, $F = 0$ on $\{0,\dots,n\}$ and, by antiperiodicity, everywhere.
\end{proof}

\begin{lemma}
\label{lem:U2}
If $G \in \AxA$ and $(\Da\Db G)(i,j) = 0$ for all $i, j \in \{0,\dots,n-1\}$, then $G = 0$.
\end{lemma}
\begin{proof}
Fix $i \in \{0,\dots,n-1\}$ and let $D(v_b) = G(i,v_b) - G(i+1,v_b)$. Then $D \in \Aspace$, as $G$ is antiperiodic in its second argument, and $(\Delta D)(j) = (\Da\Db G)(i,j) = 0$ for $j = 0,\dots,n-1$. Lemma~\ref{lem:U1} then gives $D = 0$. Thus, $G(i, v_b) = G(i+1, v_b)$ for all $i \in \{0,\dots,n-1\}$ and all $v_b$. Now fix $v_b$ and let $F(v_a) = G(v_a, v_b)$. Then $F \in \Aspace$, as $G$ is antiperiodic in its first argument, and $(\Delta F)(i) = 0$ for $i = 0,\dots,n-1$. By Lemma~\ref{lem:U1}, $F = 0$, and hence $G = 0$.
\end{proof}

\begin{proof}[Proof of part (1)]
\emph{Field sums lie in $\Aspace$.} Each $s_i \in \Aspace$ by the codeword map, and $\Aspace$ is a vector space.

\emph{Necessity.} Suppose $\sum_i h_i s_i = f_A$. Taking the first difference of both sides at a first-lap value $v \in \{0,\dots,n-1\}$ and using Fact~(F) gives
\begin{equation}
  (\Delta f_A)(v) = \sum_i h_i\, (\Delta s_i)(v) = \sum_i h_i \cdot 2\delta_{iv} = 2h_v ,
\end{equation}
and therefore $h_v = \tfrac12\big[f_A(v) - f_A(v+1)\big]$, which is the formula of part~(1) with $i = v$.

\emph{Sufficiency.} With these $h_i$, the function $F = \sum_i h_i s_i - f_A$ lies in $\Aspace$ and has $(\Delta F)(i) = 0$ for $i = 0,\dots,n-1$, and Lemma~\ref{lem:U1} gives $F = 0$. Therefore, every $f_A \in \Aspace$ is realized by exactly one choice of fields, showing that the $n$ spin functions form a basis of $\Aspace$.

\emph{Example} ($n = 4$, $f = \cos\theta$). Here, $f_A = \cos\theta$ with values $(1, 0.707, 0, -0.707, -1)$ at $v = 0,\dots,4$, yielding
\begin{equation}
  (h_0, h_1, h_2, h_3) = \tfrac12\,(1 - 0.707,\ 0.707 - 0,\ 0 + 0.707,\ -0.707 + 1) = (0.146,\ 0.354,\ 0.354,\ 0.146),
\end{equation}
which are the real parts of the $c_i$ derived for the $n=4$ example of Proposition~\ref{prop:readout} in Sec.~\ref{sec:readout}.
\end{proof}

\begin{proof}[Proof of part (2)]	
	
\emph{Bond sums lie in $\Pspace$.} Each bond $b_i = \varepsilon_i s_i s_{i+1}$ is a product of two antiperiodic functions, which gives $b_i(v+n) = (-1)^2 b_i(v) = b_i(v)$. Constants also lie in $\Pspace$.

\emph{Bonds mark the wall.} From Sec.~\ref{sec:encoding}, every codeword has exactly one unsatisfied bond $\ell(v)$, with $\ell(v) = (v-1) \bmod n$. This is the twist (bond $n-1$) when $v \equiv 0 \pmod n$. Specifically, for $1 \le v \le n-1$, the only anti-aligned pair joined by a ferromagnetic bond is $(q_{v-1}, q_v)$, and the twist is satisfied as it joins $s_{n-1} = +1$ and $s_0 = -1$. For $v = 0$ and $v = n$, all spins are equal, leaving only the twist unsatisfied. As the bonds are periodic ($b_i \in \Pspace$), the second lap repeats the first, resulting in
\begin{equation}
  b_i(v) = 1 - 2\cdot\ind\big[v \equiv i+1 \ (\mathrm{mod}\ n)\big].
\end{equation}
For $n = 4$, the bond patterns $(b_0, b_1, b_2, b_3)$ are $(+,+,+,-)$ for $v \in \{0,4\}$, $(-,+,+,+)$ for $v \in \{1,5\}$, $(+,-,+,+)$ for $v \in \{2,6\}$, and $(+,+,-,+)$ for $v \in \{3,7\}$.

\emph{Explicit adjustments.} On each codeword, every bond equals $+1$ except the bond $\ell(v)$ that holds the wall, which equals $-1$. Starting from $\sum_i K_i$, the value with every bond satisfied, the wall changes the term of bond $\ell(v)$ from $+K_{\ell(v)}$ to $-K_{\ell(v)}$, giving
\begin{equation}
   E_0 + \sum_i K_i\, b_i(v) = E_0 + \sum_i K_i - 2K_{\ell(v)} .
\end{equation}
The bonds therefore add a constant and the adjustment of the bond that holds the wall. Bond $i$ holds the wall for $v \equiv i+1 \pmod n$, and choosing $K_i = -\tfrac12 f_P(i+1)$ gives $-2K_{\ell(v)} = f_P(\ell(v)+1) = f_P(v)$, where the last step uses the period $n$ of $f_P$. The constant $E_0$ of Eq.~\eqref{eq:Hgeneral}, chosen as $E_0 = \tfrac12\sum_{k=0}^{n-1} f_P(k)$, cancels the remaining sum, as $f_P(n) = f_P(0)$ gives
\begin{equation}
   \sum_i K_i = -\tfrac12\sum_{k=1}^{n} f_P(k) = -\tfrac12\sum_{k=0}^{n-1} f_P(k) = -E_0 .
\end{equation}
The sum therefore equals $f_P(v)$, and as $f_P$ was arbitrary, every function in $\Pspace$ is reached.

\emph{Non-uniqueness.} On codewords, $\sum_i b_i(v) = n-2$, as exactly one of the $n$ bonds is unsatisfied. As a result, shifting every $K_i$ by $t$ and $E_0$ by $-(n-2)t$ leaves the realized function unchanged. Adding $t$ to every $K_i$ is equivalent to lowering $\Jp$ by $t$, and the ring term is constant on codewords. For $n \ge 3$, choosing $t = E_0/(n-2)$ absorbs the constant into the bonds.

\emph{Example} ($n = 4$, $f = \cos 2\theta$). Here, $f_P = \cos 2\theta$ with values $(1, 0, -1, 0)$ at $v = 0,\dots,3$, for which $K_0 = 0$, $K_1 = \tfrac12$, $K_2 = 0$, $K_3 = -\tfrac12$, and $E_0 = 0$. Only $K_1$ and $K_3$ are nonzero, and $\sum_i K_i b_i(v) = \tfrac12\big[b_1(v) - b_3(v)\big]$. With the bond patterns listed above, this gives
\begin{equation}
  \Big(\tfrac12\big[b_1(v) - b_3(v)\big]\Big)_{v=0}^{3} = \tfrac12\,(1+1,\ 1-1,\ -1-1,\ 1-1) = (1,\ 0,\ -1,\ 0),
\end{equation}
which is $\cos 2\theta_v$. With $K_1 = \tfrac12$, $K_3 = -\tfrac12$, $\varepsilon_1 = +1$, and $\varepsilon_3 = -1$, the bond terms are $K_1\varepsilon_1 Z_1Z_2 + K_3\varepsilon_3 Z_3Z_0 = \tfrac12(Z_1Z_2 + Z_0Z_3)$ (where the twist sign cancels the sign of $K_3$), meaning two $R_{zz}$ gates and no fields.
\end{proof}

\begin{remark}
Any other within-register coupler $Z_iZ_j$ is also a product of two antiperiodic functions, placing it in $\Pspace$, which the $n$ bonds already span. Nearest-neighbor bonds are the natural choice, as the penalty already uses them. A periodic single-angle cost becomes a non-uniformity of the bond strengths of the ring, which must stay small compared with $\Jp$ where the ring acts as a penalty (Remark~\ref{rem:penalty}).
\end{remark}

\begin{proof}[Proof of part (3)]
\emph{Coupler sums lie in $\AxA$.} Shifting $v_a$ by $n$ flips $s_i(v_a)$ and leaves $s_j(v_b)$ unchanged, making $s_i(v_a)s_j(v_b)$ antiperiodic in $v_a$, and the same holds in $v_b$.

\emph{Mixed difference of one coupler.} The mixed difference of a product of a function of $v_a$ and a function of $v_b$ factorizes. By Fact~(F), for $i, j, k, l \in \{0,\dots,n-1\}$,
\begin{equation}
  (\Da\Db)\big[s_k(v_a)\,s_l(v_b)\big](i,j) = \big[s_k(i) - s_k(i+1)\big]\big[s_l(j) - s_l(j+1)\big] = 4\,\delta_{ki}\,\delta_{lj}.
\end{equation}
The mixed difference is linear, and applying it at $(i,j)$ to $\sum_{kl} J_{kl}\, s_k(v_a)s_l(v_b) = g$ leaves only the term $k = i$, $l = j$ on the left, giving $4J_{ij} = (\Da\Db g)(i,j)$. Any couplers that realize $g$ must therefore equal $J_{ij} = \tfrac14(\Da\Db g)(i,j)$, meaning that two coupler sets realizing the same $g$ coincide.

\emph{Sufficiency.} Let $g \in \AxA$ and take these $J_{ij}$. Then $G(v_a, v_b) = \sum_{ij} J_{ij}\, s_i(v_a)\, s_j(v_b) - g(v_a, v_b)$ lies in $\AxA$ and has vanishing mixed differences on $\{0,\dots,n-1\}^2$. Lemma~\ref{lem:U2} gives $G = 0$. Together with uniqueness, this shows that the $n^2$ coupler functions form a basis of the $n^2$-dimensional space $\AxA$.

\emph{Closed form.} For $g = \cos(\theta_b - \theta_a - \phi) = \operatorname{Re}\big(e^{-\iu\phi}\,\bar x_a x_b\big)$, Proposition~\ref{prop:readout} gives $\bar x_a x_b = \sum_{ij} \bar c_i c_j\, s_i(v_a)\, s_j(v_b)$, as the spins are real. By uniqueness and the closed form of $\bar c_i c_j$ in Appendix~\ref{app:readout},
\begin{equation}
  J_{ij} = \operatorname{Re}\big(e^{-\iu\phi}\,\bar c_i c_j\big) = \sin^2\!\Big(\frac{\pi}{2n}\Big)\cos\!\Big(\frac{\pi(j-i)}{n} - \phi\Big),
\end{equation}
which is Eq.~\eqref{eq:Jclosed}. For $n = 4$ and $\phi = 0$, the mixed-difference rule gives
\begin{align}
	J_{00} &= \tfrac14\big[g(0,0) - g(1,0) - g(0,1) + g(1,1)\big] = \tfrac14[1 - 0.707 - 0.707 + 1] = 0.146, \nonumber\\
	J_{01} &= \tfrac14\big[g(0,1) - g(1,1) - g(0,2) + g(1,2)\big] = \tfrac14[0.707 - 1 - 0 + 0.707] = 0.104,
\end{align}
which is the example after Theorem~\ref{thm:representability}. The full matrix is Eq.~\eqref{eq:J4}.
\end{proof}

\begin{proof}[Proof of part (4)]
Every function of one value splits as $f = f_A + f_P$ (Sec.~\ref{sec:representability}), and $\Pspace$ is the direct sum of the constants and $\Pprime$. Every function of two values then splits into the sectors
\begin{equation}
  (\Aspace\oplus\Pspace)\otimes(\Aspace\oplus\Pspace) = \AxA \oplus \Aspace\otimes\Pspace \oplus \Pspace\otimes\Aspace \oplus \Pspace\otimes\Pspace .
\end{equation}
Terms acting only on register $a$ are functions of $v_a$ alone, which lie in $(\Aspace\oplus\Pspace)\otimes\{\text{constants}\}$, and by parts (1) and (2) they produce every such function. Likewise, terms acting only on register $b$ produce exactly $\{\text{constants}\}\otimes(\Aspace\oplus\Pspace)$, and by part (3) the inter-register couplers produce exactly $\AxA$. The realizable set is then $\AxA$ plus all functions of $v_a$ alone plus all functions of $v_b$ alone. A term acting only on register $a$ is a function of $v_a$ times the constant function of $v_b$, and therefore has a constant factor in $v_b$. The only terms that depend on both values are the couplers, which lie in $\AxA$. As a result, no term has a zero-mean periodic factor in one argument together with a nonconstant factor in the other, leaving the sectors $\Aspace\otimes\Pprime$, $\Pprime\otimes\Aspace$, and $\Pprime\otimes\Pprime$ unreachable. Reaching them would require a bond on one register multiplied by a spin or a bond on the other, which are three- and four-body terms. For example, $\cos 2\theta$ and $\sin 2\theta$ are periodic with zero mean, which places the cost $\cos 2(\theta_a - \theta_b) = \cos 2\theta_a\cos 2\theta_b + \sin 2\theta_a \sin 2\theta_b$ entirely in $\Pprime\otimes\Pprime$ with no realizable part.
\end{proof}

\subsection{Theorem~\ref{thm:optimality} (qubit optimality)}
\label{app:optimality}

\paragraph*{Assumptions.}

(i) \emph{Injective encoding:} each $v \in \Ztn$ is assigned exactly one bitstring (its codeword) in a register of $q$ qubits, where distinct values have distinct codewords, and other bitstrings may exist but are invalid. Write $\mu_k(v)$, $k = 1,\dots,q_a$, for the spin of qubit $k$ of register $a$ on the codeword of $v$, and $\nu_l(v)$, $l = 1,\dots,q_b$, likewise for register $b$. (ii) \emph{No ancillas:} the Hamiltonian acts only on the qubits of the two registers. (iii) \emph{Any diagonal terms inside each register, and only two-body $Z$ couplers between registers:} terms inside one register are functions of the value of that register alone, and pairwise costs come only from couplers $Z^{(a)}_k Z^{(b)}_l$.

\begin{proof}[Proof of Theorem~\ref{thm:optimality}]
\emph{Step 1: what is realizable.} On codewords, the Hamiltonian takes the form $E_a(v_a) + E_b(v_b) + \sum_{kl} J_{kl}\, \mu_k(v_a)\, \nu_l(v_b)$, meaning that every realizable function lies in
\begin{equation}
  U = \operatorname{span}\{\mu_k\otimes \nu_l\} + F_a + F_b ,
\end{equation}
where $\mu_k\otimes\nu_l$ denotes the function $(v_a, v_b) \mapsto \mu_k(v_a)\nu_l(v_b)$, and $F_a$ and $F_b$ are the functions of $v_a$ alone and of $v_b$ alone.

\emph{Step 2: project onto $\AxA$.} Let $\Pi_A$ be the projection onto $\Aspace$ along $\Pspace$, $\Pi_A f = f_A$, and let $\Pi = \Pi_A\otimes\Pi_A$ apply it in each argument. The projection $\Pi$ is the identity on $\AxA$, and it annihilates $F_a$, as a function of $v_a$ alone is $f(v_a)\cdot 1$ and the constant $1$ has zero antiperiodic part. The same holds for $F_b$. On products, $\Pi(\mu_k\otimes \nu_l) = \Pi_A(\mu_k)\otimes\Pi_A(\nu_l)$. Hence, $\Pi(U) = \operatorname{span}\{\Pi_A(\mu_k)\otimes\Pi_A(\nu_l)\}$.

\emph{Step 3: count dimensions.} Let $r_a = \dim\operatorname{span}\{\Pi_A(\mu_k)\}$. The $\Pi_A(\mu_k)$ are $q_a$ vectors in the $n$-dimensional space $\Aspace$, which bounds $r_a \le \min(q_a, n)$, and likewise for $r_b$. After choosing bases of the two spans, each $\Pi_A(\mu_k)\otimes\Pi_A(\nu_l)$ is a combination of the $r_a r_b$ basis products, yielding $\dim\Pi(U) \le r_a r_b$.

\emph{Step 4: conclude.} If every $g \in \AxA$ is realizable, then $\AxA \subseteq U$. As the projection $\Pi$ acts as the identity on $\AxA$, $\AxA = \Pi(\AxA) \subseteq \Pi(U)$, and therefore
\begin{equation}
  n^2 = \dim\AxA \le \dim\Pi(U) \le r_a r_b \le \min(q_a,n)\,\min(q_b,n).
\end{equation} Each of $r_a$ and $r_b$ is at most $n$, which forces $r_a = r_b = n$ and hence $q_a \ge r_a = n$ and $q_b \ge r_b = n$. By part~(3) of Theorem~\ref{thm:representability}, the twisted ring attains this bound.
\end{proof}

\begin{remark}
\label{rem:rem_assumptions}
Assumptions (ii) and (iii) cannot be dropped. With ancilla qubits, or with terms of more than two bodies that couple the two registers, binary registers of $\lceil\log_2 2n\rceil$ qubits realize these costs (plus the ancillas in the first case). Assumption (i) is what makes each spin $\mu_k$, $\nu_l$ a function of the encoded value. Assumption (iii) restricts only the terms between registers, and diagonal terms of any order inside a register are annihilated by $\Pi$. The theorem concerns two-body, ancilla-free encodings, which match the setting of annealers, Ising machines, and hardware-efficient QAOA. %

The bound concerns the whole class $\AxA$. For a single target $g$, the argument shows only that $\Pi g$ must lie in $\operatorname{span}\{\Pi_A(\mu_k)\}\otimes\operatorname{span}\{\Pi_A(\nu_l)\}$, implying $q_a, q_b \ge \operatorname{rank}(\Pi g)$, the rank of the $n\times n$ matrix of values of $\Pi g$ on $\{0,\dots,n-1\}^2$. For $\cos(\theta_a - \theta_b) = \cos\theta_a\cos\theta_b + \sin\theta_a\sin\theta_b$, this rank is 2, as its matrix is the sum of the outer product of $\cos\theta$ with itself and that of $\sin\theta$ with itself, and these two functions are linearly independent. In comparison, $\cos(\theta_a - \theta_b) + \cos 3(\theta_a - \theta_b)$ adds the outer products of $\cos 3\theta$ and $\sin 3\theta$, and for $n = 4$ its rank is 4, the largest possible. As a result, this argument requires all $n$ qubits for a single cost only when its matrix has full rank, and a difference cost reaches full rank only when it contains every odd harmonic.
\end{remark}

\subsection{Proposition~\ref{prop:firstharmonic} (first harmonic)}
\label{app:firstharmonic}

\begin{proof}[Proof of Proposition~\ref{prop:firstharmonic}]
\emph{Step 1: an affine readout.} As in Step 1 of the proof of Theorem~\ref{thm:optimality}, the realized cost on the codewords is $E_a(v_a) + E_b(v_b) + \sum_{kl} J_{kl}\,\mu_k(v_a)\,\nu_l(v_b)$. A half-turn of register $b$ reverses the sign of $\cos(\theta_a - \theta_b)$, and subtracting the value at $v_b = w + n$ from the value at $v_b = w$ removes $E_a$, giving
\begin{equation}
  2\cos(\theta_a - \theta_w) = E_b(w) - E_b(w+n) + \sum_{kl} J_{kl}\,\mu_k(v_a)\,\big[\nu_l(w) - \nu_l(w+n)\big].
\end{equation}
At $w = 0$, this places $\cos\theta_a$ in the span of the constant function and the spins $\mu_k$. At $w = 1$, the left side is $2\cos\theta_a\cos\theta_1 + 2\sin\theta_a\sin\theta_1$, and as $\sin\theta_1 \neq 0$, $\sin\theta_a$ lies in the same span. Register $a$ therefore has an affine readout
\begin{equation}
  \omega^v = c_0 + \sum_{k=1}^{q_a} c_k\,\mu_k(v), \qquad v \in \Ztn,
  \label{eq:affinereadout}
\end{equation}
with complex coefficients $c_0, \dots, c_{q_a}$. Exchanging the registers gives such a readout for register $b$, and the steps below, shown for register $a$, apply to it as well.

\emph{Step 2: the totient bound.} Subtracting Eq.~\eqref{eq:affinereadout} at $v + n$ from Eq.~\eqref{eq:affinereadout} at $v$, and dividing by 2, gives
\begin{equation}
  \omega^v = \sum_{k=1}^{q_a} c_k\,(\Pi_A\mu_k)(v), \qquad (\Pi_A\mu_k)(v) = \tfrac12\big[\mu_k(v) - \mu_k(v+n)\big] \in \{-1, 0, 1\},
  \label{eq:antipodalreadout}
\end{equation}
as $\omega^{v+n} = -\omega^v$, with $\Pi_A$ the projection of Step 2 of the proof of Theorem~\ref{thm:optimality}. Every power of $\omega$ is therefore a combination of $c_1, \dots, c_{q_a}$ with rational weights. The rational span $W$ of these coefficients, a vector space over $\mathbb{Q}$ of dimension at most $q_a$, then contains every power of $\omega$ and every rational combination of them, which make up the cyclotomic field $\mathbb{Q}(\omega)$. As $\omega$ is a primitive $2n$-th root of unity, its minimal polynomial over $\mathbb{Q}$ is the cyclotomic polynomial of degree $\varphi(2n)$, and $\mathbb{Q}(\omega)$ has dimension $\varphi(2n)$ over $\mathbb{Q}$~\cite[Sec.~13.6]{DummitFoote2004}. Hence, $\varphi(2n) \le \dim_{\mathbb{Q}} W \le q_a$.

\emph{Step 3: equality makes the readout linear.} Suppose that $q_a = \varphi(2n)$. Then $\dim_{\mathbb{Q}} W = q_a$, and $c_1, \dots, c_{q_a}$ are linearly independent over $\mathbb{Q}$, meaning that a combination of them with rational weights vanishes only when every weight vanishes. No spin is constant, as a constant $\mu_k$ has $\Pi_A\mu_k = 0$, and Eq.~\eqref{eq:antipodalreadout} would then place $\mathbb{Q}(\omega)$ in the rational span of the other $q_a - 1$ coefficients, contradicting Step 2. Adding Eq.~\eqref{eq:affinereadout} at $v$ and at $v + n$ gives
\begin{equation}
  \sum_{k=1}^{q_a} c_k\,\big[\mu_k(v) + \mu_k(v+n)\big] = -2c_0
\end{equation}
for every $v$. The difference of this equation at two values of $v$ is a combination of the $c_k$ with integer weights that vanishes, and every weight must therefore vanish. Each sum $\mu_k(v) + \mu_k(v+n)$ is then independent of $v$, and it takes one of the values $-2$, $0$, and $2$. The values $\pm 2$ would make $\mu_k$ constant, and every sum is therefore 0. Every spin is then purely antiperiodic, $c_0 = 0$, and the readout is linear, $\omega^v = \sum_k c_k\,\mu_k(v)$.

\emph{Step 4: an odd prime factor excludes equality.} Suppose that $2n$ is not a power of two, and let $p$ be an odd prime factor of $2n$. Then $\omega^{2n/p}$ is a primitive $p$-th root of unity, and the $p$-th roots of unity sum to zero, $\sum_{j=0}^{p-1}\omega^{2nj/p} = 0$. If $q_a = \varphi(2n)$, the linear readout of Step 3 turns this sum into
\begin{equation}
  \sum_{k=1}^{q_a} c_k \sum_{j=0}^{p-1} \mu_k(2nj/p) = 0,
\end{equation}
and rational independence requires every inner sum to vanish. Each inner sum, however, adds an odd number $p$ of terms $\pm 1$ and cannot vanish. Hence, $q_a \ge \varphi(2n) + 1$.

\emph{Step 5: when the bound reaches $n$.} If $2n$ is a power of two, then $\varphi(2n) = n$, and if $n$ is an odd prime, then $\varphi(2n) + 1 = n$, giving $q_a \ge n$ in both cases. For every other $n \ge 3$, $\varphi(2n) \le n - 2$, and the bound lies below $n$. An odd composite $n$ has $\varphi(2n) = \varphi(n)$, and at least two of the numbers $1, \dots, n$ are not coprime to $n$, namely $n$ itself and any divisor of $n$ strictly between 1 and $n$. An even $n = 2^e r$ with $r > 1$ odd has $\varphi(2n) = 2^e\varphi(r) \le 2^e(r - 1) = n - 2^e \le n - 2$.
\end{proof}

\subsection{Proposition~\ref{prop:prep} (state preparation)}
\label{app:prep}

\begin{proof}[Proof of Proposition~\ref{prop:prep}]
\emph{Step A: qubits $1,\dots,n-1$ after steps 2--3.} For $k = 1,\dots,n$, let $t_k$ be the string on qubits $1,\dots,n-1$ with zeros on qubits $1,\dots,k-1$ and ones on qubits $k,\dots,n-1$, which gives $t_1 = 1\cdots1$ and $t_n = 0\cdots0$. We claim that these qubits end in
\begin{equation}
  \frac{1}{\sqrt n}\sum_{k=1}^{n}\ket{t_k}.
\end{equation}
We treat step 2 as the case $k = 1$ of step 3, with an unconditional rotation and no CNOT. Then, for every $k$,
\begin{equation}
  \sin(\phi_k/2) = \frac{1}{\sqrt{n-k+1}}, \qquad \cos(\phi_k/2) = \sqrt{\frac{n-k}{n-k+1}},
\end{equation}
and we use $R_y(\phi)\ket{0} = \cos(\phi/2)\ket{0} + \sin(\phi/2)\ket{1}$. The qubits are processed in the order $k = 1,\dots,n-1$, and before qubit $k$ is processed, it is $0$ in every branch. A superscript denotes repetition, for example $0^2 1^3 = 00111$. We show by induction on $k$ that after qubit $k$, qubits $1,\dots,k$ are in the state
\begin{equation}
  \sqrt{\frac{n-k}{n}}\,\ket{0^{k}} + \frac{1}{\sqrt n}\sum_{m=1}^{k}\ket{0^{m-1}1^{k-m+1}},
  \label{eq:prep_induction}
\end{equation}
with qubits $k+1,\dots,n-1$ still $0$. Before qubit 1, the all-zero branch has amplitude $1 = \sqrt{(n-0)/n}$. At qubit $k$, the rotation fires on the all-zero branch (unconditionally for $k = 1$, and as $q_{k-1} = 0$ for $k \ge 2$) and splits its amplitude $\sqrt{(n-k+1)/n}$ into
\begin{equation}
  \sqrt{\frac{n-k+1}{n}}\,\cos(\phi_k/2) = \sqrt{\frac{n-k}{n}}, \qquad
  \sqrt{\frac{n-k+1}{n}}\,\sin(\phi_k/2) = \frac{1}{\sqrt n}.
\end{equation}
The first part stays in the all-zero branch, and the second goes to $q_k = 1$, which starts the branch with $m = k$. For $k \ge 2$, the CNOT leaves both of these branches unchanged, as their control qubit $q_{k-1}$ is 0. Branches with $m < k$ have $q_{k-1} = 1$, meaning that the open-controlled rotation does not fire and the CNOT sets $q_k = 1$, extending their block of ones. At $k = n-1$, the strings $0^{m-1}1^{n-m}$ in Eq.~\eqref{eq:prep_induction} are $t_m$ for $m = 1,\dots,n-1$, and $0^{n-1}$ is $t_n$, with amplitude $1/\sqrt n$, which proves the claim.

\emph{Step B: orientation bit.} Step 1 puts $q_0$ in $(\ket0 + \ket1)/\sqrt2$, and steps 2--3 do not act on $q_0$. Therefore, the state becomes $(2n)^{-1/2}\sum_{r\in\{0,1\}}\sum_{k=1}^{n}\ket{r}\ket{t_k}$.

\emph{Step C: step 4.} The CNOTs XOR the bit $r$ into qubits $1,\dots,n-1$. For $r = 1$, the string becomes $1$ followed by the complement of $t_k$, with ones on qubits $0,\dots,k-1$ and zeros on qubits $k,\dots,n-1$, which by Eq.~\eqref{eq:codewords} is the codeword of $v = k$. For $r = 0$, the string stays $0t_k$, with zeros on qubits $0,\dots,k-1$ and ones on qubits $k,\dots,n-1$. This string is the complement of the codeword of $k$ and, by antiperiodicity, the codeword of $v = k + n \pmod{2n}$. As $k$ runs over $1,\dots,n$, $r = 1$ gives $v = 1,\dots,n$ and $r = 0$ gives $v = n+1,\dots,2n-1$ and $0$. Together, the two cases give every $v \in \Ztn$ exactly once, with amplitude $1/\sqrt{2n}$.
\end{proof}

\paragraph*{Example ($n = 4$).}
After step 3, $q_1q_2q_3$ is in an equal superposition of $t_1 = 111$, $t_2 = 011$, $t_3 = 001$, and $t_4 = 000$. With $q_0 = 1$, these become $1000$, $1100$, $1110$, and $1111$ ($v = 1, 2, 3, 4$), and with $q_0 = 0$, they become $0111$, $0011$, $0001$, and $0000$ ($v = 5, 6, 7, 0$). All eight codewords appear once, each with amplitude $1/\sqrt8$.

\section{Span of the spins for the four encodings}
\label{app:span}

This appendix derives the rows of Table~\ref{tab:span} for $2n = 8$. For each encoding, let $M$ be the $8\times q$ matrix with entries $M_{v,k} = s_k(v)$, with one row per value and one column per qubit. Table~\ref{tab:codewords8} lists the codewords, from which each $M$ follows by replacing bit 0 with $+1$ and bit 1 with $-1$. A field term evaluated at all 8 values is the vector $Mh$, meaning that fields alone reach exactly the column span of $M$. Its dimension, $\operatorname{rank} M$, is the third column of Table~\ref{tab:span}.

Each spin splits under a half-turn into an antiperiodic and a periodic part, $s_k^{(\Aspace)}(v) = \tfrac12[s_k(v) - s_k(v+n)]$ and $s_k^{(\Pspace)}(v) = \tfrac12[s_k(v) + s_k(v+n)]$, computed separately for each qubit. A spin is purely antiperiodic when it flips sign under the half-turn, purely periodic when it is unchanged, and mixed otherwise. Antiperiodic and periodic functions are orthogonal, as the terms at $v$ and $v + n$ of their inner product cancel in pairs. Two quantities then decide what an encoding can express. The first is $\dim(\operatorname{span} M\cap\Aspace)$, which decides which antiperiodic single-variable costs, such as $\cos\theta$ and $\sin\theta$, fields can produce. The second is the rank $r_{\Aspace}$ of the antiperiodic parts $\{s_k^{(\Aspace)}\}$, which is $r_a$ in the proof of Theorem~\ref{thm:optimality}. The projection of the couplers between two registers onto $\AxA$ spans $r_{\Aspace}^2$ dimensions, as the antiperiodic part of a coupler function $s_k\otimes s_l$ is $s_k^{(\Aspace)}\otimes s_l^{(\Aspace)}$, and reaching all of $\AxA$ requires $r_{\Aspace} = n$ (Theorem~\ref{thm:optimality}). Realizing a function in $\AxA$ exactly also requires coupler coefficients whose combination has no other components that depend on both registers, as single-register terms can cancel only the components that depend on one register. For domain wall encoding, the couplers alone meet $\AxA$ in only $3^2 = 9$ dimensions, and its fields and constant supply the rest. Table~\ref{tab:spanranks} summarizes the half-turn flips, ranks, and dimensions for the four encodings considered.

\begin{table}[tbp]
\caption{Codewords of the four encodings for $2n = 8$, with binary encoding in natural binary order (Binary) and in Gray-code storage (Gray), and with qubit 0 first. The spin table is $M_{v,k} = 1 - 2b_k(v)$, with $b_k(v)$ bit $k$ of the codeword of $v$.}
\label{tab:codewords8}
\begin{ruledtabular}
	\begin{tabular}{cccccc}
		$v$ & Twisted ring & Binary & Gray & Domain wall & One-hot \\
		\hline
		0 & 0000 & 000 & 000 & 0000000 & 10000000 \\
		1 & 1000 & 100 & 100 & 1000000 & 01000000 \\
		2 & 1100 & 010 & 110 & 1100000 & 00100000 \\
		3 & 1110 & 110 & 010 & 1110000 & 00010000 \\
		4 & 1111 & 001 & 011 & 1111000 & 00001000 \\
		5 & 0111 & 101 & 111 & 1111100 & 00000100 \\
		6 & 0011 & 011 & 101 & 1111110 & 00000010 \\
		7 & 0001 & 111 & 001 & 1111111 & 00000001 \\
	\end{tabular}
\end{ruledtabular}
\end{table}

\begin{table}[tbp]
	\caption{Half-turn classification and ranks for $2n = 8$.}
	\label{tab:spanranks}
	\begin{ruledtabular}
		\begin{tabular}{lccccc}
			Encoding & Half-turn per qubit & $\operatorname{rank} M$ & $r_{\Aspace}$ & $\dim(\operatorname{span} M \cap \Aspace)$ & With a constant \\
			\hline
			Twisted ring & 4 flip & 4 & 4 & 4 & 4 \\
			Binary & 2 unchanged, 1 flip & 3 & 1 & 1 & 1 \\
			Binary (Gray code) & 1 unchanged, 2 flip & 3 & 2 & 2 & 2 \\
			Domain wall & 1 flip, 6 mixed & 7 & 4 & 3 & 4 \\
			One-hot & 8 mixed & 8 & 4 & 4 & 4 \\
		\end{tabular}
	\end{ruledtabular}
\end{table}

\paragraph*{Twisted ring.} Rows $v + n$ of $M$ are rows $v$ with every sign flipped, meaning that every spin is purely antiperiodic and every field sum satisfies $(Mh)(v+n) = -(Mh)(v)$. The span of $M$ therefore lies in $\Aspace$. The four spins are independent (part~(1) of Theorem~\ref{thm:representability}), and four independent vectors in the 4-dimensional space $\Aspace$ fill it, giving $\operatorname{span} M = \Aspace$ and $r_{\Aspace} = 4$. The constant is periodic and not in $\operatorname{span} M$, and it is not needed.

\paragraph*{Binary.} With $v = b_0 + 2b_1 + 4b_2$, a half-turn adds 4 and flips only $b_2$. The spins $s_0 = (-1)^v = \cos 4\theta$ and $s_1$ are unchanged and therefore purely periodic and orthogonal to $\Aspace$. The spin $s_2$ flips and lies in $\Aspace$, as the square wave $s_2 = 0.5\cos\theta + 1.207\sin\theta + 0.5\cos 3\theta + 0.207\sin 3\theta$. As a result, $\operatorname{span} M \cap \Aspace = \operatorname{span}\{s_2\}$ and $r_{\Aspace} = 1$. Neither $\cos\theta$ nor $\sin\theta$ is a combination of the spins, and couplers reach only $s_2\otimes s_2$ in $\AxA$. A constant does not help, as it is periodic and adds nothing to the antiperiodic parts. In Gray-code storage, the qubits hold $g_0 = b_0 \oplus b_1$, $g_1 = b_1 \oplus b_2$, and $g_2 = b_2$. A half-turn flips $g_1$ and $g_2$ and leaves $g_0$ unchanged, giving $r_{\Aspace} = 2$, and couplers reach four dimensions of $\AxA$. However, $\cos\theta$ and $\sin\theta$ both have components on the products $s_0 s_1$ and $s_0 s_2$ of these spins, and neither lies in the span of $s_1$ and $s_2$.

\paragraph*{Domain wall.} Every spin equals $+1$ on the all-zero codeword ($v = 0$) and $-1$ on the all-one codeword ($v = 7$). Every field sum therefore satisfies $f(0) + f(7) = 0$, and this single constraint is the only one, giving $\operatorname{rank} M = 7$. For an antiperiodic function, $f(7) = -f(3)$, and the constraint becomes $f(0) = f(3)$, which removes one of the four dimensions of $\Aspace$. The function $\cos\theta$ violates it, as $\cos 0 = 1$ while $\cos(3\pi/4) = -0.707$. Only the middle spin $s_3$ flips under the half-turn, and the other six are mixed, with $r_{\Aspace} = 4$. A constant violates the constraint ($1 + 1 \neq 0$) and supplies the missing direction. The fields are then $h_v = \tfrac12[f(v) - f(v+1)]$ for $v = 0,\dots,6$, and the constant is $c = \tfrac12[f(0) + f(7)]$, which gives $c = 0.854$ for $\cos\theta$. The constant helps here and not for binary, as the antiperiodic parts already span $\Aspace$, and the only obstacle is a constant periodic part that the spins cannot cancel.

\paragraph*{One-hot.} With $s_k(v) = 1 - 2\delta_{kv}$, the spin matrix is $M = \mathbf{1}\mathbf{1}^{\mathsf T} - 2I$, whose eigenvalues are $6$ on the all-ones vector and $-2$ on its orthogonal complement. No eigenvalue vanishes, and $M$ is invertible with $M^{-1} = -\tfrac12 I + \tfrac{1}{12}\mathbf{1}\mathbf{1}^{\mathsf T}$, meaning that the spins span every function of the value. For a function $f$ with zero mean, such as $\cos\theta$, the fields are $h = -\tfrac12 f$. The constant is already in the span, as $\sum_k s_k = 6$ on every codeword. A half-turn maps qubit $k$ onto qubit $k + n$ rather than onto itself, leaving every spin mixed, with $r_{\Aspace} = 4$.

In summary, the twisted ring reaches $r_{\Aspace} = n$ with spins that have no periodic part. Domain wall and one-hot also reach $r_{\Aspace} = 4$, but their spins carry four additional periodic dimensions, which cost the extra qubits. Binary reaches $r_{\Aspace} = 1$, or 2 in Gray-code storage.

\section{Benchmark figures at four and eight variables}
\label{app:sizes}
\begin{figure*}[p]
\centering
\includegraphics[width=\textwidth]{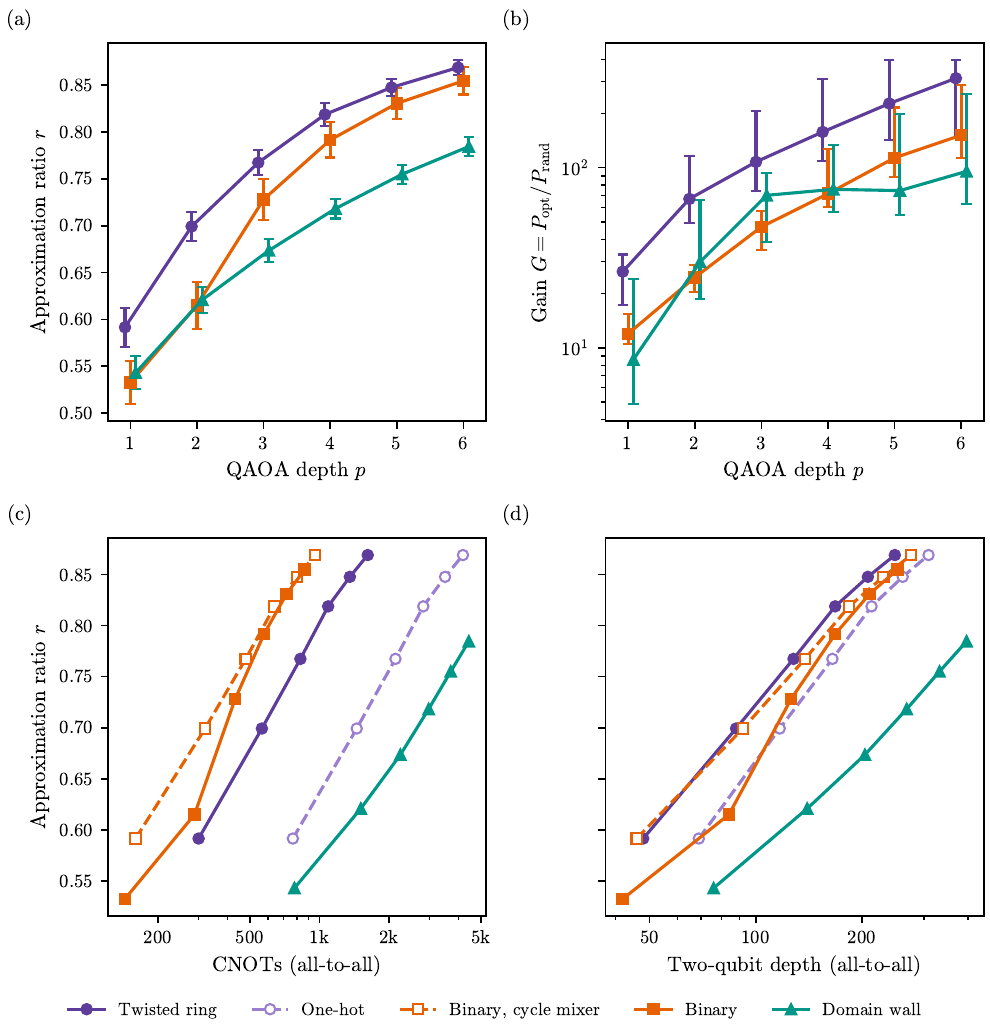}
\caption{Figures~\ref{fig:quality} and~\ref{fig:cost} at $R = 4$, with twenty test instances and the angles tuned at $R = 4$. (a) Mean approximation ratio with standard errors and (b) median gain $G = P_{\mathrm{opt}}/P_{\mathrm{rand}}$ with the interquartile range, against the QAOA depth. One-hot encoding and binary encoding with the cycle mixer give the same results as the twisted ring in these panels, where Binary denotes binary encoding with the transverse-field mixer. (c) Approximation ratio against the CNOT count and (d) against the two-qubit depth of the full circuit, both with all-to-all connectivity, for $p = 1, \dots, 6$. The cost axes are logarithmic, and as in Fig.~\ref{fig:cost}, the differences at equal cost quoted in the text interpolate linearly in the cost itself between neighboring markers.}
\label{fig:sizes}
\end{figure*}

\begin{figure*}[p]
\centering
\includegraphics[width=\textwidth]{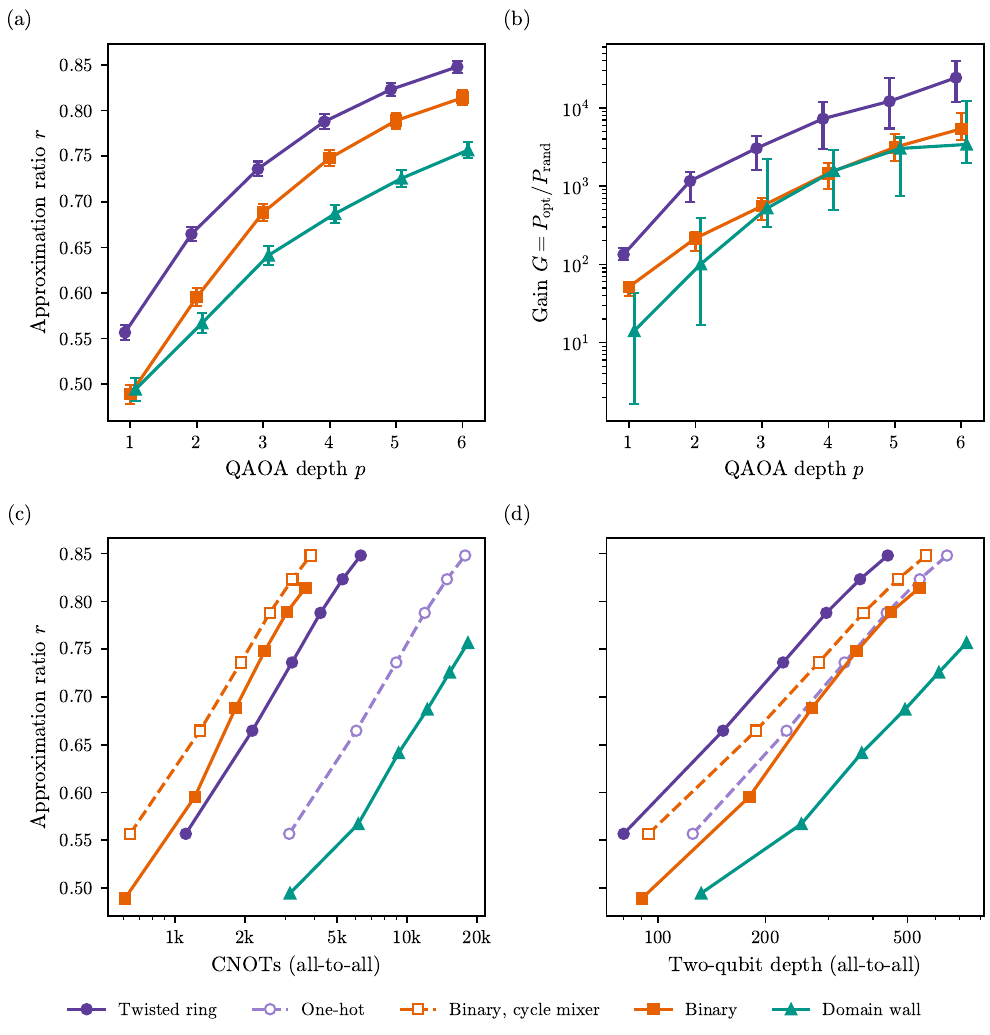}
\caption{Figures~\ref{fig:quality} and~\ref{fig:cost} at $R = 8$, with twenty test instances and the angles tuned at $R = 4$. The panels are those of Fig.~\ref{fig:sizes}.}
\label{fig:sizes8}
\end{figure*}

Figures~\ref{fig:sizes} and~\ref{fig:sizes8} repeat Figs.~\ref{fig:quality} and~\ref{fig:cost} at $R = 4$ and $R = 8$, with the angles tuned at $R = 4$ and the test instances of Table~\ref{tab:fixedp}. The trends of Sec.~\ref{sec:benchmarks} hold at both sizes. The twisted ring reaches the highest mean approximation ratio at every tested QAOA depth, shared with one-hot encoding and binary encoding with the cycle mixer, and on the interpolated curves, binary encoding with either mixer is ahead at equal CNOT counts. At $R = 8$, the twisted ring is ahead of every other encoding at equal two-qubit depth. At $R = 4$, however, binary circuits with either mixer are about as deep as those of the twisted ring. With the cycle mixer, binary circuits are shallower at $p = 1$ and deeper from $p = 2$ on, meaning that the two interpolated curves cross, while with a fixed budget of two-qubit depth, the twisted ring is ahead of or level with binary encoding with the cycle mixer at every budget within the common tested range. Against binary encoding with the transverse field, the lead of the twisted ring at equal QAOA depth is within the uncertainty at $p = 6$ (Sec.~\ref{sec:quality}), and with a fixed budget of two-qubit depth, binary encoding is ahead at some budgets. At a depth of 126, for example, it fits three layers and reaches $r = 0.73$, while the twisted ring fits two and reaches $0.70$. Table~\ref{tab:allsizes} lists the mean approximation ratio for every test size and QAOA depth.

\begin{table}[H]
\caption{Mean approximation ratio $r$ of fixed-depth QAOA on 8-PSK MIMO detection for every test size, with its standard error in the last digits in parentheses. Each test set holds twenty instances, and the angles are the linear ramps of Table~\ref{tab:fixedp}, tuned at $R = 4$. As in Table~\ref{tab:fixedp}, binary encoding with the cycle mixer shares the row of the twisted ring and one-hot encoding.}
\label{tab:allsizes}
\begin{ruledtabular}
\begin{tabular}{llcccccc}
Encoding & $p$ & $R = 2$ & $R = 3$ & $R = 4$ & $R = 5$ & $R = 6$ & $R = 8$ \\
\hline
Twisted ring / one-hot / binary, cycle mixer & 1 & 0.592(21) & 0.560(22) & 0.592(21) & 0.578(9) & 0.577(13) & 0.557(9) \\
 & 2 & 0.702(17) & 0.677(17) & 0.699(15) & 0.685(7) & 0.688(10) & 0.665(7) \\
 & 3 & 0.750(15) & 0.742(14) & 0.767(13) & 0.753(6) & 0.759(9) & 0.736(8) \\
 & 4 & 0.798(13) & 0.795(12) & 0.819(12) & 0.808(6) & 0.812(7) & 0.788(8) \\
 & 5 & 0.829(13) & 0.829(11) & 0.848(9) & 0.843(4) & 0.844(5) & 0.823(7) \\
 & 6 & 0.853(15) & 0.854(10) & 0.869(8) & 0.868(3) & 0.867(4) & 0.848(7) \\
\hline
Binary & 1 & 0.498(22) & 0.492(22) & 0.533(23) & 0.520(11) & 0.519(15) & 0.489(10) \\
 & 2 & 0.621(25) & 0.583(24) & 0.615(25) & 0.611(10) & 0.615(14) & 0.595(10) \\
 & 3 & 0.701(30) & 0.686(26) & 0.728(22) & 0.719(9) & 0.718(11) & 0.688(9) \\
 & 4 & 0.770(28) & 0.755(23) & 0.792(19) & 0.783(7) & 0.780(9) & 0.748(9) \\
 & 5 & 0.802(25) & 0.794(22) & 0.831(17) & 0.824(6) & 0.819(8) & 0.789(9) \\
 & 6 & 0.827(22) & 0.821(21) & 0.855(15) & 0.850(5) & 0.843(7) & 0.814(8) \\
\hline
Domain wall & 1 & 0.527(27) & 0.495(23) & 0.543(18) & 0.530(15) & 0.540(21) & 0.494(12) \\
 & 2 & 0.613(23) & 0.590(18) & 0.621(14) & 0.603(13) & 0.613(16) & 0.567(11) \\
 & 3 & 0.665(22) & 0.653(15) & 0.674(12) & 0.662(11) & 0.678(14) & 0.641(10) \\
 & 4 & 0.713(17) & 0.704(13) & 0.718(11) & 0.707(10) & 0.722(13) & 0.687(10) \\
 & 5 & 0.749(16) & 0.744(12) & 0.755(10) & 0.746(9) & 0.757(11) & 0.726(9) \\
 & 6 & 0.775(15) & 0.773(11) & 0.785(10) & 0.777(8) & 0.786(9) & 0.757(9) \\
\end{tabular}
\end{ruledtabular}
\end{table}

\end{document}